\documentclass[11pt]{article}
\usepackage[T1]{fontenc}
\usepackage[utf8]{inputenc}
\usepackage[a4paper,hmargin=26mm,vmargin=25mm]{geometry}
\usepackage{amsmath,amssymb,amsthm,mathtools}
\usepackage{newtxtext,newtxmath}
\usepackage{aliascnt}
\usepackage{authblk,microtype,enumitem,needspace}
\usepackage{xcolor}
\usepackage[most]{tcolorbox}
\usepackage{tikz}
\usetikzlibrary{positioning,arrows.meta,calc}
\usepackage{float}
\usepackage[font=small,labelfont=bf,labelsep=period]{caption}
\usepackage{titlesec}
\usepackage{placeins}

\allowdisplaybreaks[1]

\definecolor{cmpsectionrule}{HTML}{DFD7E5}
\titleformat{\section}[hang]
  {\normalfont\large\bfseries}{\thesection.}{0.72em}{}
  [\vspace{2pt}\color{cmpsectionrule}\titlerule]
\titleformat{\subsection}[hang]
  {\normalfont\normalsize\bfseries}{\thesubsection.}{0.68em}{}
\titlespacing*{\section}{0pt}{4.0ex plus 1.0ex minus .3ex}{1.9ex plus .3ex}
\titlespacing*{\subsection}{0pt}{3.0ex plus .6ex minus .2ex}{1.25ex plus .2ex}
\setlist[itemize]{topsep=4pt,itemsep=1.5pt,parsep=0pt}
\setlist[enumerate]{topsep=4pt,itemsep=1.5pt,parsep=0pt}

\definecolor{cmpthmframe}{HTML}{563A6E}    
\definecolor{cmpthmback}{HTML}{F2EEF6}     
\definecolor{cmppropframe}{HTML}{293F73}   
\definecolor{cmppropback}{HTML}{EDF1F9}    
\definecolor{cmplemmaframe}{HTML}{4C7185}  
\definecolor{cmplemmaback}{HTML}{EEF4F7}
\definecolor{cmpcorframe}{HTML}{347367}    
\definecolor{cmpcorback}{HTML}{ECF5F1}
\definecolor{cmpdefframe}{HTML}{3D7468}    
\definecolor{cmpdefback}{HTML}{EEF7F3}
\definecolor{cmpassframe}{HTML}{776386}    
\definecolor{cmpassback}{HTML}{F3F0F7}
\definecolor{cmpremarkframe}{HTML}{936D3D} 
\definecolor{cmpremarkback}{HTML}{FCF5E9}
\definecolor{cmpneutralframe}{HTML}{60758A}
\definecolor{cmpneutralback}{HTML}{EFF4F8}

\colorlet{paperpurple}{cmpthmframe}
\colorlet{paperpurpleframe}{cmpthmframe}
\colorlet{paperpurplefill}{cmpthmback}
\colorlet{papertheoremfill}{cmpthmback}
\colorlet{paperblue}{cmppropframe}
\colorlet{paperblueframe}{cmppropframe}
\colorlet{paperbluefill}{cmppropback}
\colorlet{paperbluealt}{cmplemmaframe}
\colorlet{paperbluealtframe}{cmplemmaframe}
\colorlet{paperbluealtfill}{cmplemmaback}
\colorlet{paperslate}{cmpcorframe}
\colorlet{paperslateframe}{cmpcorframe}
\colorlet{paperslatefill}{cmpcorback}
\colorlet{papergray}{cmpneutralframe}
\colorlet{papergrayframe}{cmpneutralframe}
\colorlet{papergrayfill}{cmpneutralback}
\colorlet{paperteal}{cmpcorframe}
\colorlet{papertealframe}{cmpcorframe}
\colorlet{papertealfill}{cmpcorback}
\colorlet{papersage}{cmpdefframe}
\colorlet{paperborder}{cmpneutralframe}
\colorlet{paperremarkframe}{cmpremarkframe}
\colorlet{paperremarkfill}{cmpremarkback}
\definecolor{paperlink}{HTML}{0000BB}
\definecolor{papercite}{HTML}{0000BB}
\definecolor{paperurl}{HTML}{0000BB}

\usepackage[hypertexnames=false,colorlinks=true,
  linkcolor=paperlink,citecolor=papercite,urlcolor=paperurl]{hyperref}
\DeclareUrlCommand\path{\urlstyle{rm}}
\usepackage[capitalise,noabbrev,nameinlink]{cleveref}
\crefname{boxtheorem}{Theorem}{Theorems}
\Crefname{boxtheorem}{Theorem}{Theorems}
\crefname{boxproposition}{Proposition}{Propositions}
\Crefname{boxproposition}{Proposition}{Propositions}
\crefname{boxcorollary}{Corollary}{Corollaries}
\Crefname{boxcorollary}{Corollary}{Corollaries}
\crefname{boxlemma}{Lemma}{Lemmas}
\Crefname{boxlemma}{Lemma}{Lemmas}
\crefname{boxdefinition}{Definition}{Definitions}
\Crefname{boxdefinition}{Definition}{Definitions}
\crefname{boxassumption}{Assumption}{Assumptions}
\Crefname{boxassumption}{Assumption}{Assumptions}
\crefname{boxremark}{Remark}{Remarks}
\Crefname{boxremark}{Remark}{Remarks}

\newtheoremstyle{cmpthmstyle}
  {12pt plus 2pt minus 1pt}{9pt plus 2pt minus 1pt}
  {\itshape}{}{\bfseries}{.}{.6em}{}
\newtheoremstyle{cmpdefstyle}
  {10pt plus 2pt minus 1pt}{8pt plus 2pt minus 1pt}
  {\normalfont}{}{\bfseries}{.}{.6em}{}

\theoremstyle{cmpthmstyle}
\newtheorem{boxtheorem}{Theorem}[section]
\newaliascnt{boxproposition}{boxtheorem}
\newtheorem{boxproposition}[boxproposition]{Proposition}
\aliascntresetthe{boxproposition}
\newaliascnt{boxcorollary}{boxtheorem}
\newtheorem{boxcorollary}[boxcorollary]{Corollary}
\aliascntresetthe{boxcorollary}
\newaliascnt{boxlemma}{boxtheorem}
\newtheorem{boxlemma}[boxlemma]{Lemma}
\aliascntresetthe{boxlemma}

\theoremstyle{cmpdefstyle}
\newaliascnt{boxdefinition}{boxtheorem}

\aliascntresetthe{boxdefinition}
\newaliascnt{boxassumption}{boxtheorem}

\aliascntresetthe{boxassumption}
\newaliascnt{boxremark}{boxtheorem}
\newtheorem{boxremark}[boxremark]{Remark}
\aliascntresetthe{boxremark}
\theoremstyle{plain}

\newif\ifcmpdraftboxes
\cmpdraftboxestrue
\tcbset{
  cmpbase/.style={
    enhanced jigsaw,
    arc=1.15mm,outer arc=1.15mm,
    boxsep=2pt,left=3.05mm,right=3.05mm,
    top=2.05mm,bottom=2.05mm,
    before skip=11pt plus 2pt minus 2pt,
    after skip=11pt plus 2pt minus 2pt,
    opacityback=1,opacityframe=1,
    coltext=black,
    parbox=true
  },
  cmpthm/.style={
    cmpbase,colframe=cmpthmframe,colback=cmpthmback,
    boxrule=1.0pt,leftrule=3.5pt
  },
  cmpprop/.style={
    cmpbase,colframe=cmppropframe,colback=cmppropback,
    boxrule=0.88pt,leftrule=3.1pt
  },
  cmplemma/.style={
    cmpbase,colframe=cmplemmaframe,colback=cmplemmaback,
    boxrule=0.77pt,leftrule=2.6pt
  },
  cmpcor/.style={
    cmpbase,colframe=cmpcorframe,colback=cmpcorback,
    boxrule=0.8pt,leftrule=2.7pt
  },
  cmpdefinition/.style={
    cmpbase,colframe=cmpdefframe,colback=cmpdefback,
    boxrule=0.8pt,leftrule=2.7pt
  },
  cmpassumption/.style={
    cmpbase,colframe=cmpassframe,colback=cmpassback,
    boxrule=0.75pt,leftrule=2.5pt
  },
  cmpremark/.style={
    cmpbase,colframe=cmpremarkframe,colback=cmpremarkback,
    boxrule=0.75pt,leftrule=2.4pt
  }
}
\ifcmpdraftboxes
  \tcolorboxenvironment{boxproposition}{cmpprop}
  \tcolorboxenvironment{boxlemma}{cmplemma}
  \tcolorboxenvironment{boxdefinition}{cmpdefinition}
  \tcolorboxenvironment{boxassumption}{cmpassumption}
  \tcolorboxenvironment{boxremark}{cmpremark}
\fi

\newcommand{\N}{\mathcal N}
\newcommand{\M}{\mathcal M}
\DeclareMathOperator{\Tr}{Tr}
\DeclareMathOperator{\id}{id}
\DeclareMathOperator{\supp}{supp}
\DeclareMathOperator{\ran}{ran}
\DeclareMathOperator{\diag}{diag}

\hypersetup{
  bookmarksdepth=2,
  pdftitle={Quantum capacity of all low-noise channels: exact solution and high orders},
  pdfauthor={Hongyu Mao and Kun Fang}
}

\newcommand{\cT}{\mathcal T}
\newcommand{\cB}{\mathcal B}
\newcommand{\cE}{\mathcal E}
\newcommand{\D}{\mathcal{D}}
\newcommand{\cR}{\mathcal R}
\newcommand{\pH}{p_{\mathrm H}}
\newcommand{\dif}{\mathrm{d}}
\newcommand{\arxiv}[1]{\href{https://arxiv.org/abs/#1}{arXiv:#1}}

\newcommand{\KFG}{K_{\mathrm{KFG}}}
\newcommand{\E}{\mathbb E}
\newcommand{\Bin}{\operatorname{Bin}}
\newcommand{\norm}[1]{\lVert #1\rVert}
\newcommand{\ket}[1]{|#1\rangle}
\newcommand{\bra}[1]{\langle #1|}

\newcommand{\vacD}{\mathcal J}
\title{\bfseries Quantum capacity of all low-noise channels:\\ exact solution and high orders}
\author{Hongyu Mao}
\author{Kun Fang\thanks{\href{mailto:kunfang@cuhk.edu.cn}{kunfang@cuhk.edu.cn}}}
\affil{School of Data Science, The Chinese University of Hong Kong, Shenzhen,
       Guangdong, 518172, China}
\date{\vspace{-1.4em}December 16, 2026}
\crefname{appendix}{Appendix}{Appendices}
\Crefname{appendix}{Appendix}{Appendices}
\definecolor{ovLine}{HTML}{505D73}
\definecolor{ovEdge}{HTML}{8585A1}
\definecolor{ovTop}{HTML}{F8F8FB}
\begin{document}
\maketitle
\vspace{-.75em}
\begin{abstract}
Quantum capacity is the highest asymptotic rate at which a noisy channel can
reliably transmit quantum information. Computing this rate is notoriously challenging because
the general capacity formula requires optimizing coherent information over
arbitrarily many channel uses. We prove that this regularization is unnecessary
for all low-noise channels, yielding an exact single-letter formula for their
quantum capacity. At fixed error, we show that the optimal rates of entanglement
transmission and entanglement generation admit the same second-order expansion. Moreover, for low-noise depolarizing channels, we determine the exact
third-order expansion of its capacity and prove that stabilizer codes attain the optimal expansion
in every dimension.
\end{abstract}

\begingroup
\hypersetup{linktoc=all,linkcolor=paperlink}
\linespread{0.95}\small
\setcounter{tocdepth}{1}
\tableofcontents
\endgroup

\section{Introduction and main results}\label{sec:intro}
How many qubits can we transmit over $n$ uses of a noisy quantum channel
at fixed error? Joint inputs can yield more coherent information than
any product input, making even the asymptotic rate difficult to compute.
We show that sufficiently accurate recovery rules out this gain and
determines the correction of order $\sqrt n$. For depolarizing channels we also determine the
logarithmic term over a larger noise interval and show that stabilizer
codes are optimal through third order.

\subsection{Second order near reversible channels}\label{sec:intro-stable}
For a channel $\N\colon A\to B$ with input dimension $d\ge2$, we measure
noise by the smallest error achievable by a recovery channel $\cR$,
\begin{align}
 r_{\rm rec}(\N)&:=\min_{\cR:B\to A}
       \tfrac12\|\cR\circ\N-\id_d\|_\diamond .
 \label{eq:rec}
\end{align}
A reversible channel has $r_{\rm rec}(\N)=0$. We allow any finite output dimension.

Let $I_c(\rho,\N)=S(\N(\rho))-S(\N^c(\rho))$ be the coherent information
in bits, where $\N^c$ is complementary to $\N$. The Lloyd--Shor--Devetak
quantum coding theorem \cite{lloyd,shor,dev} gives the unassisted quantum capacity in qubits per use,
\begin{align}
 Q(\N)&=\sup_{n\ge1}\frac1n Q^{(1)}(\N^{\otimes n}),\qquad
 Q^{(1)}(\N)=\max_\rho I_c(\rho,\N).
 \label{eq:q}
\end{align}

For $0<\epsilon<1$, let $M^*(\N,n,\epsilon)$ be the largest message dimension
$K$ achievable without assistance over $n$ uses of $\N$ \cite{tbr}. The final
reference and receiver state $\rho$ must satisfy
$\langle\Phi_K|\rho|\Phi_K\rangle\ge1-\epsilon$, where
$|\Phi_K\rangle=K^{-1/2}\sum_{i=1}^K|i\rangle|i\rangle$.

In \emph{entanglement transmission}, the sender encodes half of
$|\Phi_K\rangle$ into the $n$ inputs. In \emph{entanglement generation},
the sender may prepare any joint state of the reference and inputs.
We optimize $M^*(\N,n,\epsilon)$ separately for each task, allowing
arbitrary encoders and joint decoders.

Let $\Phi$ denote the standard normal distribution function.

\begin{tcolorbox}[cmpthm]
\begin{boxtheorem}[Second order near reversible channels]\label{thm:stable}
Let $\N\colon A\to B$ have input dimension $d\ge2$ and suppose
$r_{\rm rec}(\N)\le10^{-5}/d$. Then a full-rank state $\sigma$ uniquely
maximizes $I_c(\cdot,\N)$, and
\begin{align}
 Q(\N)&=Q^{(1)}(\N)=I_c(\sigma,\N).
 \label{eq:stability}
\end{align}
Let $\psi_{RA}$ purify $\sigma$ and set
$\omega_{RB}=(\id_R\otimes\N)(\psi_{RA})$.
The dispersion in squared bits is
\begin{align}
 V(\N)&=\Tr\omega_{RB}\big[\log_2\omega_{RB}
       -\log_2(I_R\otimes\omega_B)-Q(\N)I\big]^2 .
 \label{eq:nr-disp}
\end{align}
For both entanglement transmission and entanglement generation over $n$
uses of $\N$, at fixed $0<\epsilon<1$ and as $n\to\infty$,
\begin{align}
 \log_2 M^*(\N,n,\epsilon)
 &=nQ(\N)+\sqrt{nV(\N)}\,\Phi^{-1}(\epsilon)+O(\log_2 n).
 \label{eq:nr-second}
\end{align}
If $V(\N)=0$, the remainder is $O(1)$. Both bounds are uniform for
$\epsilon$ in compact subsets of $(0,1)$.

\par\medskip
{\color{cmpthmframe!45}\hrule height .5pt}
\medskip\noindent
\textup{\textbf{Extension to finite products.}}
The same conclusions hold for any fixed product $\M=\bigotimes_{i=1}^m\N_i$
where each factor has input dimension $d_i\ge2$ and satisfies
$r_{\rm rec}(\N_i)\le10^{-5}/d_i$. Repetitions are allowed. The unique maximizer
of $I_c(\cdot,\M)$ is $\bigotimes_i\sigma_i$, where $\sigma_i$ maximizes
$I_c(\cdot,\N_i)$. In $M^*(\M,n,\epsilon)$, $n$ counts uses of the entire product. Equation~\eqref{eq:nr-second} holds with
$Q(\M)=Q^{(1)}(\M)=\sum_i Q(\N_i)$ and $V(\M)=\sum_i V(\N_i)$.
\end{boxtheorem}
\end{tcolorbox}

\subsection{Third order for depolarizing channels}\label{sec:intro-finite}\label{sec:intro-capacity}
The channel $\D_{p,d}$ applies the identity with probability $1-p$ and
each nonidentity Weyl operator with probability $p/(d^2-1)$.
Its hashing rate \cite{bdsw,dev} is
\begin{align}
 h_d(p)&=\log_2 d-h_{\rm bin}(p)-p\log_2(d^2-1),
 \label{eq:hash}
\end{align}
where $h_{\rm bin}$ is the binary entropy in bits.
For $0<p<1$, the information content of a Weyl error is $-\log_2(1-p)$
for the identity and $-\log_2(p/(d^2-1))$ otherwise. Its variance in
squared bits is
\begin{align}
 v_d(p)&=p(1-p)\left(\log_2\frac{(1-p)(d^2-1)}p\right)^2 .
 \label{eq:dispersion}
\end{align}
We set $v_d(0)=v_d(1)=0$ by continuity.
The maximally mixed input $\pi=I/d$ has coherent information $h_d(p)$.
For qubits, Leditzky, Leung, and Smith \cite{lls} showed that
$Q(\D_{p,2})-h_2(p)=O(p^2\log_2(1/p))$ as $p\to0^+$. Does this gap
vanish on an entire interval?

Since $r_{\rm rec}(\D_{p,d})=p$ for $0\le p\le1-d^{-2}$,
\cref{thm:stable} already gives the rate $h_d(p)$ and dispersion
$v_d(p)$ for $0<p\le10^{-5}/d$ (\cref{sec:comparison-exact}).
Conditioning on the number of Weyl errors gives the logarithmic term
and proves optimality of hashing over a larger interval.

\begin{tcolorbox}[cmpcor,boxrule=1pt,leftrule=3.5pt]
\begin{boxtheorem}[Third order for depolarizing channels]\label{thm:third}
Fix an integer $d\ge2$, $0<p<\pH(d)$ and $0<\epsilon<1$. For both
entanglement transmission and entanglement generation, as $n\to\infty$,
\begin{align}
 \log_2 M^*(\D_{p,d},n,\epsilon)
 &=n h_d(p)+\sqrt{nv_d(p)}\,\Phi^{-1}(\epsilon)
   +\tfrac12\log_2 n+O(1).
 \label{eq:third}
\end{align}
For both tasks, a sequence of stabilizer codes over $\mathbb Z_d$ with
minimum-weight syndrome decoding attains this expansion. The remainder
is bounded for fixed $d,p,\epsilon$. The Haar comparison determines
$\pH(d)$ as the unique root of \eqref{eq:haarroot} in
$(0,1-d^{-2})$. In particular,
\begin{align}
 \pH(2)&=0.04317166\ldots,\qquad \lim_{d\to\infty}d\,\pH(d)=1 .
 \label{eq:haar-asymptotic}
\end{align}
\end{boxtheorem}
\tcblower
\begin{boxcorollary}[Exact capacity at low noise]\label{cor:depol}
For every integer $d\ge2$, every $0\le p\le\pH(d)$ and every blocklength $n\ge1$,
\begin{align}
 Q(\D_{p,d})&=\frac1n Q^{(1)}(\D_{p,d}^{\otimes n})=h_d(p).
 \label{eq:exact}
\end{align}
Stabilizer codes achieve this capacity with vanishing error.
The input $\pi^{\otimes n}$ maximizes coherent information and is the
unique maximizer for $p<\pH(d)$.
\end{boxcorollary}
\end{tcolorbox}

The threshold $\pH(d)$ comes from one Haar comparison valid for every $d$.
For sharper bounds in dimensions two to four, see \cref{rem:larger-intervals}.

\Needspace{10\baselineskip}
\subsection{Paper structure}\label{sec:intro-proofs}\label{sec:intro-extensions}
Both proofs compare the second moments of measurements on the input
and the receiver. Near reversibility, this comparison controls the gain
in coherent information. For depolarizing noise, it bounds the fidelity
of a code conditional on the number of errors.

\begin{figure}[H]
\centering
\begingroup
\hypersetup{linkcolor=black,citecolor=black}
\begin{tikzpicture}[
  x=1cm,y=1cm,font=\small,align=center,line cap=round,line join=round,
  panel/.style={rounded corners=3pt,line width=.7pt,inner xsep=2mm,
    inner ysep=1.8mm,draw=ovEdge,fill=ovTop},
  half/.style={panel,text width=7.02cm},
  wide/.style={panel,text width=14.92cm},
  flow/.style={draw=ovLine,line width=.8pt,-{Latex[length=5pt,width=4pt]}}
]
\node[wide] (shared) at (0,0)
  {\textbf{Key ingredients for the proofs \enspace$\cdot$\enspace Section~\ref{sec:transfer}}\\[2pt]
   Stationary inputs, comparison of second moments and Haar measurements};
\node[half,draw=cmpthmframe,minimum height=2.48cm] (general) at (-3.95,-2.43)
  {\textbf{Near reversibility}\\[3pt]
   Sections~\ref{sec:stationary-recovery}--\ref{sec:strict} \enspace$\cdot$\enspace Strict comparison\\
   A unique input maximizes coherent information.\\[3pt]
   Sections~\ref{sec:nr-ref}--\ref{sec:nr-direct} \enspace$\cdot$\enspace Normal approximation\\
   Varying the reference controls the variance.};
\node[half,draw=cmpcorframe,minimum height=2.48cm] (weyl) at (3.95,-2.43)
  {\textbf{Depolarizing noise}\\[3pt]
   Section~\ref{sec:codes} \enspace$\cdot$\enspace Stabilizer coding\\
   The decoder selects a minimum-weight error.\\[3pt]
   Sections~\ref{sec:weighttransfer}--\ref{sec:haar-main} \enspace$\cdot$\enspace Fixed-weight converse\\
   The Haar bound covers all codes for $p<\pH(d)$.};
\node[half,fill=cmpthmback,draw=cmpthmframe,minimum height=3.42cm] (second) at (-3.95,-6.04)
  {\textbf{Theorem~\ref{thm:stable} \enspace$\cdot$\enspace Second order}\\[6pt]
   $r_{\rm rec}(\N)\le10^{-5}/d$\\[3pt]
   $Q(\N)=I_c(\sigma,\N)$\\[3pt]
   $nQ+\sqrt{nV}\,\Phi^{-1}(\epsilon)+O(\log n)$\\[7pt]
   $Q$ and $V$ add under finite products.};
\node[half,fill=cmpcorback,draw=cmpcorframe,minimum height=1.42cm] (third) at (3.95,-5.04)
  {\textbf{Theorem~\ref{thm:third} \enspace$\cdot$\enspace Third order}\\[3pt]
   $nh_d+\sqrt{nv_d}\,\Phi^{-1}(\epsilon)+\tfrac12\log_2 n+O(1)$};
\node[half,fill=cmpcorback,draw=cmpcorframe,minimum height=1.34cm] (exact) at (3.95,-7.08)
  {\textbf{Corollary~\ref{cor:depol} \enspace$\cdot$\enspace Exact capacity}\\[3pt]
   $Q(\D_{p,d})=h_d(p)$ for $0\le p\le\pH(d)$};
\draw[flow] (shared.south -| general.north) -- (general.north);
\draw[flow] (shared.south -| weyl.north) -- (weyl.north);
\draw[flow] (general) -- (second);
\draw[flow] (weyl) -- (third);
\draw[flow] (third) -- node[right=2mm,font=\footnotesize]{Leading term} (exact);
\node[wide] at (0,-8.73)
  {\textbf{Higher noise \enspace$\cdot$\enspace Appendices~\ref{sec:general}--\ref{app:num}}
   \qquad Qubit capacity bounds and numerical verification};
\end{tikzpicture}
\endgroup
\caption{Proofs of the two expansions for $\log_2 M^*(\N,n,\epsilon)$.
For depolarizing noise, stabilizer codes match the unrestricted converse
through third order. The leading term gives the hashing rate.
\Cref{prop:threshold-interval} extends the capacity formula to the endpoints
and gives uniqueness below $\pH(d)$.}
\label{fig:overview}
\end{figure}
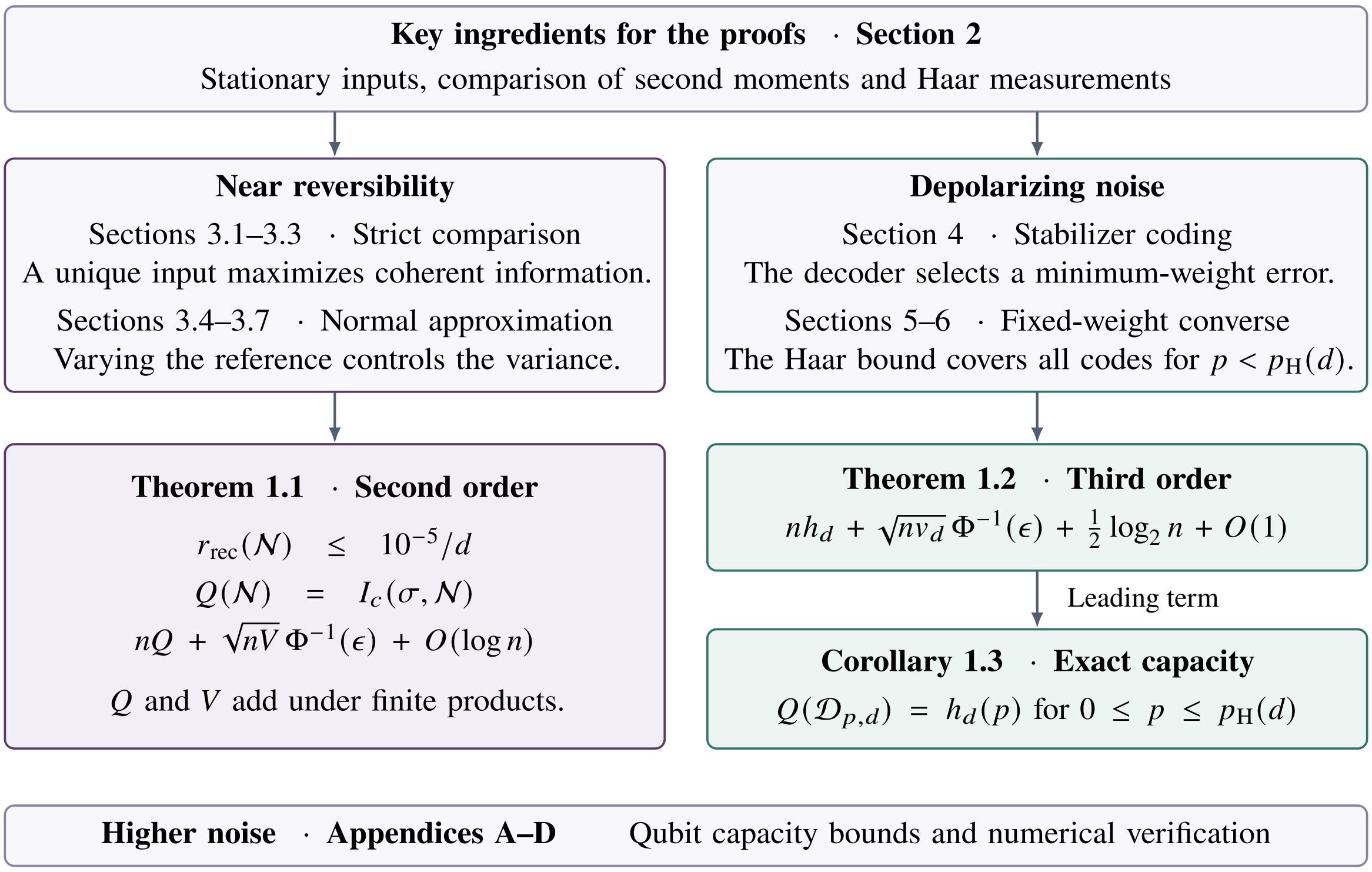

\paragraph{Near reversibility.}
At the unique optimizer $\sigma$, the observable $L_\sigma$ in
\eqref{eq:nr-obs} has the same mean for every code, but correlated
inputs can change the variance. We vary the reference near $\sigma$
to compensate for this change (\cref{sec:nr-ref,sec:nr-clt}).
A random subspace achieves the matching second-order term and gives
a bounded remainder at zero dispersion (\cref{sec:nr-direct}).

\paragraph{Depolarizing noise.}
For a Weyl error $J$ with law $q$ (\cref{sec:comparison-exact}),
$L_\pi$ has the law of $\log_2(dq_J)$ with mean $h_d(p)$ and variance
$v_d(p)$. Let $k$ be the $(1-\epsilon)$-quantile of the error count
$\Bin(n,p)$ and $N_k=\binom nk(d^2-1)^k$. A cutoff $k+O(1)$ gives
stabilizer codes of dimension within a constant factor of $d^n/N_k$.
A matching converse for arbitrary codes follows from a fidelity bound
at each weight near the mean (\cref{lem:stabilizer,lem:inversion}).
Stirling's formula for $N_k$ gives the term $\tfrac12\log_2 n$.

Conditioning on $k$ errors costs a factor of order $\sqrt n$.
In \cref{sec:weighttransfer} we cancel it with two factors of order
$n^{-1/4}$, one from each side of an inner product.
A strict comparison of Haar second moments in \cref{sec:haar-main}
makes this cancellation possible for every $d\ge2$ and $0<p<\pH(d)$.

For qubits, Ostrev \cite[Theorem~9]{ostrev} obtained the third-order
expansion for identifying the full Pauli error from a stabilizer syndrome.
Lyu and He \cite{lyu-he} proved first-order optimality of hashing among
qubit stabilizer codes over a larger noise interval. Our converse covers
all codes, including degenerate codes that correct distinct errors with
the same logical action. For fixed $d$, $0<p<\pH(d)$ and $0<\epsilon<1$,
restricting to stabilizer codes costs at most $O(1)$ in $\log_2 M^*$.

\ifcmpdraftboxes
  \tcolorboxenvironment{boxtheorem}{cmpthm}
  \tcolorboxenvironment{boxcorollary}{cmpcor}
\fi
\Needspace{9\baselineskip}
\section{Key ingredients for the proofs}\label{sec:transfer}
We express the gain in coherent information relative to a stationary input
in terms of distinguishability at the two outputs. We then reduce
the comparison of joint outputs to single-use inequalities.

\subsection{Stationary inputs and relative entropy}\label{sec:stationary-tools}
All systems are finite dimensional. We measure the von Neumann entropy
$S(\rho)=-\Tr\rho\log_2\rho$ and the conditional entropy $S(A|B)=S(AB)-S(B)$
in bits. We use nats for the Shannon entropy $H(q)=-\sum_i q_i\ln q_i$,
its binary case $H_{\rm bin}$ and the relative entropy $D(\rho\Vert\sigma)=\Tr\rho(\ln\rho-\ln\sigma)$.
We set $0\log_2 0=0\ln0=0$ and define operator logarithms and inverses on
the support, extending them by zero on the kernel. In \eqref{eq:nr-disp},
the difference of logarithms acts on the ambient space before squaring. If $\supp\rho\nsubseteq\supp\sigma$, we set $D(\rho\Vert\sigma)=+\infty$.

We write $\langle X,Y\rangle_{\rm HS}=\Tr(X^\dagger Y)$ and use $\Phi^*$ for
the adjoint of a map $\Phi$ in this inner product. The norms $\|\cdot\|_1$,
$\|\cdot\|_2$ and $\|\cdot\|_\infty$ on operators are the trace, Hilbert--Schmidt
and operator norms, respectively. We omit the dimension of the identity $I$ when the
tensor factors specify it. For a channel, reference state or isometry, a subscript
$n$ denotes the $n$th tensor power, as in $V_n=V^{\otimes n}$.

Call a faithful input $\sigma$ stationary if the derivative of
$I_c(\cdot,\N)$ at $\sigma$ vanishes in every traceless Hermitian
direction. For such a $\sigma$, put $\Theta=\N(\sigma)$ and
$\Sigma=\N^c(\sigma)$. Every input $\rho$ satisfies
\begin{align}
 I_c(\rho,\N)-I_c(\sigma,\N)
 &=\frac{D(\N^c(\rho)\Vert\Sigma)-D(\N(\rho)\Vert\Theta)}{\ln 2}.
 \label{eq:gain}
\end{align}
Indeed, stationarity makes $(\N^c)^*(\ln\Sigma)-\N^*(\ln\Theta)$
a scalar multiple of $I$. Taking the expectation in $\sigma$
identifies the scalar as $(\ln 2)I_c(\sigma,\N)$.
Expanding the two divergences gives \eqref{eq:gain}, with the
support inclusions ensured by faithfulness. The logarithm of a
tensor product is the sum of the local logarithms on its support,
so products of stationary inputs are stationary.

By \eqref{eq:q}, $I_c(\sigma,\N)=Q(\N)$ holds exactly when the receiver
divergence in \eqref{eq:gain} dominates the environment divergence for
every tensor power and every joint input, with reference $\sigma^{\otimes n}$.

\paragraph{Independent replacement.}
Both proofs use the following contraction to establish uniqueness.

Consider a state $\xi$ and a product reference $\tau=\bigotimes_i\tau_i$ with
$\supp\xi\subseteq\supp\tau$. Include each site independently in a random set $S$
with probability $\lambda$. Conditional on $S$, retain $\xi_S$ and replace the other
sites by their reference states. Let $\xi'$ be the average output. Writing
$S_{<i}=S\cap\{1,\ldots,i-1\}$, we obtain
\begin{align}
 D(\xi'\Vert\tau)
 &\le\mathbb E_S D(\xi_S\Vert\tau_S)
 =\mathbb E_S\sum_{i\in S} D(\xi_{S_{<i}\cup\{i\}}\Vert\xi_{S_{<i}}\otimes\tau_i)
 \notag\\
 &\le\lambda\sum_i D(\xi_{\le i}\Vert\xi_{<i}\otimes\tau_i)
 =\lambda D(\xi\Vert\tau).
 \label{eq:replacement}
\end{align}
Convexity gives the first inequality, and both equalities follow by
telescoping. For the second inequality, trace out the predecessors of $i$ outside
$S$ in both arguments of $D(\xi_{\le i}\Vert\xi_{<i}\otimes\tau_i)$. Data processing
bounds the term for $i\in S$ by this relative entropy. Averaging gives the factor
$\Pr\{i\in S\}=\lambda$.

\subsection{Transferring a test to the receiver}\label{sec:test-transfer}
Suppose an environment test on many copies of a block distinguishes a
given input from the reference input. If a receiver test can attain
the same error exponent, then the receiver relative entropy is at least
as large. The following criterion applies to any two channels with
a common input.

\begin{boxlemma}[Test transfer]\label{lem:stein}
Let $\cB$ and $\cE$ be channels with common input $A$ and outputs $B$ and $E$,
respectively. Fix a Stinespring isometry $V\colon A\to B\otimes B'$ for $\cB$ and a
faithful input state $\sigma$. Set $\Theta=\cB(\sigma)$ and $\Sigma=\cE(\sigma)$.
Suppose that for every $n\ge1$ and every test $0\le H\le I$ on $E^{\otimes n}$ there
exist a contraction $C\colon A^{\otimes n}\to(B\otimes B')^{\otimes n}$ and a
positive operator $Y$ on $B^{\otimes n}$ such that
\begin{align}
 V_n^\dagger C&=\cE_n^*(H),\qquad
 CC^\dagger\le Y\otimes I,\qquad
 \Tr\Theta_nY\le\Tr\Sigma_n H .
 \label{eq:stein}
\end{align}
Then for every $n$ and joint input $\rho$,
\begin{align}
 D(\cE_n(\rho)\Vert\Sigma_n)&\le D(\cB_n(\rho)\Vert\Theta_n).
 \label{eq:transfer-rel}
\end{align}
\end{boxlemma}

\begin{proof}
Write $\omega=\cE_n(\rho)$ and $\xi=\cB_n(\rho)$. The hypotheses do not require
$Y\le I$. For $t>0$, use the spectral projection $R=\{Y\ge tI\}$ as the receiver
test. We claim that
\begin{align}
 \Tr\omega H
 &=\langle V_n\sqrt\rho,C\sqrt\rho\rangle_{\rm HS}
 \le\sqrt{\Tr\xi R}+\sqrt t,\qquad
 \Tr\Theta_n R\le t^{-1}\Tr\Sigma_n H .
 \label{eq:test-errors}
\end{align}
The first identity follows from $V_n^\dagger C=\cE_n^*(H)$. Split the inner
product using the projection $R\otimes I$ and its complement. By Cauchy--Schwarz,
the first contribution has modulus at most $\sqrt{\Tr\xi R}$, since $\|(R\otimes
I)V_n\sqrt\rho\|_2^2=\Tr\xi R$ and $\|C\|_\infty\le1$. The second has modulus at
most $\sqrt t$, since $CC^\dagger\le Y\otimes I$ implies $\|((I-R)\otimes
I)C\|_\infty\le\sqrt t$. The bound on $\Tr\Theta_n R$ follows from $tR\le Y$ and
\eqref{eq:stein}.

Now repeat the fixed block $m$ times. Since $\sigma$ is faithful, $\rho\le
c\sigma^{\otimes n}$ for some finite $c$, so $\supp\omega\subseteq\supp\Sigma_n$. On
$\supp\Sigma_{nm}$ set $\delta=m^{-1/4}$ and take $H=GPG$, with
\begin{align}
 P&=\{\omega^{\otimes m}\ge e^{-m((\ln 2)S(\omega)+\delta)}I\},\qquad
 G=\{\Sigma_{nm}\le e^{m(\Tr\omega\ln\Sigma_n+\delta)}I\}.
\end{align}
Under $\omega^{\otimes m}$, each spectral measurement accepts with
probability $1-o(1)$. In each eigenbasis, the sample mean of the natural
logarithms of the eigenvalues has variance $O(1/m)$. Chebyshev's inequality applies with
tolerance $\delta$. No commutativity is needed. Since $\|(I-G)\sqrt{\omega^{\otimes
m}}\|_2=o(1)$, the triangle inequality gives $\Tr\omega^{\otimes
m}H=\|PG\sqrt{\omega^{\otimes m}}\|_2^2=1-o(1)$. On $\supp H\subseteq\ran G$, the
eigenvalue bound defining $G$ applies. Together with $\Tr
H\le\operatorname{rank}P\le e^{m((\ln 2)S(\omega)+\delta)}$, it gives
\begin{align}
 \Tr\Sigma_{nm}H&\le e^{-m(D(\omega\Vert\Sigma_n)-2\delta)} .
\end{align}
Apply \eqref{eq:test-errors} at blocklength $nm$ with $t=1/m$. The receiver
then accepts with probabilities $a_m=\Tr\xi^{\otimes m}R\to1$ and
$b_m=\Tr\Theta_{nm}R\le m\Tr\Sigma_{nm}H$. Data processing under this binary
measurement and the binary entropy bound $H_{\rm bin}\le\ln 2$ give $mD(\xi\Vert\Theta_n)\ge-a_m\ln
b_m-\ln2$. Divide by $m$ and let $m\to\infty$. Since $2\delta+(\ln m)/m\to0$, the
bound on $b_m$ yields \eqref{eq:transfer-rel}.
\end{proof}

\subsection{From single-use moments to joint tests}\label{sec:moment-main}
In the setting of \cref{lem:stein}, define $\mathcal
L(F)=\cE^*(\Sigma^{-1/4}F\Sigma^{-1/4})$ for matrices $F$ on $\supp\Sigma$. Since
$\sigma$ is faithful, every output of $\cE$ is supported on $\supp\Sigma$. Thus a
test $H$ on $E$ gives a matrix $F=\Sigma^{1/4}H\Sigma^{1/4}$ with $\mathcal
L(F)=\cE^*(H)$ and
\begin{align}
 \|\Sigma^{1/4}H\Sigma^{1/4}\|_2^2
 &=\langle H\Sigma^{1/2},\Sigma^{1/2}H\rangle_{\rm HS}
 \le\Tr\Sigma H^2\le\Tr\Sigma H .
 \label{eq:weight}
\end{align}
The inequalities follow from Cauchy--Schwarz and $H^2\le H$. We represent
$\mathcal L(F)$ as a first moment on the input. Its second moment will bound
$\mathcal L(F)\mathcal L(F)^\dagger$ from above. We then compare that second moment,
after applying $V$, with a receiver moment whose expectation in $\Theta$ is at most
$\|F\|_2^2$. For the comparison to extend to joint tests, we impose the bounds on
every matrix $F$, including non-Hermitian ones.

\begin{boxlemma}[Comparison of second moments]\label{lem:measure}
In the setting of \cref{lem:stein}, let $P$ and $R$ be positive operator-valued
measures on $A$ and $B$, respectively. Assume $\int P=I$ and allow $R$ to be
unnormalized. Let $g_\omega$ and $f_x$ be complex linear functionals on the matrices
on $\supp\Sigma$, indexed by the outcomes of $P$ and $R$, respectively. Suppose
$\int g_\omega(F)P(\dif\omega)=\mathcal L(F)$ for every $F$. Define
\begin{align}
 A(F)&=\int|g_\omega(F)|^2 P(\dif\omega),\qquad
 U_B(F)=\int|f_x(F)|^2 R(\dif x).
 \label{eq:inputmoment}
\end{align}
Assume that for every $F$,
\begin{align}
 VA(F)V^\dagger&\le U_B(F)\otimes I,\qquad
 \Tr\Theta U_B(F)\le\|F\|_2^2 .
 \label{eq:twoorder}
\end{align}
Take any finite product of channel pairs satisfying these hypotheses, with the
product reference state. Denote the product channels and reference outputs by
$\cB,\cE$ and $\Theta,\Sigma$, respectively. Then for every joint input $\rho$,
\begin{align}
 D(\cE(\rho)\Vert\Sigma)&\le D(\cB(\rho)\Vert\Theta).
 \label{eq:rel}
\end{align}
\end{boxlemma}

\begin{proof}
Use product measures and tensor products of the scalar functionals. Linearity
extends the first moment identity from simple tensors to every joint matrix $F$. The
trace bound in \eqref{eq:twoorder} says that $F\mapsto f_\cdot(F)$ is a contraction
from Hilbert--Schmidt space to the space $L^2$ for the measure $\Tr\Theta R(\dif
x)$. Tensor products of these contractions give the trace bound for the product
channels.

For the operator inequality, replace the input moments by receiver moments one
site at a time. At a given site, fix all other outcomes and apply the corresponding
functionals to $F$, using $f_x$ at sites already replaced and $g_\omega$ at the
others. The resulting matrix at the chosen site need not be Hermitian. Apply
\eqref{eq:twoorder} to this matrix, tensor both sides with the positive operator
weights at the other sites, and integrate. Repeating this step proves the operator
inequality for arbitrary joint $F$.

For a joint test $H$, set $F=\Sigma^{1/4}H\Sigma^{1/4}$, $L=\mathcal L(F)$ and
$Y=U_B(F)$, with all maps now taken on the product. Expanding the square gives
\begin{align}
 A(F)-LL^\dagger
 &=\int(g_\omega(F)I-L)P(\dif\omega)(g_\omega(F)I-L)^\dagger\ge0,\notag\\
 VLL^\dagger V^\dagger&\le VA(F)V^\dagger\le Y\otimes I,\qquad
 \Tr\Theta Y\le\|F\|_2^2 .
 \label{eq:cq-transfer}
\end{align}
The first line uses $\int P=I$ and the first moment identity. Since
$L=\cE^*(H)$ is a positive contraction, $C=VL$ is a contraction with $V^\dagger C=L$
and $CC^\dagger\le Y\otimes I$. Equation \eqref{eq:weight} gives $\Tr\Theta
Y\le\Tr\Sigma H$. The same construction works for every repetition of the product,
so \cref{lem:stein} proves \eqref{eq:rel}.
\end{proof}

\subsection{Moments of the Haar measurement}\label{sec:haar-tools}
We use the following moment identities in \cref{sec:hybrid,sec:haar-main}. Let $c\in\mathbb C$, let $T$ be a traceless $d\times d$
matrix and set $s=\Tr T^\dagger T$ and $\gamma=(d+1)/(d+2)$.
For Haar probability measure $\mu$ on rank-one projections $P$, write
$\dif M(P)=d\,P\,\dif\mu(P)$, $g_P(c,T)=c+(d+1)\Tr(PT)$ and
$M(c,T)=\int |g_P(c,T)|^2\dif M(P)$.
The first two moments of the measurement are
\begin{align}
 \int g_P(c,T)\dif M(P)&=cI+T,\notag\\
 M(c,T)&=|c|^2 I+\bar c T+cT^\dagger+\gamma(sI+T^\dagger T+TT^\dagger).
 \label{eq:M}
\end{align}
Indeed, unitary invariance and normalization give $\int P^{\otimes
j}\dif\mu(P)=\Pi_{\rm sym}^{(j)}/\binom{d+j-1}{j}$ for $j=1,2,3$, where $\Pi_{\rm
sym}^{(j)}$ projects onto the symmetric subspace. In the quadratic term,
permutations fixing the $T$ or $T^\dagger$ factor contribute zero by tracelessness.
Swapping those two factors gives $sI$, and the two three-cycles give $T^\dagger T$
and $TT^\dagger$.

\section{Second-order capacity for near reversible channels}\label{sec:second}
We prove \cref{thm:stable} without any symmetry assumption on the channel.
To quantify the range of the capacity formula, define the stability
radius in input dimension $d$ by
\begin{align}
 R_d&:=\inf\{r_{\rm rec}(\N)\mid
   \dim A=d,\ Q(\N)>Q^{(1)}(\N)\}.\label{eq:radius}
\end{align}
The infimum ranges over channels with arbitrary finite output dimension
for which regularization improves the rate in \eqref{eq:q},
with $\inf\varnothing=+\infty$.
\Cref{thm:stable} gives $R_d\ge10^{-5}/d$.

\textbf{Proof outline.}
We prove the single-channel statement and its extension together.
We find a stationary input for each channel and show that the product
of these inputs uniquely maximizes coherent information
(\cref{sec:stationary-recovery,sec:hybrid,sec:strict}). The strict
inequality that proves uniqueness also lets us adjust the reference
state in the converse for arbitrary codes
(\cref{sec:nr-ref,sec:nr-cut,sec:nr-clt}). The second-order lower
bound follows from Beigi, Datta, and Leditzky
\cite[Theorem~3.5]{bdl}. Our direct proof in \cref{sec:nr-direct}
also gives a bounded remainder at zero dispersion.

Under the recovery hypothesis of \cref{thm:stable}, we compare the two
divergences in \eqref{eq:gain} even after recovery followed by independent
replacement of each recovered output by its reference state with
probability $0.01$. The contraction in \eqref{eq:replacement} then
makes the original comparison strict for every $\rho\ne\sigma$.

\Needspace{10\baselineskip}
\subsection{A stationary input with a spectral bound}\label{sec:stationary-recovery}
The measurement in \cref{sec:hybrid} requires a lower bound on
the smallest eigenvalue of the reference input. We impose the
bound as a constraint and prove that every constrained maximizer
lies in the interior.

Fix one factor $\N$ with input dimension $d$. Choose a recovery
channel $\cR$ such that $\cT=\cR\circ\N$ satisfies
$\tfrac12\|\cT-\id_d\|_\diamond\le\delta_d:=10^{-5}/d$.
Here $\delta_d$ bounds the recovery error of one factor, whereas
$\epsilon$ is the allowed error of an $n$-use code.
Compose dilations of $\N$ and $\cR$ to obtain a complement
$\cE=\cT^c$. Tracing out the recovery environment from $\cE$
gives $\N^c$. For every input state $\rho$, we have
\begin{align}
 \lambda_{\max}(\cE(\rho))&\ge
 \sum_i|\Tr(\rho K_i)|^2\ge 1-\delta_d ,\label{eq:rec-fidelity}
\end{align}
where $K_i$ are Kraus operators of $\cT$. To see this, apply
$\cT$ to the input part of a purification of $\rho$. The resulting
state has the same nonzero spectrum as $\cE(\rho)$. Its overlap
with the initial purification equals the sum in \eqref{eq:rec-fidelity}
and is at least $1-\delta_d$ by the diamond norm bound.

\begin{boxlemma}[Interior maximizer]\label{lem:rec-interior}
Every maximizer of $I_c(\rho,\N)$ subject to $\rho\ge I/(2d)$
satisfies $\rho>I/(2d)$. In particular, $\N$ admits a faithful
stationary input $\sigma>I/(2d)$.
\end{boxlemma}

\begin{proof}
By compactness a constrained maximizer exists. Write its spectral
decomposition as $\rho=\sum_i p_i\psi_i$ with rank-one projections
$\psi_i$. Set
\begin{align}
 g_i&=D(\N(\psi_i)\Vert\N(\rho))
       -D(\N^c(\psi_i)\Vert\N^c(\rho)).
\end{align}
On each pure input $\psi_i$, the receiver and environment
entropies coincide. Hence the derivative of $I_c(\cdot,\N)$ at
$\rho$ along $\psi_i-\psi_j$ is $(g_i-g_j)/\ln 2$. Choose $j$ with $p_j$
maximal. Data processing and nonnegativity of relative entropy give
$g_j\le D(\psi_j\Vert\rho)=-\ln p_j\le\ln d$.

Suppose $p=p_i=1/(2d)$. The test $\psi_i$ accepts $\cT(\psi_i)$
with probability at least $1-\delta_d$ and $\cT(\rho)$ with
probability at most $p+\delta_d$. Writing $H_{\rm bin}$ for binary entropy in nats,
we obtain by data processing
\begin{align}
 D(\N(\psi_i)\Vert\N(\rho))
 &\ge (1-\delta_d)\ln\frac1{p+\delta_d}-H_{\rm bin}(\delta_d).
\end{align}
To bound the environment divergence, put $\omega_0=\cE(\psi_i)$
and $\omega_1=\cE((\rho-p\psi_i)/(1-p))$.
Let $u$ be a unit eigenvector for the largest eigenvalue of
$(\omega_0+\omega_1)/2$. By \eqref{eq:rec-fidelity},
$a_k=\langle u|\omega_k|u\rangle\ge1-2\delta_d$ for $k=0,1$.
By rotating the purifying systems, choose purifications
$|\phi_k\rangle=\sqrt{a_k}|u,0\rangle+|r_k\rangle$ with
$|r_k\rangle\perp|u,0\rangle$. Hence
$|\langle\phi_0|\phi_1\rangle|\ge1-4\delta_d$.

The mixture of these purifications with weights $p,1-p$ has rank
at most two. The product of its two largest eigenvalues is at most
$p(1-p)[1-(1-4\delta_d)^2]\le8p\delta_d$. Since the larger eigenvalue
is at least $1/2$, the smaller is at most $16p\delta_d$.
By data processing, the Holevo information of $\{(p,\omega_0),(1-p,\omega_1)\}$
is bounded by the entropy of the mixture in nats. Keeping the
first term in the relative entropy expression for this information
and tracing out the recovery environment gives
\begin{align}
 pD(\N^c(\psi_i)\Vert\N^c(\rho))
 &\le pD(\omega_0\Vert\cE(\rho))\le H_{\rm bin}(16p\delta_d).
\end{align}
Combining the two bounds with $H_{\rm bin}(x)\le x\ln(e/x)$ gives
\begin{align}
 \ln(2d)-g_i&\le\ln(1+2d\delta_d)+\delta_d\ln(2d)
 +\delta_d\ln(e/\delta_d)+16\delta_d\ln(e/(16p\delta_d))<0.01 .
\end{align}
For $d\ge2$ the first term is constant and the remaining terms
decrease, so it suffices to check the bound at $d=2$. Now
$g_i>\ln d\ge g_j$. Transferring a small amount of mass from $j$
to $i$ preserves feasibility and increases coherent information,
contradicting maximality. Thus the constraint is inactive, and
the maximizer is stationary.
\end{proof}

\subsection{A measurement on the decoded output}\label{sec:hybrid}
The converse requires reference inputs near the optimizer, so we
construct the measurement for every $\sigma\ge I/(2d)$. In this
construction the reference outputs are $\tau=\cT(\sigma)$ and
$\Sigma=\cE(\sigma)$ for the recovered channel and its complement.
Since $\sigma$ is faithful, every output of $\cE$ is supported on
$\supp\Sigma$. Restrict the environment to this subspace.
For a matrix $X$ orthogonal to $\sqrt\Sigma$ in the Hilbert--Schmidt
inner product, define
\begin{align}
 Y(X)&=\cE^*(\Sigma^{-1/4}X\Sigma^{-1/4}),\qquad
 T(X)=(\cT^*)^{-1}(Y(X)).
\end{align}
By trace and operator norm duality at each amplification,
$\|\cT^*-\id\|_{\rm cb}=\|\cT-\id\|_\diamond\le2\delta_d<1$,
where $\|\cdot\|_{\rm cb}$ is the supremum of the induced operator
norms over all matrix amplifications. Thus $\cT^*$ is invertible. We have
$\Tr(\tau T(X))=\Tr(\sigma Y(X))=0$. Our aim is to realize $T(X)$
as the first moment of a measurement on the recovered output.
Applying $\cT^*$ to this moment then gives $Y(X)$ on the input.

\begin{boxlemma}[Receiver moments]\label{lem:rec-moments}
For each $\sigma\ge I/(2d)$ there exist a normalized positive
operator-valued measure $P_\omega$ on the recovered output and
complex linear functionals $\ell_\omega$ such that, simultaneously
for all $X\perp\sqrt\Sigma$, we have
\begin{align}
 \int\ell_\omega(X)P_\omega&=T(X),\qquad
 \|T(X)\|_\infty\le0.27\|X\|_2,\notag\\
 M_2(X)&:=\int|\ell_\omega(X)|^2P_\omega\le0.312\|X\|_2^2 I .
 \label{eq:hybrid-aim}
\end{align}
\end{boxlemma}

\begin{proof}
Diagonalize $\Sigma=\diag(s_i)$ with $s_0$ largest and choose
the corresponding Kraus operators $K_i$. Set $\delta=1-s_0\le\delta_d$
and $u(\rho)=(\Tr(\rho K_i))_i$. Since $\|u(\rho)\|_2\le1$ for
every state, \eqref{eq:rec-fidelity} at $(\rho+\sigma)/2$
and the parallelogram law give
$\|u(\rho)-u(\sigma)\|_2\le2\sqrt{\delta_d}$.
The tail of $u(\sigma)$ for $i>0$ has squared norm at most
$\sum_{i>0}\Tr(\sigma K_i^\dagger K_i)=\delta$ by Cauchy--Schwarz.
Thus the tail of $u(\rho)$ has squared norm at most $9\delta_d$,
so $|\Tr(\rho K_0)|^2\ge1-10\delta_d$ for every $\rho$. Hence
\begin{align}
 Q_0&:=\sum_{i>0}K_i^\dagger K_i=I-K_0^\dagger K_0
 \le\gamma I,\qquad \gamma:=10\delta_d .\label{eq:hybrid-gamma}
\end{align}

Set $r=0.004$ and $J=\{i>0:\sqrt{s_i}\ge r/d\}$. Let $X_H$
agree with $X$ at entries $(0,i)$ and $(i,0)$ for $i\in J$ and
vanish elsewhere. Write $X_L=X-X_H$. On $X_H$ the cutoff controls
the factors $s_i^{-1/4}$ in the Gaussian measurement below.
On $X_L$ we bound $\|T(X_L)\|_2$ and use the Haar measurement
of \cref{sec:haar-tools}.

\paragraph{Gaussian measurement.}
For $i\in J$ put $\alpha_i=X_{0i}$, $\beta_i=X_{i0}$ and
$A_i=(\cT^*)^{-1}(K_0^\dagger K_i)/(s_0s_i)^{1/4}$. Then
\begin{align}
 T(X_H)&=\sum_{i\in J}(\alpha_i A_i+\beta_i A_i^\dagger),\qquad
 \left\|\sum_{i\in J}A_i^\dagger A_i\right\|_\infty
 \le\frac{\gamma d}{r\sqrt{s_0}(1-2\delta_d)^2}
 \le0.026=:\kappa^2 .\label{eq:hybrid-high}
\end{align}
Indeed, before applying $(\cT^*)^{-1}$ the operator column has
squared norm at most $\gamma d/(r\sqrt{s_0})$ by \eqref{eq:hybrid-gamma}.
Pad the column with zero columns and apply the Neumann series estimate
$\|(\cT^*)^{-1}\|_{\rm cb}\le(1-2\delta_d)^{-1}$. In particular,
$\|T(X_H)\|_\infty\le\kappa(\|\alpha\|_2+\|\beta\|_2)\le0.23\|X_H\|_2$.

Let $g_i$ be independent centered circular complex Gaussian
variables with $\mathbb E|g_i|^2=1$.
Put $A=\sum_{i\in J}g_i A_i$ and
$L=\sum_{i\in J}(\alpha_i\bar g_i+\beta_i g_i)$.
Use the operator density $P_g=(I+A/\kappa)^\dagger(I+A/\kappa)/4$
relative to the joint Gaussian law and assign the value
$\ell_g=4\kappa L$ to outcome $g$. Then
\begin{align}
 \mathbb E P_g&\le I/2,\qquad
 \mathbb E[P_g\ell_g]=T(X_H),\qquad
 \mathbb E[P_g|\ell_g|^2]\le 12\kappa^2\|X_H\|_2^2 I .
\end{align}
The first two relations follow from $\mathbb E[\bar g_i g_j]=\delta_{ij}$
and vanishing odd moments. For the third,
$\mathbb E[|L|^2\bar g_i g_j]=\delta_{ij}\|X_H\|_2^2+
\bar\alpha_i\alpha_j+\beta_i\bar\beta_j$.
Thus \eqref{eq:hybrid-high} gives
$\mathbb E[|L|^2 A^\dagger A]\le
\kappa^2(\|X_H\|_2^2+\|\alpha\|_2^2+\|\beta\|_2^2)I
=2\kappa^2\|X_H\|_2^2 I$.

\paragraph{Haar measurement.}
We first show that $\|T(X_L)\|_2\le0.13\|X_L\|_2$.
Put $m=\lambda_{\min}(\sigma)$ and $G_i=K_i\sqrt{\sigma}/\sqrt{s_i}$.
These matrices are Hilbert--Schmidt orthonormal since $\Sigma$ is diagonal.
For $\|B\|_2=1$ let $R=\sigma^{-1/2}B\sigma^{-1/2}$ and
$Z=\Sigma^{-1/4}\cE(B)\Sigma^{-1/4}$. Then
$Z_{ij}=(s_i s_j)^{1/4}\Tr(G_j^\dagger G_i R)$.
Bessel's inequality yields
\begin{align}
 \sum_{j>0,\,j\notin J}|Z_{0j}|^2
 &\le\frac{r\sqrt{s_0}}d\|G_0R\|_2^2\le\frac r{dm\sqrt{s_0}},\notag\\
 \sum_{i,j>0}|Z_{ij}|^2
 &\le\tfrac12\sum_{i>0}s_i(\|G_iR\|_2^2+\|G_iR^\dagger\|_2^2)
 \le\gamma/m .
\end{align}
The first bound uses $G_0R=K_0 B\sigma^{-1/2}/\sqrt{s_0}$ and
also holds for column zero by replacing $B$ by $B^\dagger$.
The second uses $\sqrt{s_i s_j}\le(s_i+s_j)/2$ and
$\sum_{i>0}s_i\|G_iR\|_2^2=\Tr(\sigma^{-1/2}B^\dagger Q_0 B\sigma^{-1/2})
\le\gamma/m$, likewise for $B^\dagger$.

Since $X_L\perp\sqrt\Sigma$, subtracting
$(Z_{00}/\sqrt{s_0})\sqrt\Sigma$ from $Z$ leaves
$\Tr(B^\dagger Y(X_L))=\Tr(Z^\dagger X_L)$ unchanged.
We may also set to zero the entries retained in $X_H$.
The subtraction cancels the $(0,0)$ entry and changes the block
$i,j>0$ by at most $\sqrt{d\delta}/s_0$ in Hilbert--Schmidt norm,
since $|Z_{00}|=|\Tr(BK_0^\dagger K_0)|/\sqrt{s_0}\le\sqrt{d/s_0}$.
Taking the supremum over $\|B\|_2=1$ gives the first bound below.
Applying $(\cT^*)^{-1}$ gives the second.
\begin{align}
 \|Y(X_L)\|_2^2
 &\le\left[\frac{2r}{dm\sqrt{s_0}}
 +\left(\sqrt{\gamma/m}+\frac{\sqrt{d\delta}}{s_0}\right)^2\right]
 \|X_L\|_2^2\le0.0165\|X_L\|_2^2 ,\notag\\
 \|T(X_L)\|_2&\le\frac{\sqrt{0.0165}}{1-2\sqrt d\,\delta_d}\|X_L\|_2
 \le0.13\|X_L\|_2 .\label{eq:hybrid-low}
\end{align}
Here $m\ge1/(2d)$, $\delta\le\delta_d$ and
$\|\cT^*-\id\|_{2\to2}\le2\sqrt d\,\delta_d$.

For a Haar rank-one projector $P$, put $h_D(P)=(d+1)\Tr(PD)-\Tr D$.
Writing $D=aI+B$ with $\Tr B=0$ gives
$h_D(P)=a+(d+1)\Tr(PB)$. Applying \eqref{eq:M} with $(c,T)=(a,B)$
yields
\begin{align}
 d\,\mathbb E[P h_D(P)]&=D,\qquad
 d\,\mathbb E[P|h_D(P)|^2]\le3\|D\|_2^2 I .
\end{align}
Indeed, the second moment has norm at most
$|a|^2+2|a|\|B\|_2+3(d+1)\|B\|_2^2/(d+2)\le3(d|a|^2+\|B\|_2^2)$,
where the last step uses $3(3d-1)\ge d+2$ to absorb the cross term.
Thus the density $dP/2$ with function $2h_{T(X_L)}(P)$ has mass
$I/2$, first moment $T(X_L)$ and second moment at most
$6(0.13)^2\|X_L\|_2^2 I$.

Combine the two measures on disjoint outcome spaces and complete
the measurement with a single extra outcome of value zero.
The second moments add, with $6(0.13)^2<12\kappa^2=0.312$.
For the first moment use Cauchy--Schwarz and
$\sqrt{0.23^2+0.13^2}<0.27$. Since
$\|X_H\|_2^2+\|X_L\|_2^2=\|X\|_2^2$, these estimates give
\eqref{eq:hybrid-aim}.
\end{proof}

\subsection{Strict comparison and additivity}\label{sec:strict}
\begin{proof}[Proof of the capacity and uniqueness claims in \cref{thm:stable}]
Choose a stationary input as in \cref{lem:rec-interior} for each
factor. We first verify the hypotheses of \cref{lem:measure} for one
factor, writing $\sigma$ for its stationary input. Use the environment
$\cE=\cT^c$ and the receiver channel
$\cB(D)=(1-s)\cT(D)+s(\Tr D)\tau$ with $s=0.01$.
This replacement preserves $\cB(\sigma)=\tau$. For any observable
$T$ of zero $\tau$-mean, $\cB^*(T)=(1-s)\cT^*(T)$, so it suffices
to rescale the centered part of the first moment.

Write $F=c\sqrt\Sigma+X$ with $X\perp\sqrt\Sigma$. For the
measurement of \cref{lem:rec-moments}, take
$f_\omega=c+\ell_\omega(X)/(1-s)$. The first moment on the input is
\begin{align}
 \int f_\omega\,\cB^*(P_\omega)
 &=cI+\cB^*(T(X))/(1-s)
 =cI+Y(X)=\cE^*(\Sigma^{-1/4}F\Sigma^{-1/4}),
\end{align}
since $\Tr(\tau T(X))=0$. Write $a=|c|$, $b=\|X\|_2$ and set
\begin{align}
 M_0&=\int |f_\omega|^2 P_\omega
 =a^2 I+\frac{\bar c T(X)+c T(X)^\dagger}{1-s}+\frac{M_2(X)}{(1-s)^2},
 \notag\\
 A(F)&=\cB^*(M_0),\qquad U_B(F)=M_0+\tfrac12 b^2 I .
\end{align}
In an orthonormal basis of the subspace orthogonal to $\sqrt\Sigma$,
$b^2$ is the sum of the squared moduli of the coordinates of $X$.
Thus $U_B$ has the second-moment form in \eqref{eq:inputmoment}.
By \eqref{eq:hybrid-aim} and $\Tr(\tau T(X))=0$,
$\Tr(\tau U_B(F))\le a^2+(0.32+1/2)b^2\le\|F\|_2^2$.

It remains to prove the operator inequality in \eqref{eq:twoorder}.
Let $V$ be a Stinespring isometry for $\cB$ and decompose
$U_B(F)\otimes I-VA(F)V^\dagger$ into blocks on $\ran V$ and
its orthogonal complement. The first diagonal block is $b^2 I/2$.
By \eqref{eq:hybrid-aim} and $M_2(X)\ge0$, the second is at least
$(a^2+b^2/2-0.56ab)I\ge0.22(a^2+b^2)I$.
With $D=M_0-a^2 I$, the off-diagonal block satisfies
\begin{align}
 \|V^\dagger(D\otimes I)(I-VV^\dagger)\|_\infty^2
 &=\|\cB^*(D^2)-\cB^*(D)^2\|_\infty\notag\\
 &\le6(\delta_d+s)\|D\|_\infty^2
 \le6(\delta_d+s)(0.56a+0.32b)^2 b^2 .
\end{align}
For the first inequality, add and subtract $D^2$. We bound
$\cB^*(D^2)-D^2$ using
$\|\cB^*-\id\|_{\infty\to\infty}\le2(\delta_d+s)$.
Contractivity gives
$\|D^2-\cB^*(D)^2\|_\infty\le2\|D\|_\infty\|D-\cB^*(D)\|_\infty$.
The last inequality follows from \eqref{eq:hybrid-aim}.
Since $6(\delta_d+s)(0.56^2+0.32^2)<0.22/2$, the Schur complement
is positive for $b>0$. For $b=0$, \eqref{eq:twoorder} follows
directly from $VV^\dagger\le I$.

We now use $\sigma,\tau,\Sigma$ and $\N,\cT,\cE,\cB$ for the
respective tensor products. In particular, $\cB$ replaces the
recovered outputs independently. For every joint input $\rho$, we obtain
\begin{align}
 D(\N^c(\rho)\Vert\N^c(\sigma))
 &\le D(\cE(\rho)\Vert\Sigma)
 \le D(\cB(\rho)\Vert\tau)\notag\\
 &\le(1-s)D(\cT(\rho)\Vert\tau)
 \le(1-s)D(\N(\rho)\Vert\N(\sigma)).
\end{align}
The first inequality traces out the recovery environments.
The next two follow from \cref{lem:measure} and \eqref{eq:replacement},
respectively. The last uses data processing under recovery.
By \eqref{eq:gain}, the gain in coherent information over $\sigma$
is at most $-sD(\N(\rho)\Vert\N(\sigma))/\ln 2$.
On each factor, $\|\cT-\id\|_\diamond<1$ makes the recovered
channel invertible as a linear map. The product $\N$ is therefore
injective, so the gain is strictly negative for $\rho\ne\sigma$.
Applying this argument to every tensor power and using \eqref{eq:q}
proves \eqref{eq:stability}. Since coherent information adds on
product inputs, the capacity of the product is the sum of the individual capacities.
\end{proof}

\Needspace{10\baselineskip}
\subsection{The dispersion and the choice of reference state}\label{sec:nr-ref}
The converse bounds fidelity by an upper tail probability.
We need an observable whose mean is independent of the code input
and whose fluctuations we can control for entangled inputs.

First consider one factor $\N$ with Stinespring isometry
$U\colon A\to BE$. Let $\sigma$ be its unique optimizer, and
write $Q=Q(\N)$ and $V=V(\N)$ for the capacity and dispersion.
We use $\rho$ for a faithful reference input that determines the
observable and $\xi$ for the actual channel input. Define
\begin{align}
 \Theta_\rho&=\N(\rho),\qquad \Sigma_\rho=\N^c(\rho),\notag\\
 L_\rho&=I_B\otimes\log_2\Sigma_\rho-\log_2\Theta_\rho\otimes I_E,
 \qquad G_\rho=U^\dagger L_\rho U .
 \label{eq:nr-obs}
\end{align}
Restrict $B$ and $E$ to the supports of $\Theta_\rho$ and
$\Sigma_\rho$, respectively. These supports are the same for
all faithful $\rho$. We suppress identities on unused systems.

The operator $L_\rho$ acts on $BE$. Its compression $G_\rho$ to
the input gives the mean $\Tr\xi G_\rho$ in the output of $U$
on $\xi$. It also gives the derivative of $I_c(\rho,\N)$
in any traceless Hermitian direction $X$ as $\Tr XG_\rho$.
By stationarity, $G_\sigma$ is scalar. Its expectation in $\sigma$
is $I_c(\sigma,\N)=Q$. Let $C$ denote the compression of the
centered square of $L_\sigma$. Then
\begin{align}
 G_\sigma=QI,\qquad C=U^\dagger(L_\sigma-QI)^2U,\qquad
 \Tr\sigma C=V .
 \label{eq:nr-stationary}
\end{align}
For the last identity, apply $U$ to the input part of a purification
of $\sigma$ on $RA$, and let $\omega_{RB}$ be the marginal on $RB$.
By the Schmidt decomposition across $RB:E$, the operators
$\log_2\omega_{RB}$ and $\log_2\Sigma_\sigma$ act identically on
the resulting pure vector. Subtracting $\log_2\Theta_\sigma+QI$
from each operator and taking squared norms gives \eqref{eq:nr-disp},
independently of the purification.

For every actual input $\xi$, the mean of $L_\sigma$ is $Q$.
Its variance is $\Tr\xi C$, which need not equal the dispersion
$V=\Tr\sigma C$. To compensate for this difference at the target
quantile, we vary the reference input while keeping $\xi$ fixed.
We want the mean to change at rate $\Tr\xi C-V$ at $t=0$ for
every $\xi$. Equivalently, we seek a curve satisfying
\begin{align}
 \rho(0)=\sigma,\qquad
 G_{\rho(t)}=QI+t(C-VI)+O(t^2).
 \label{eq:nr-curve}
\end{align}
We measure operator remainders in operator norm. On the fixed
output supports the reference states are positive definite, so
$L_\rho$ and $G_\rho$ depend analytically on $\rho$ near $\sigma$.
To construct the curve, fix a traceless Hermitian $X$. The strict comparison in
\cref{sec:strict} and Pinsker's inequality in nats give
\begin{align}
 (\ln 2)[I_c(\sigma+uX,\N)-I_c(\sigma,\N)]
 &\le-0.01 D(\N(\sigma+uX)\Vert\Theta_\sigma)
 \le-0.005 u^2\|\N(X)\|_1^2
 \label{eq:nr-deficit}
\end{align}
for all sufficiently small $u$. Since $\N$ is injective,
the second derivative of $I_c$ in every nonzero direction $X$
is $\Tr X\,\dif G_\sigma[X]<0$. Hence the linear map
$X\mapsto\dif G_\sigma[X]$ is injective on traceless Hermitian
matrices.

Differentiating $\Tr\rho G_\rho=I_c(\rho,\N)$ at $\sigma$
gives $\Tr\sigma\,\dif G_\sigma[X]=0$. The domain and the space
of Hermitian matrices of zero $\sigma$-mean both have real dimension
$d^2-1$. The derivative therefore maps the former onto the latter.
By \eqref{eq:nr-stationary}, $C-VI$ has zero $\sigma$-mean.
Choose $X$ with $\dif G_\sigma[X]=C-VI$ and set $\rho(t)=\sigma+tX$.
This curve satisfies \eqref{eq:nr-curve} and remains above
$I/(2d)$ near zero by \cref{lem:rec-interior}.

For a fixed product, take $\sigma=\bigotimes_i\sigma_i$ and
$\rho(t)=\bigotimes_i\rho_i(t)$, using the same $t$ in every
factor. Both $L_{\rho(t)}$ and $G_{\rho(t)}$ are sums of local
operators. When we compress the centered square of $L_\sigma$
by the product isometry, each cross term vanishes because
$G_{\sigma_i}=Q(\N_i)I$ on every factor. Thus $C=\sum_i C_i$,
with each $C_i$ acting on its own input. Taking the expectation in
$\sigma$ gives $V=\sum_i V(\N_i)$. Summing the local expansions
then gives \eqref{eq:nr-curve} for the product.

\Needspace{10\baselineskip}
\subsection{A spectral bound for arbitrary encoders and decoders}\label{sec:nr-cut}
We now bound the fidelity of a code in terms of the spectral
distribution of $L_\rho$. Fix any finite product, allowing repeated
factors, with product isometry $U$ and reference input
$\rho=\bigotimes_i\rho_i$ satisfying $\rho_i\ge I/(2d_i)$.
Write $\Theta=\Theta_\rho$, $\Sigma=\Sigma_\rho$ and $L=L_\rho$.
The next lemma associates each projection on the original environment
$E$ with a positive operator on the receiver $B$ before recovery.

\begin{boxlemma}[Receiver estimate]\label{lem:nr-receiver}
For every projection $H$ on the environment there is a positive
operator $B_H$ on the receiver such that
\begin{align}
 U\big[(\N^c)^*(H)\big]^2U^\dagger\le B_H\otimes I_E,\qquad
 \Tr\Theta B_H\le\Tr\Sigma H .
 \label{eq:nr-receiver}
\end{align}
\end{boxlemma}

\begin{proof}
For each factor, repeat the proof of \eqref{eq:twoorder} in
\cref{sec:strict} with reference input $\rho_i$ in place of
$\sigma_i$ and replacement probability $s=0$.
The spectral bound on $\rho_i$ suffices for \cref{lem:rec-moments},
and setting $s=0$ decreases both $(1-s)^{-1}$ and the bound on the
off-diagonal block. Thus we can apply \cref{lem:measure} with the
product recovery $\cR$ and receiver channel $\cT=\cR\circ\N$.

Let $W\colon B\to AD$ dilate $\cR$, with $D$ the recovery
environment. Then $\widetilde U=(W\otimes I_E)U$ dilates $\cT$.
Write $\widetilde\Sigma=\cT^c(\rho)$, so that
$\Tr_D\widetilde\Sigma=\Sigma$. For $J=I_D\otimes H$ we have
$(\cT^c)^*(J)=(\N^c)^*(H)$. Apply \eqref{eq:cq-transfer} with
$F=\widetilde\Sigma^{1/4}J\widetilde\Sigma^{1/4}$, compressing $J$
to $\supp\widetilde\Sigma$ if necessary. Together with
\eqref{eq:weight}, this gives a positive operator $Y$ on $A$ satisfying
\begin{align}
 \widetilde U\big[(\N^c)^*(H)\big]^2\widetilde U^\dagger
 &\le Y\otimes I_{DE},\qquad
 \Tr\cT(\rho)Y\le\|F\|_2^2\le\Tr\widetilde\Sigma J=\Tr\Sigma H .
\end{align}
The operator inequality extends to all of $A DE$ because the
left side is supported on $A\otimes\supp\widetilde\Sigma$.
Compressing by $W\otimes I_E$ gives \eqref{eq:nr-receiver} with
$B_H=\cR^*(Y)$.
\end{proof}

On a joint eigenvector of $\Theta\otimes I_E$ and $I_B\otimes\Sigma$
with eigenvalues $\theta$ and $\lambda$, respectively, $L$ has
eigenvalue $\log_2(\lambda/\theta)$. We group the eigenvalues
into intervals of width one on the logarithmic scale. This lets us
sum geometric series with bounds independent of the number of
eigenvalues.

For $b,s\in\{1,1/2,1/4,\ldots\}$, let $P_b$ and $R_s$ be the
spectral projections of $\Theta$ and $\Sigma$ on $(b/2,b]$ and
$(s/2,s]$, respectively. For $a\in\mathbb R$ define
\begin{align}
 P_+(a)&=\sum_{s>2^a b}P_b\otimes R_s,\qquad P_-(a)=I-P_+(a).
 \label{eq:nr-cut}
\end{align}
On each block, $\log_2(s/b)$ differs from $\log_2(\lambda/\theta)$
by less than one bit. Hence
$\mathbf{1}\{L>a+1\}\le P_+(a)\le\mathbf{1}\{L>a-1\}$.

\begin{boxlemma}[Fidelity bound]\label{lem:nr-spec}
Let $|\psi\rangle$ be any unit vector on $RA$, where the reference
$R$ has dimension $K$. Let $F$ be the overlap of the decoded state
with $|\Phi_K\rangle$. For any decoder and every $a\in\mathbb R$, we have
\begin{align}
 \sqrt F&\le\sqrt{\Pr_\psi\{L>a-1\}}+c_0(2^a/K)^{1/8}.
 \label{eq:nr-upper}
\end{align}
Here $\Pr_\psi$ is the spectral law of $L$ in
$(I_R\otimes U)|\psi\rangle$, and $c_0$ is a numerical constant.
\end{boxlemma}

\begin{proof}
Let $D\colon B\to\widehat B F_0$ dilate the decoder, with
$\dim\widehat B=K$. For each unit vector $\zeta$ on $F_0 E$ set
$u=(I\otimes D^\dagger\otimes I)(|\Phi_K\rangle\otimes|\zeta\rangle)$.
Then $\sqrt F=\max_\zeta |\langle u|(I\otimes U)|\psi\rangle|$.
Insert $P_+(a)+P_-(a)=I$ into this inner product.
Since $\|u\|\le1$, Cauchy--Schwarz and the upper bound on $P_+(a)$
give the first term in \eqref{eq:nr-upper}. It remains to bound
$\|(I\otimes U^\dagger)P_-(a)u\|$ uniformly in $\zeta$.

For each environment block $R_s$, take the Schmidt decomposition
of $(I\otimes R_s)\zeta$ across $F_0:E$. Assign each positive
squared Schmidt coefficient $w$ to the unique group $i\in\mathbb Z$
for which $2^{-i-1}<w/s\le2^{-i}$. Let $a_i^2$ be the sum of the
weights $w$ in group $i$ over all $s$. Let $H_i$ project onto the
span of the corresponding environment Schmidt vectors. Then
\begin{align}
 \sum_i a_i^2=1,\qquad \Tr\Sigma H_i\le 2^{i+1}a_i^2 .
 \label{eq:nr-mass}
\end{align}
Indeed, each environment Schmidt vector in group $i$ contributes
at most $s\le2^{i+1}w$ to $\Tr\Sigma H_i$.

View $P_-(a)u$ as a matrix with column index in $R$ and row index
in $BE$. Write it as $\sum_i Z_i$, where $Z_i$ is the contribution
from group $i$. Each $H_i$ commutes with every $R_s$, so $H_iZ_i=Z_i$.
The contractions $D^\dagger$ and $P_-(a)$ give $\|Z_i\|_2\le a_i$.
We also have
\begin{align}
 \Tr_E Z_jZ_j^\dagger
 &\le\frac{2^{-j}}{K}\sum_s s\sum_{b\ge2^{-a}s} P_b
 \le \frac{4\cdot 2^{a-j}}K\Theta .
 \label{eq:nr-weights}
\end{align}
For the first inequality, tracing out $E$ eliminates cross terms
between distinct $s$, regardless of overlap on $F_0$.
Within a block $s$, the marginal of group $j$ on $F_0$ is bounded
by $2^{-j}sI$, the target marginal on $\widehat B$ is $I/K$, and
$D^\dagger$ is a contraction. The projection $P_-(a)$ retains only
$b\ge2^{-a}s$. For the second inequality, sum first over $s$ and use
$\sum_{s\le2^a b}s\le 2^{a+1}b$ and $\sum_b bP_b\le2\Theta$.

Set $\Pi=UU^\dagger$ and $S_j=U^\dagger Z_j$. The squared norm
to be bounded is $\sum_{i,j}\Tr Z_i^\dagger\Pi Z_j$. To estimate
each term, apply \cref{lem:nr-receiver} to $H_i$ and use the bound
on the receiver marginal of $Z_j$ in \eqref{eq:nr-weights}. This gives
\begin{align}
 \|(\N^c)^*(H_i)S_j\|_2^2
 &\le \Tr[B_{H_i}\Tr_E(Z_jZ_j^\dagger)]
 \le\frac{4\cdot 2^{a-j}}K\Tr\Sigma H_i,\notag\\
 \|H_i\Pi Z_j\|_2^2
 &=\Tr S_j^\dagger(\N^c)^*(H_i) S_j
 \le a_j\|(\N^c)^*(H_i)S_j\|_2 .
 \label{eq:nr-cross}
\end{align}
Since $H_iZ_i=Z_i$, combining \eqref{eq:nr-cross}
with \eqref{eq:nr-mass} gives, for $i\le j$,
\begin{align}
 |\Tr Z_i^\dagger\Pi Z_j|
 &\le a_i\|H_i\Pi Z_j\|_2
 \le 8^{1/4}(2^a/K)^{1/4}2^{-(j-i)/4}a_i^{3/2}a_j^{1/2}.
\end{align}
For each $h\ge0$, H\"older gives $\sum_i a_i^{3/2}a_{i+h}^{1/2}\le1$.
Sum the geometric series in $h=j-i$ and use Hermitian symmetry.
Taking the square root changes the exponent of $2^a/K$ from
$1/4$ to $1/8$ and proves \eqref{eq:nr-upper}.
\end{proof}

The reference input $\rho$ determines the bound in
\eqref{eq:nr-upper}. The code and its reference system $R$ stay
fixed as $\rho$ varies. In particular, if
$\psi=\sum_j c_j\psi_j$ with orthonormal $\psi_j$, let $F_j$ be
the overlap obtained from $\psi_j$ with the same decoder. Applying
the triangle inequality after projection onto $|\Phi_K\rangle$
gives $\sqrt F\le\sum_j|c_j|\sqrt{F_j}$. We can now use a different
$\rho$ for each $F_j$. Any bound on $F$ uniform over pure inputs
extends to mixed inputs by linearity of the overlap. This includes
the states produced by arbitrary transmission encoders.

\Needspace{10\baselineskip}
\subsection{Normal approximation for arbitrary joint inputs}\label{sec:nr-clt}
From now on $\N$ denotes a fixed channel or a fixed product
of channels. One use of $\N$ includes all factors of the product.
Let $d$ be its input dimension, and use $Q,V,\sigma,C$ for the
corresponding capacity, dispersion, optimizer and centered second
moment operator.

For $n$ uses, put $U_n=U^{\otimes n}$ and use the reference input
$\rho(t)^{\otimes n}$ from \eqref{eq:nr-curve}. Write
$L(t)=L_{\rho(t)}$, $L_n(t)=\sum_{k=1}^n L(t)_k$ and
$\overline C_n=n^{-1}\sum_{k=1}^n C_k$, where $k$ indexes uses.
By \eqref{eq:nr-obs}, $L_n(t)$ is the observable for this product
reference input. We take its spectral law
on the receiver and environment after $U_n$. The actual input
may be entangled across uses and with a reference system.

If $V=0$, then $C\ge0$ and $\Tr\sigma C=0$ imply $C=0$ by
faithfulness. Thus $L(0)U=QU$ and $L_n(0)U_n=nQU_n$.
Taking $a=nQ+1$ in \eqref{eq:nr-upper} makes the tail probability
zero. Hence $F\ge1-\epsilon$ requires $\log_2 K\le nQ+O(1)$.
For the rest of this subsection suppose $V>0$.

\paragraph{Inputs away from the prescribed variance.}
For any input, the variance of $L_n(0)$ divided by $n$ equals the
expectation of $\overline C_n$. Indeed, all centered cross terms
vanish under compression by $U_n$ by \eqref{eq:nr-stationary}.
To control the fluctuations, split the input into three spectral
subspaces of $\overline C_n$. With $r_n=(A\ln n/n)^{1/4}$ for a
large fixed $A>0$, define
\begin{align}
 J_0&=\mathbf{1}\{|\overline C_n-VI|\le r_n\},\qquad
 J_\pm=\mathbf{1}\{\pm(\overline C_n-VI)>r_n\}.
 \label{eq:nr-sectors}
\end{align}
On $\ran J_+$ we choose $t<0$ and on $\ran J_-$ we choose $t>0$.
By \eqref{eq:nr-curve}, taking $t_\pm=\mp c r_n$ with $c>0$
sufficiently small lowers the mean by at least a constant times
$nr_n^2$ on the respective subspace. This shift dominates $\sqrt n$.
More precisely, for all sufficiently large $n$, uniformly over $x$
in any fixed bounded interval and unit inputs supported on
$\ran J_\pm$, we have
\begin{align}
 \Pr\{L_n(t_\pm)>nQ+\sqrt n\,x\}&\le n^{-4}.
 \label{eq:nr-away}
\end{align}
For $0<u\le u_0$ and $|t|\le t_0$ with $u_0,t_0>0$ sufficiently
small, Taylor expansion and \eqref{eq:nr-curve} give a uniform
bound with a fixed constant $D>0$,
\begin{align}
 U^\dagger e^{u(L(t)-QI)}U
 &\le I+ut(C-VI)+D(ut^2+u^2)I\notag\\
 &\le \exp\!\big[ut(C-VI)+D(ut^2+u^2)I\big].
 \label{eq:nr-mgf}
\end{align}
The last step uses $I+H\le e^H$ for Hermitian $H$.
Take the $n$th tensor power of \eqref{eq:nr-mgf} and compress to
$\ran J_\pm$. The exponential upper bound commutes with $J_\pm$
because it is a function of $\overline C_n$. On $\ran J_\pm$ we have
$t_\pm(\overline C_n-VI)\le-c r_n^2 I$.
The exponential Markov inequality therefore bounds the natural
logarithm of the probability in \eqref{eq:nr-away} by
\begin{align}
 u\sqrt n\,|x|-nuc r_n^2+Dn(uc^2r_n^2+u^2).
\end{align}
First choose $c>0$ with $Dc\le1/4$, then set $u=c' r_n^2$
with $0<Dc'\le c/4$. Since $\sqrt n\,r_n^2\to\infty$, the exponent
is at most $-cc'nr_n^4/4=-cc'A\ln n/4$ for large $n$. Choosing
$A\ge16/(cc')$ proves \eqref{eq:nr-away}.

\paragraph{A Gaussian mixture on the central subspace.}
Entanglement across uses can correlate the outcomes of the local
observables $L(t)_k$. On $\ran J_0$ we approximate their sum by
a mixture of Gaussian laws. The mixing distribution $\mu_n$ is the
spectral law of $\overline C_n$ in the actual input. This description
requires no measurement of $\overline C_n$.

\begin{boxlemma}[Gaussian approximation]\label{lem:nr-normal}
For $n$ large enough that $r_n<V/2$, let the input be a unit
vector supported on $\ran J_0$ and take $t=\alpha/\sqrt n$.
Uniformly over these inputs and over $\alpha$
in any fixed bounded interval, we have
\begin{align}
 \sup_{y\in\mathbb R}\left|
 \Pr\!\left\{\frac{L_n(t)-nQ}{\sqrt n}\le y\right\}
 -\int\Phi\!\left(\frac{y-\alpha(v-V)}{\sqrt v}\right)\dif\mu_n(v)
 \right|&=O(n^{-1/2}) .
 \label{eq:nr-mix}
\end{align}
\end{boxlemma}

\begin{proof}
Put $s=u/\sqrt n$ and compare the single-use operators
\begin{align}
 A_s&=U^\dagger e^{\mathrm{i}s(L(t)-QI)}U,\qquad
 B_s=\exp\!\left[\mathrm{i}s t(C-VI)-s^2 C/2\right].
\end{align}
At frequency $u$, the characteristic functions of the two laws in
\eqref{eq:nr-mix} are the input expectations of $A_s^{\otimes n}$
and $B_s^{\otimes n}$, respectively. Indeed, on the eigenspace of
$\overline C_n$ with eigenvalue $v$, the latter operator acts by
$e^{\mathrm{i}u\alpha(v-V)-u^2v/2}$. This is the characteristic function
of a Gaussian with mean $\alpha(v-V)$ and variance $v$.

Using \eqref{eq:nr-curve} and
$U^\dagger(L(t)-QI)^2U=C+O(|t|)$, we obtain, for $|s|\le s_0$
and some constant $D>0$,
\begin{align}
 \|A_s-B_s\|_\infty
 &\le D\big(|s|/n+s^2/\sqrt n+|s|^3\big),\notag\\
 A_s^\dagger A_s,\ B_s^\dagger B_s
 &\le \exp\!\left[-s^2 C+D(s^2/\sqrt n+|s|^3)I\right].
 \label{eq:nr-fourier}
\end{align}
For the second line, the linear terms in $A_s^\dagger A_s$ cancel
and its quadratic coefficient is
$-U^\dagger(L(t)-QI)^2U+(G_{\rho(t)}-QI)^2=-C+O(|t|)$.
Apply $I+H\le e^H$ to the resulting Hermitian bound.
For $B_s$ we have $B_s^\dagger B_s=e^{-s^2 C}$ exactly.

Expand $A_s^{\otimes n}-B_s^{\otimes n}$ as a telescoping sum.
In the term with $A_s-B_s$ at site $j$, bound the squared norm
on $\ran J_0$ by tensoring $\|A_s-B_s\|_\infty^2I$ at $j$ with
the second line of \eqref{eq:nr-fourier} at the other sites.
This upper bound commutes with $J_0$. On $\ran J_0$,
$\sum_{k\ne j} C_k\ge(n(V-r_n)-\|C\|_\infty)I$.
Since $V>0$, for sufficiently small $s_0$ and large $n$ there
exist constants $c_1,D'>0$ such that
\begin{align}
 \|(A_s^{\otimes n}-B_s^{\otimes n})J_0\|_\infty
 &\le n\|A_s-B_s\|_\infty e^{-c_1 ns^2}
 \le \frac{D'}{\sqrt n}(|u|+u^2+|u|^3)e^{-c_1u^2}.
 \label{eq:nr-tel}
\end{align}
For instance, taking $D(s_0+n^{-1/2})\le V/4$ and
$r_n+\|C\|_\infty/n\le V/4$ gives $c_1=V/4$ after taking square
roots. Only the upper bounds need to commute with $J_0$.
The argument allows $C$ to be singular.

For large $n$, $\mu_n$ is supported on $v\ge V/2$, so the Gaussian
mixture has density bounded by $(\pi V)^{-1/2}$. Esseen's smoothing
inequality \cite[Theorem~3.3]{vershynin} bounds the distance in
\eqref{eq:nr-mix} by a constant times the integral over
$|u|\le s_0\sqrt n$ of the absolute difference of the characteristic
functions divided by $|u|$, plus $O(n^{-1/2})$.
The integral is $O(n^{-1/2})$ by \eqref{eq:nr-tel}.
\end{proof}

\paragraph{Cancellation at the target quantile.}
We need the Gaussian mixture only at a bounded threshold $y=x$.
The choice $\alpha=-x/(2V)$ makes the derivative of the standardized
threshold with respect to $v$ vanish at $v=V$. Indeed,
\begin{align}
 \frac{x-\alpha(v-V)}{\sqrt v}
 &=\frac{x}{\sqrt V}\left(1+
    \frac{(\sqrt v-\sqrt V)^2}{2\sqrt{vV}}\right).
 \label{eq:nr-tangent}
\end{align}
On $\ran J_0$ we have $|v-V|\le r_n$ and, for large $n$, $v\ge V/2$.
Thus the correction inside the parentheses is $O(r_n^2)$.
By \cref{lem:nr-normal}, the probability of
$L_n(\alpha/\sqrt n)>nQ+\sqrt n\,x$ is at most
\begin{align}
 1-\Phi(x/\sqrt V)+O(r_n^2+n^{-1/2}).
 \label{eq:nr-central}
\end{align}
Keeping the reference input fixed at $\sigma$ would generally
leave an error of order $r_n$.

Suppose $\log_2 K\ge nQ+\sqrt n\,x+1+16\log_2 n$.
Set $a=nQ+\sqrt n\,x+1$ in \cref{lem:nr-spec}, so that
$(2^a/K)^{1/8}\le n^{-2}$. Split a pure input by
\eqref{eq:nr-sectors} and apply the lemma to each normalized
nonzero component. Use $t_\pm$ on the outer subspaces and
$t=\alpha/\sqrt n$ on the central subspace.
By \eqref{eq:nr-away}, each outer component contributes $O(n^{-2})$
to the bound on $\sqrt F$. The central coefficient has modulus at
most one. Applying \eqref{eq:nr-central} and squaring gives
\begin{align}
 F&\le 1-\Phi(x/\sqrt V)+O\!\left(\sqrt{\frac{\ln n}{n}}\right).
 \label{eq:nr-gaussbound}
\end{align}
The bound is uniform for $x$ in compact intervals and extends
to mixed inputs. Set $x=\sqrt V\,\Phi^{-1}(\epsilon)+(\log_2 n)/\sqrt n$.
The normal tail decreases from $1-\epsilon$ by an amount of order
$(\log_2 n)/\sqrt n$, which dominates the error in
\eqref{eq:nr-gaussbound}. Thus $F<1-\epsilon$ for all sufficiently
large $n$. This proves the converse in \eqref{eq:nr-second}.

\Needspace{10\baselineskip}
\subsection{Achievability by a random subspace}\label{sec:nr-direct}
Fix the reference input at $\sigma$. We construct a transmission
code whose fidelity is at least the probability $p$ of the upper
spectral region in \eqref{eq:nr-cut}, up to two errors.
One error measures decoupling from the environment. The other
measures how closely a random compression approximates an isometric
encoder.

Let $|\psi\rangle$ purify $\sigma^{\otimes n}$ on $R A^n$ with
$\dim R=d^n$. Set $|\Omega\rangle=(I_R\otimes U_n)|\psi\rangle$,
$\Theta=\Theta_\sigma^{\otimes n}$ and $\Sigma=\Sigma_\sigma^{\otimes n}$.
Using $P_+(a)$ from \eqref{eq:nr-cut}, put
\begin{align}
 |\chi\rangle&=P_+(a)|\Omega\rangle,\qquad
 \xi=\Tr_{B^n}|\chi\rangle\langle\chi|,\qquad
 p=\Tr\xi\ge\Pr_\Omega\{L_n(0)>a+1\}.
 \label{eq:nr-good}
\end{align}
We first prove the following bound on the marginal of
$|\chi\rangle$ on $RE^n$.
\begin{align}
 \xi\le 4\cdot2^{-a} I_R\otimes\Sigma .
 \label{eq:nr-goodorder}
\end{align}
By the Schmidt decomposition across $B^n:RE^n$, the part of
$\Omega$ in receiver block $P_b$ has marginal on $RE^n$ bounded
by $bI$. Within that block $P_+(a)$ projects the environment
onto $\sum_{s>2^a b}R_s$, so the new marginal is bounded by
$bI_R\otimes\sum_{s>2^a b}R_s$. Tracing out $B^n$ eliminates
cross terms between different $b$. Summing first over $b$ and
using $\sum_{b<2^{-a}s} b\le 2^{1-a}s$ and $\sum_s sR_s\le2\Sigma$
proves \eqref{eq:nr-goodorder}.

\paragraph{Gaussian compression.}
Let $X\colon R\to\mathbb C^K$ have independent centered circular
complex Gaussian entries of variance $1/K$. Write $\pi_K=I/K$.
For any positive $Z$ on $RE^n$ put
$\Delta=XZX^\dagger-\pi_K\otimes\Tr_R Z$, with identities on $E^n$
suppressed. Then
\begin{align}
 \E\Delta=0,\qquad
 \E\Tr[\Delta(I\otimes\Sigma^{-1})\Delta]
 &=\Tr[Z(I\otimes\Sigma^{-1})Z].
 \label{eq:nr-wick}
\end{align}
To prove \eqref{eq:nr-wick}, write $Z$ in blocks $Z_{ij}$ indexed
by a basis of $R$. For each output block $(k,\ell)$, the coefficients
$X_{ki}\overline{X_{\ell j}}-\delta_{k\ell}\delta_{ij}/K$ have mean zero.
The complex Gaussian fourth moment gives covariance
$\delta_{ii'}\delta_{jj'}/K^2$ between the coefficients indexed by
$(i,j)$ and $(i',j')$. Summing over all $K^2$ blocks proves the
identity.

If $Z\le\lambda I\otimes\Sigma$, then
$Z(I\otimes\Sigma^{-1})Z\le\lambda Z$. Indeed, conjugate by
$I\otimes\Sigma^{-1/2}$, apply $T^2\le\lambda T$ to the resulting
operator $0\le T\le\lambda I$, and conjugate back. Since
$\Tr(I_K\otimes\Sigma)=K$, Cauchy--Schwarz in Schatten norms gives
\begin{align}
 \E\|\Delta\|_1
 &\le\sqrt{K\,\E\Tr[\Delta(I\otimes\Sigma^{-1})\Delta]}
 \le\sqrt{K\lambda\Tr Z}.
\end{align}
Apply this bound to $Z=\xi$ with $\lambda=4\cdot2^{-a}$ from
\eqref{eq:nr-goodorder}. Writing $\xi_E=\Tr_R\xi$ for the marginal
on $E^n$, we obtain
\begin{align}
 e_1:=\E\|X\xi X^\dagger-\pi_K\otimes\xi_E\|_1
 &\le 2\sqrt{K2^{-a}p}.
 \label{eq:nr-e1}
\end{align}

The error $e_1$ measures how well the compressed reference decouples
from $E^n$ on the projected vector $\chi$. To obtain an isometric
encoder, we also need the marginal error on the original purification,
$e_2:=\E\|X\psi_RX^\dagger-\pi_K\|_1$.

Suppose $Q<S(\sigma)$ and $\log_2 K=nQ+o(n)$. Choose
$Q<h<S(\sigma)$. The eigenvalues of $\psi_R$ coincide with
those of $\sigma^{\otimes n}$. A classical large-deviation bound
therefore gives exponentially small total mass to the eigenvalues
above $2^{-nh}$. Their contribution to $e_2$ is at most twice this
mass because $\E X^\dagger X=I$. On the remaining spectral subspace,
apply the preceding estimate with trivial environment and
$\lambda=2^{-nh}$. The contribution is at most $\sqrt{K2^{-nh}}$.
Thus $e_2\le e^{-c n}$ for some $c>0$ and all sufficiently large $n$.

\paragraph{Recovering the unprojected input.}
Take $K\le d^n$ and fix a realization of $X$. Set $w=X\Omega$ and
$u=X\chi$. We use Uhlmann's theorem twice. For positive operators
$A,B$ the minimum squared distance between their purifications on
a sufficiently large common space satisfies
\begin{align}
 \Tr A+\Tr B-2\|\sqrt A\sqrt B\|_1
 &\le \|\sqrt A-\sqrt B\|_2^2\le\|A-B\|_1 ,
\end{align}
even when the operators are unnormalized. The last inequality follows
by putting $T=\sqrt A-\sqrt B$ and using
$\|A-B\|_1\ge\Tr[(\operatorname{sgn}T)(A-B)]
=\Tr[|T|(\sqrt A+\sqrt B)]\ge\Tr T^2$.
The equality uses $A-B=T\sqrt A+\sqrt B T$, and the last bound
follows by evaluating the trace in an eigenbasis of $T$.

First approximate $X\psi$ by a purification of $\pi_K$ on
$\mathbb C^K\otimes A^n$. Every such purification is obtained from
$|\Phi_K\rangle$ by applying an isometric encoder to its second
system. Its output $\widehat w$ after $U_n$ can therefore be chosen
to satisfy $\|w-\widehat w\|^2\le\delta_2(X)$, where
$\delta_2(X)=\|X\psi_RX^\dagger-\pi_K\|_1$.

Next fix a purification $\zeta$ of $\xi_E$ and put
$\eta=|\Phi_K\rangle\otimes|\zeta\rangle$, so $\|\eta\|^2=p$.
The reduced states of $u$ and $\eta$ on $\mathbb C^K\otimes E^n$
are $X\xi X^\dagger$ and $\pi_K\otimes\xi_E$. Enlarging the
purifying space of $\zeta$ if necessary, we obtain a decoder
isometry $D$ acting on $B^n$ such that
$\|Du-\eta\|^2\le\delta_1(X)=\|X\xi X^\dagger-\pi_K\otimes\xi_E\|_1$.

The code acts on the unprojected input. We use $P_+(a)$ only
in the analysis. Since $X$ acts on $R$, it commutes with $P_+(a)$.
Thus $u=P_+(a)w$, $\E\langle u,w\rangle=p$ and $\E\|w\|^2=1$.
Writing $F_n^*(K)$ for the optimal transmission fidelity, we obtain
\begin{align}
 \langle u,w\rangle
 &\le |\langle\eta,D\widehat w\rangle|
      +\sqrt{\delta_1(X)}\|w\|+\sqrt{p\delta_2(X)}\notag\\
 &\le\sqrt{pF_n^*(K)}+\sqrt{\delta_1(X)}\|w\|+\sqrt{p\delta_2(X)},\notag\\
 p&\le\sqrt{pF_n^*(K)}+\sqrt{e_1}+\sqrt{p e_2}.
 \label{eq:nr-recover}
\end{align}
In $\langle Du,Dw\rangle$ we first replace $Du$ by $\eta$ and
then $Dw$ by $D\widehat w$. The second line follows by projecting
the actual decoded state onto $|\Phi_K\rangle$ and using
$\|\zeta\|=\sqrt p$. The last line follows by averaging and
Cauchy--Schwarz, since $\E\delta_i(X)=e_i$. Using
$2\sqrt{pF_n^*(K)}\le p+F_n^*(K)$ gives
$F_n^*(K)\ge p-2\sqrt{e_1}-2\sqrt{p e_2}$.

\paragraph{Choice of rate.}
When $V>0$, control of $e_2$ requires $Q<S(\sigma)$.
To prove this inequality, apply $U$ to a purification of $\sigma$
on $RA$. In the resulting pure state, $S(\sigma)-Q=I(R:E)$ in bits.
If $I(R:E)=0$, the $RE$ marginal is a product. Expanding the
purification in a Schmidt basis and using faithfulness of $\sigma$
shows that $\N^c$ is constant. Hence $I_c(\rho,\N)=S(\rho)$ for
all inputs and $\sigma=I/d$. The $RE$ marginal is then
$I/d\otimes\Sigma_\sigma$. By the Schmidt decomposition across
$B:RE$, $L_\sigma$ acts on the pure vector as multiplication by
$\log_2 d=Q$. This forces $V=0$, a contradiction.

In both dispersion regimes, $0<Q\le S(\sigma)\le\log_2 d$.
Indeed, the upper bound follows from $S(\sigma)-Q=I(R:E)$.
For strict positivity, every pure input has zero coherent
information, whereas the unique maximizer is full rank and $d\ge2$.

For $V>0$ choose
\begin{align}
 a&=nQ+\sqrt{nV}\,\Phi^{-1}(\epsilon)-\log_2 n,\qquad
 K=\lfloor 2^{a-8\log_2 n}\rfloor .
\end{align}
Since $0<Q<S(\sigma)$, this gives $1\le K\le d^n$ for large $n$.
Under the input $\sigma^{\otimes n}$, the spectral law of $L_n(0)$
in \eqref{eq:nr-good} is the law of a sum of independent copies
of a variable with mean $Q$ and variance $V$. The Berry--Esseen
theorem gives $p\ge1-\epsilon+c(\log_2 n)/\sqrt n$ for some $c>0$
and all sufficiently large $n$. Our choice of $K$ gives
$K2^{-a}\le n^{-8}$ and $\log_2 K=nQ+o(n)$.
Thus $\sqrt{e_1}=O(n^{-2})$ by \eqref{eq:nr-e1}, and $e_2$ is
exponentially small. The fidelity bound in \eqref{eq:nr-recover}
proves achievability.

For $V=0$, take $a=nQ-2$. Since $L_n(0)\Omega=nQ\Omega$,
\eqref{eq:nr-good} gives $p=1$ and $\chi=\Omega$.
Partial trace then gives $e_2\le e_1$, so no entropy gap is needed.
Take $K=\lfloor c_\epsilon 2^{nQ}\rfloor$ with
$c_\epsilon=(\epsilon/8)^4$. For all sufficiently large $n$ we
have $1\le K\le d^n$. Equations \eqref{eq:nr-e1} and
\eqref{eq:nr-recover} give $e_1\le4\sqrt{c_\epsilon}$ and
$F_n^*(K)\ge1-4\sqrt{e_1}\ge1-\epsilon$.

Every transmission code also generates entanglement. All bounds
hold uniformly for $\epsilon$ in compact subsets of $(0,1)$,
where the normal density at $\Phi^{-1}(\epsilon)$ is bounded
away from zero. This completes the proof of \cref{thm:stable}.


\section{Third-order capacity for depolarizing channels}\label{sec:codes}
We prove achievability by random stabilizer coding and reduce the
converse for arbitrary codes to a fidelity bound at fixed error weight.
Both arguments count Weyl strings of a given weight. We first relate
the channel to \cref{thm:stable} and establish the monotonicity and
uniqueness properties used in \cref{cor:depol}.

\subsection{Weyl errors and the gain over hashing}\label{sec:comparison-exact}
For $i=(j,k)\in\mathbb Z_d^2$, set $W_i=X^jZ^k$, where $X|x\rangle=|x+1\bmod
d\rangle$ and $Z|x\rangle=e^{2\pi\mathrm{i}x/d}|x\rangle$. Write $q_0=a=1-p$ and
$q_i=b=p/(d^2-1)$ for $i\ne0$. For $0\le p\le1-d^{-2}$, the channel replaces the
input by $\pi$ with probability $\nu=\nu(p)=d^2b$ and retains it with probability
$\eta=\eta(p)=1-\nu$. We reserve $\epsilon$ for the coding error.
The channel, a Stinespring isometry and the corresponding complement are
\begin{align}
 \D_p(\rho)&=\D_{p,d}(\rho)=\eta\rho+\nu(\Tr\rho)\pi,\qquad
 V_p=\sum_i\sqrt{q_i}\,W_i\otimes|i\rangle,\qquad
 \cE_p(\rho)=\Tr_B V_p\rho V_p^\dagger .
 \label{eq:depol}
\end{align}
Here $V_p$ maps the input to the receiver $B$ and an environment $E$ with basis
$\{|i\rangle\}_{i\in\mathbb Z_d^2}$. The channel fixes $\pi$, and Weyl orthogonality
gives $\cE_p(\pi)=\Sigma_p=\diag(q)$. Hence $I_c(\pi,\D_p)=\log_2 d-H(q)/\ln 2=h_d(p)$.

\paragraph{Connection with \cref{thm:stable}.}
For $0\le p\le1-d^{-2}$, the recovery error satisfies
$r_{\rm rec}(\D_{p,d})=p$.
The identity recovery gives the upper bound by convexity.
For the lower bound, apply the channel to half of the maximally
entangled state $\Phi_d=|\Phi_d\rangle\langle\Phi_d|$. The largest eigenvalue of
$(\id\otimes\D_{p,d})(\Phi_d)$ is $1-p$, since
$\{(I\otimes W_i)|\Phi_d\rangle\}_i$ is an orthonormal basis and $a\ge b$.
For any recovery $\cR$, the operator $(\id\otimes\cR^*)(\Phi_d)$
is positive and has trace $\Tr[\cR(I)]/d=1$. Thus the test $\Phi_d$ accepts the
recovered state with probability at most $1-p$, whereas it accepts
$\Phi_d$ with certainty. The recovery error is therefore at least $p$.

For $p\le10^{-5}/d$, uniqueness and covariance force the optimizer to
be $I/d$, which gives the hashing rate. For $p>0$ in this range, the
normalized Choi state has marginal $I/d$ and eigenvalues equal to the
Weyl error probabilities. Substitution in \eqref{eq:nr-disp} gives
$v_d(p)$ in \eqref{eq:dispersion}.

\paragraph{The gain over hashing.}
Averaging over independent Weyl conjugations sends every joint input to
$\pi^{\otimes n}$ but can lower coherent information. For instance,
degenerate qubit codes achieve positive rates at some $p$ with
$h_2(p)\le0$ \cite{dss,kg,ahmed}.

Fix $n$ and a joint input $\rho$. At each output, compare the states induced by
$\rho$ and $\pi^{\otimes n}$, in that order. Denote the resulting relative entropies
by $D_B(p)$ at the receiver and $D_E(p)$ at the environment.
Converting the gain over hashing to nats gives
\begin{align}
 (\ln 2)[I_c(\rho,\D_p^{\otimes n})-nh_d(p)]
 &=\underbrace{D(\cE_p^{\otimes n}(\rho)\Vert\Sigma_p^{\otimes n})}_{D_E(p)}
 -\underbrace{D(\D_p^{\otimes n}(\rho)\Vert\pi^{\otimes n})}_{D_B(p)} .
 \label{eq:two}
\end{align}
To see this, observe that the diagonal of $\cE_p^{\otimes n}(\rho)$ in the
product Weyl basis is $q^{\otimes n}$ for every $\rho$. The expectation of
$\ln\Sigma_p^{\otimes n}$ in this output is therefore $-nH(q)$. At the receiver,
$\ln\pi^{\otimes n}$ is the scalar $-n\ln d$ times the identity. Expanding both
relative entropies gives \eqref{eq:two}.

The next proposition lets us pass from the open interval in
\cref{thm:third} to the closed interval in \cref{cor:depol}. It also
gives the uniqueness claim and the monotonicity used in \cref{sec:gain}.

\begin{boxproposition}[Monotonicity and uniqueness]\label{prop:threshold-interval}
The gain $\Gamma_d(p)=Q(\D_{p,d})-h_d(p)$ is nonnegative and
nondecreasing on $[0,1-d^{-2}]$. Its zero set is a closed interval
containing $0$. If $0\le p<p'\le1-d^{-2}$ and $\Gamma_d(p')=0$, then
for $\lambda=\eta(p')/\eta(p)$, every $n\ge1$ and every state $\rho$ on the
$n$ inputs, we have
\begin{align}
 I_c(\rho,\D_p^{\otimes n})-nh_d(p)
 &\le -\frac{1-\lambda}{\ln 2}D_B(p).
 \label{eq:unique}
\end{align}
In particular, $\pi^{\otimes n}$ uniquely maximizes
$I_c(\rho,\D_p^{\otimes n})$ at every $p<p'$.
\end{boxproposition}

\begin{proof}
Fix $0\le p<p'\le1-d^{-2}$ and put $\lambda=\eta(p')/\eta(p)$. By
\eqref{eq:depol}, we can realize $\D_{p'}^{\otimes n}$ by applying $\D_p^{\otimes
n}$ and then independently replacing each receiver output by $\pi$ with probability
$1-\lambda$. Data processing gives $D_B(p')\le D_B(p)$. In a dilation of the two
stages, the relative entropy between the two joint environment outputs equals
$D_E(p')$ by isometric equivalence of dilations on their supports. Tracing out the
second environment recovers the first, so data processing gives $D_E(p)\le
D_E(p')$.

Equations \eqref{eq:q} and \eqref{eq:two} express $\Gamma_d(p)$ as the supremum
of $(D_E(p)-D_B(p))/(n\ln2)$ over $n$ and $\rho$. Each term is nondecreasing, and
the choice $\rho=\pi^{\otimes n}$ gives zero. Since $\Gamma_d(0)=0$, the zero set is
an interval containing $0$. It is closed because it is the intersection over
$n,\rho$ of the closed sets where the continuous left-hand side of \eqref{eq:two} is
nonpositive.

For uniqueness we need the sharper inequality $D_B(p')\le\lambda D_B(p)$.
Apply \eqref{eq:replacement} with $\xi=\D_p^{\otimes n}(\rho)$ and
$\tau=\pi^{\otimes n}$. If $\Gamma_d(p')=0$, then $D_E(p)\le D_E(p')\le
D_B(p')\le\lambda D_B(p)$. Substituting into \eqref{eq:two} proves
\eqref{eq:unique}. Since $\lambda<1$, attaining the hashing rate forces $D_B(p)=0$.
The channel $\D_p$ is invertible as a linear map for these $p$, so only
$\rho=\pi^{\otimes n}$ attains that rate.
\end{proof}

\subsection{Achievability by stabilizer codes}\label{sec:stabilizer}
Fix a code of target dimension $K$ and write $D=d^n$ for the
dimension of the channel input. We measure its fidelity by
$F=\langle\Phi_K|\rho|\Phi_K\rangle$, where $\rho$ is the final state.
Let $J^n=(J_1,\ldots,J_n)$ be the string of independent Weyl labels
with law $q$ from \cref{sec:comparison-exact}. Conditional on its weight
$Z$ being $k$, the string is uniform on the set $T_k$ of strings with
exactly $k$ nonidentity factors. Thus
\begin{align}
 N_k&=|T_k|=\binom nk(d^2-1)^k,\qquad F=\E F_Z,\qquad Z\sim\Bin(n,p),
 \label{eq:weights}
\end{align}
where $F_k$ is the average fidelity over $T_k$.

For a cutoff $\ell$ near the mean, we use about $N_\ell$ syndromes
to identify the error with probability at least
$\Pr\{Z\le\ell\}-O(n^{-1/2})$. In composite dimensions, some pairs
of errors are more likely to share a syndrome. A conditional entropy
bound shows that these pairs contribute only an exponentially small
term to the decoding error.

\begin{boxlemma}[Stabilizer coding at a weight cutoff]\label{lem:stabilizer}
Fix $d\ge2$ and $0<p<1-d^{-2}$ with $h_d(p)>0$. For all sufficiently
large $n$ and every integer $\ell$ with $|\ell-np|\le n^{2/3}$, there is
a stabilizer code over $\mathbb Z_d$ with minimum-weight syndrome
decoding such that
\begin{align}
 m&=\lceil\log_d N_\ell\rceil,\qquad K=d^{n-m},\qquad
 F\ge\Pr\{Z\le\ell\}-O(n^{-1/2}).
 \label{eq:lower}
\end{align}
The error estimate is uniform in $\ell$. In particular, these codes
can achieve the hashing rate $h_d(p)$ with vanishing error.
\end{boxlemma}

\begin{proof}
Append $m$ ancillas in $\ket{0}$ to $n-m$ logical qudits and apply a
uniformly random Clifford unitary $U$ modulo global phase. Here the
Clifford group normalizes the Weyl operators up to phases. The code
space is the joint $+1$ eigenspace of the $m$ ancilla phase operators
conjugated by $U$. For the stated cutoffs, Stirling's formula gives
$m/n\to H(q)/\ln d<1$ uniformly, so this construction is well defined.

The decoder applies $U^\dagger$ and measures the ancillas in the
computational basis. For a Weyl error with label $x\in\mathbb Z_d^{2n}$,
the syndrome $s_U(x)$ consists of the $m$ ancilla shift coordinates
of $U^\dagger W_x U$, where $W_x$ denotes the tensor product of the
corresponding Weyl operators. Among physical errors $W_y$ with
$s_U(y)=s_U(x)$, the decoder chooses one of minimum weight, breaking
ties in a fixed order. It then inverts the logical component of
$U^\dagger W_y U$. Recovery is perfect whenever $y=x$ and also
when the two errors act identically on the code up to phase.
Thus $1-F$ is at most the probability of a wrong guess.

\emph{Syndrome collisions.}
For distinct labels $x,y$, let $g$ be the greatest common divisor of
$d$ and the $2n$ coordinates of $x-y$, and put $r=d/g$. The label
of $U^\dagger W_{x-y}U$ is uniform on the vectors $g u$ with
$u\in\mathbb Z_r^{2n}$ primitive, meaning that its coordinates
together with $r$ have greatest common divisor one.
Indeed, the Clifford orbits of Weyl labels are classified by $g$
\cite[Proposition~5 and Corollary~6]{farinholt}. To see the equivalence
with the classification up to multiplication by a unit, divide the
coordinate gcd by $g$. The quotient is a unit modulo $r$, which lifts
to a unit modulo $d$ by the Chinese remainder theorem.

The induced action on labels is additive because multiplication of
Weyl operators adds their labels up to a phase. Thus the syndromes
coincide precisely when the $m$ specified coordinates of $u$ vanish. Counting primitive vectors gives
\begin{align}
 \Pr_U\{s_U(x)=s_U(y)\}
 &=r^{-m}\prod_{\substack{s\mid r\\ s\ {\rm prime}}}
       \frac{1-s^{-(2n-m)}}{1-s^{-2n}}\le r^{-m}.
 \label{eq:stab-collision}
\end{align}
In $j$ coordinates the fraction of vectors divisible by a prime
$s\mid r$ in every coordinate is $s^{-j}$. These divisibility events
are independent for distinct primes by the Chinese remainder theorem.

\emph{Averaging over errors.}
For each proper divisor $g>1$ of $d$, set
$P_g(x)=\Pr\{J^n=x\mid J^n\bmod g=x\bmod g\}$, with reduction
taken coordinatewise. A union bound gives
\begin{align}
 \E_U[1-F]
 &\le \Pr\{Z>\ell\}
 +d^{-m}\sum_{k=0}^\ell\Pr\{Z=k\}\sum_{i=0}^k N_i
 +\sum_{\substack{g\mid d\\1<g<d}}
 \E\min\left\{1,\frac{(d/g)^{-m}}{P_g(J^n)}\right\}.
 \label{eq:stab-average}
\end{align}
An error $x$ of weight $k$ has at most $\sum_{i=0}^k N_i$ earlier
candidates. Each candidate with $g=1$ has collision probability at most $d^{-m}$.
For $g>1$, every earlier candidate with this divisor
has the same residue as $x$ and conditional probability at least
$P_g(x)$, since likelihood decreases with weight. There are at most
$1/P_g(x)$ such candidates. For each divisor we cap the union bound
from \eqref{eq:stab-collision} at one and average over $x$.

Since $\ell/n\to p<1-d^{-2}$, we can take a fixed $\zeta>1$ such
that $N_{i+1}/N_i\ge\zeta$ for $i<\ell$ and all sufficiently large $n$.
Thus $d^{-m}\sum_{i=0}^k N_i=O(\zeta^{k-\ell})$ for $k\le\ell$.
Summing this geometric bound against the binomial probabilities
gives $O(n^{-1/2})$ because $\max_k\Pr\{Z=k\}=O(n^{-1/2})$.

\emph{Composite dimensions.}
The last sum in \eqref{eq:stab-average} is empty for prime $d$.
For $g\mid d$, let $H_g$ denote the entropy in nats of $J_1\bmod g$,
so $H_d=H(q)$. We claim that
\begin{align}
 \frac{H_g}{\ln g}&>\frac{H_d}{\ln d}
 \qquad (1<g<d,\ g\mid d).
 \label{eq:stab-gap}
\end{align}
The law of $J_1$ is the mixture of the point mass at zero with
weight $\eta$ and the uniform law on $\mathbb Z_d^2$ with weight
$\nu$. Reduction modulo $g$ preserves these weights and replaces
the uniform law by the uniform law on $\mathbb Z_g^2$. For $u\ge0$
set $b_u=\nu e^{-u}$. The function
\begin{align}
 f(u)&=-(\eta+b_u)\ln(\eta+b_u)-(\nu-b_u)\ln b_u,\qquad
 f''(u)=b_u\left(\frac{\eta}{\eta+b_u}-\ln(1+\eta/b_u)\right)<0
\end{align}
satisfies $f(0)=0$ and $f(2\ln g)=H_g$. The sign follows from
$\ln(1+x)>x/(1+x)$ for $x>0$. Strict concavity makes
$f(u)/u$ strictly decreasing for $u>0$, proving \eqref{eq:stab-gap}.

The conditional information $-\ln P_g(J^n)$ is a sum of $n$
independent bounded variables of mean $H_d-H_g$. For any fixed
$\delta>0$, Hoeffding's inequality bounds the probability that this
sum exceeds $n(H_d-H_g+\delta)$ by an exponentially small term.
On the complementary event,
\begin{align}
 \frac{(d/g)^{-m}}{P_g(J^n)}
 &\le \exp\!\big(n(H_d-H_g+\delta)-m\ln(d/g)\big)
 =\exp\!\big(n(H_d\log_d g-H_g+\delta+o(1))\big).
\end{align}
Here $m/n\to H_d/\ln d$ uniformly in $\ell$. By \eqref{eq:stab-gap}
we can choose $\delta>0$ small enough to make the exponent negative
and linear in $n$ for every proper divisor $g>1$. This proves that
the last sum in \eqref{eq:stab-average} is exponentially small.

Some deterministic choice of $U$ therefore satisfies \eqref{eq:lower}.
Taking $\ell=\lfloor np+n^{2/3}\rfloor$ makes the upper binomial tail
vanish and gives $(\log_2 K)/n\to h_d(p)$. Every transmission code
also generates entanglement, so the construction applies to both tasks.
\end{proof}

\subsection{Matching the stabilizer rate at fixed error}\label{sec:inversion}
If all weight-$k$ errors mapped a $K$-dimensional code to mutually
orthogonal subspaces, dimension counting would give $KN_k\le D$.
For arbitrary codes, it suffices to bound the decay of $F_k$ as
$KN_k/D$ grows. The next lemma shows how such a bound matches
the stabilizer construction to within a constant factor in dimension.

\begin{boxlemma}[Fidelity at fixed weight]\label{lem:inversion}
Fix $p$ with $h_d(p)>0$ and an interval $[t_-,t_+]\subset(0,1-d^{-2})$
with $t_-<p<t_+$. Suppose that for every code and every weight $k$
with $t_-\le k/n\le t_+$ we have
\begin{align}
 F_k&\le\min\{1,C(D/(KN_k))^\alpha\}
 \label{eq:shell}
\end{align}
for constants $\alpha>0$ and $C<\infty$ independent of $n,k,K$ and
the code. Then \eqref{eq:third} holds for both tasks at every fixed
$0<\epsilon<1$, and stabilizer codes attain the expansion.
\end{boxlemma}

\begin{proof}
\emph{Converse.}
Choose an integer cutoff $\ell=np+O(\sqrt n)$. We claim that every
code of dimension $K\ge D/N_\ell$ has fidelity bounded by
\begin{align}\label{eq:upper}
 F\le \Pr\{Z\le \ell\}+O(n^{-1/2}).
\end{align}
For sufficiently large $n$, the ratio
$N_{k+1}/N_k=(d^2-1)(n-k)/(k+1)$ exceeds a fixed $\zeta>1$
for $0\le k\le nt_+$, since $t_+<1-d^{-2}$.
Thus \eqref{eq:shell} gives $F_{\ell+j}\le C\zeta^{-\alpha j}$
for $1\le j\le nt_+-\ell$. Multiplying the geometric sum by
$\max_k\Pr\{Z=k\}=O(n^{-1/2})$ bounds the contribution of these
weights to $F$. The remaining upper tail $\Pr\{Z>nt_+\}$ is
exponentially small because $p<t_+$.

\emph{Inverting the binomial bounds.}
Set $\ell_0=np+\sqrt{np(1-p)}\,\Phi^{-1}(1-\epsilon)$.
For fixed $L>0$, use $\ell=\lfloor \ell_0-L\rfloor$ in the converse
bound \eqref{eq:upper} and $\ell=\lceil \ell_0+L\rceil$ in the
stabilizer bound \eqref{eq:lower} of \cref{lem:stabilizer}.
Both error estimates are uniform for
$|\ell-np|\le(1+|\Phi^{-1}(1-\epsilon)|)\sqrt n$, a range that
eventually contains both cutoffs. By the Berry--Esseen theorem,
the binomial distribution function differs from its normal
approximation by $O(n^{-1/2})$. The normal density is positive at
the quantile, so a sufficiently large fixed $L$ makes the upper
bound strictly less than $1-\epsilon$ and the lower bound at least
$1-\epsilon$.

At either cutoff, Stirling's formula gives
$\log_2(D/N_\ell)=n h_d(\ell/n)+\tfrac12\log_2 n+O(1)$.
Expanding about $p$ and using
$h_d'(p)=-\log_2((1-p)(d^2-1)/p)$ and
$\Phi^{-1}(1-\epsilon)=-\Phi^{-1}(\epsilon)$, we obtain
\begin{align}
 \log_2(D/N_\ell)=n h_d(p)+\sqrt{nv_d(p)}\,\Phi^{-1}(\epsilon)
                 +\tfrac12\log_2 n+O(1).
\end{align}
The converse excludes $K\ge D/N_\ell$ at the smaller cutoff.
At the larger cutoff, \cref{lem:stabilizer} gives a code with
\begin{align}
 \frac{D}{dN_\ell}&<K=d^{n-\lceil\log_d N_\ell\rceil}\le\frac{D}{N_\ell}.
 \label{eq:stab-rounding}
\end{align}
Rounding the redundancy up to a whole number of qudits costs less
than $\log_2 d$ bits. Thus the stabilizer code attains \eqref{eq:third}
for both tasks up to the bounded remainder.
\end{proof}

\subsection{A rank bound for arbitrary encoders and decoders}\label{sec:rank}
Fix a weight $k$ in the range of \cref{lem:inversion} and put
$t=k/n$. The conditional fidelity $F_k$ is independent of $p$.
We may therefore evaluate it at noise level $t$, where the mean
weight is exactly $k$. Let $V_t\colon A\to BE$ be the isometry
in \eqref{eq:depol} and set $\Pi_t=V_tV_t^\dagger$.
Let $P$ project onto the span of the environment basis vectors
indexed by $T_k$ in $E^n$. Suppressing identities, define
\begin{align}
 \mathsf{w}_k=\Pr\{\Bin(n,t)=k\}\asymp n^{-1/2},\quad
 V_{[k]}=\mathsf{w}_k^{-1/2}P V_t^{\otimes n},\quad \Pi_{[k]}=V_{[k]}V_{[k]}^\dagger .
\end{align}
Each string in $T_k$ has amplitude $1/\sqrt{N_k}$ in $V_{[k]}$,
so $V_{[k]}$ is an isometric dilation of the conditional channel.
Here $\mathsf{w}_k$ is the mass of the entire weight class at $t=k/n$.
Its estimate is uniform for $t$ in compact subintervals of $(0,1)$.

The following lemma bounds $F_k$ by comparing the rank of a
projection on the environment with the largest eigenvalue of
a marginal on the receiver.

\begin{boxlemma}[Reduction to a rank bound]\label{le:rank}
Suppose that for every auxiliary space $R$, every
$G\colon R\to B^n E^n$ with $PG=G$, and every rank-$e$
orthogonal projection $H\le P$ on $E^n$, we have
\begin{align}\label{eq:rank}
 \norm{H\Pi_{[k]}G}_2^2
 \le C\sqrt{De/N_k}\,\norm{G}_2\,
       \norm{\Tr_{E^n}GG^\dagger}_\infty^{1/2}
\end{align}
with $C$ independent of $n,k,R,G,H$. Then \eqref{eq:shell}
holds with $\alpha=1/4$.
\end{boxlemma}
\begin{proof}
A transmission encoder prepares a state on $RA^n$ with $\dim R=K$.
Allowing all such states gives the generation problem. For a fixed
decoder, $F_k$ is affine in the input state, so a pure input
suffices for the upper bound. Dilate the decoder to an isometry
$U\colon B^n\to\widehat B F_0$ with $\dim\widehat B=K$ and decoder environment $F_0$. Project the final pure state
onto $\ket{\Phi_K}$ and express the squared norm of the resulting
vector as a supremum over unit vectors $\tau$ on $F_0E^n$. Optimizing
also over the input gives
\begin{align}
 F_k&\le\sup_{\norm{\tau}=1}\bra{u}\Pi_{[k]}\ket{u},\notag\\
 u&=(I_R\otimes U^\dagger\otimes I_{E^n})(\ket{\Phi_K}_{R\widehat B}\otimes\ket{\tau}_{F_0E^n}).
\end{align}
We may restrict the supremum to $\tau$ with $P\tau=\tau$,
since the conditional channel has environment support in $P$.
For fixed $\tau$, the maximum squared overlap over pure inputs
is $\|(I_R\otimes V_{[k]}^\dagger)u\|^2$.

Order the Schmidt coefficients of $\tau$ across $F_0:E^n$ in
nonincreasing order. Let $\tau_j$ be the sum of the Schmidt terms
with indices $2^j,\ldots,2^{j+1}-1$ for $j\ge0$, truncating the
last block if necessary. Write $u_j$ for $u$ with $\tau$ replaced
by $\tau_j$, let $a_j=\|\tau_j\|$, and let $H_j$ project onto
the support of the $E^n$ marginal of $\tau_j$. Set $a_{-1}=a_0$.
Then $\sum_j a_j^2=1$, $\norm{u_j}\le a_j\le\sqrt2a_{j-1}$,
$\operatorname{rank}H_j\le2^j$, and
\begin{align}
 (u_j)_{B^n}=\Tr_{RE^n}|u_j\rangle\langle u_j|\le\frac{2a_{j-1}^2}{K2^j}I .
\end{align}
For $j\ge1$, each squared Schmidt coefficient in block $j$ is at
most the preceding block average $a_{j-1}^2/2^{j-1}$. The marginal
of the target on $\widehat B$ is $I/K$, and compression by $U^\dagger$
cannot increase the operator norm. The same bound for $j=0$ follows
from $a_{-1}=a_0$.

For $i\le j$, represent $u_j$ by a matrix $G$ with column index
in $R$ and row index in $B^nE^n$. Then $PG=G$ and
$\Tr_{E^n}GG^\dagger=(u_j)_{B^n}$. Since $H_i u_i=u_i$,
Cauchy--Schwarz bounds the absolute value of the cross term by
$a_i\norm{H_i\Pi_{[k]}G}_2$. Applying \eqref{eq:rank} with
$H=H_i$ combines the rank bound $e\le2^i$ with the factor $2^{-j}$
in the marginal bound. Taking square roots gives
\begin{align}
 |\bra{u_i}\Pi_{[k]}\ket{u_j}|
 \le C' a_i a_{j-1}\left(\frac{D}{K N_k}\right)^{1/4}
                       2^{-(j-i)/4}.
\end{align}
For each fixed $j-i\ge0$, Cauchy--Schwarz bounds the sum of
$a_i a_{j-1}$ over $i$ by $\sqrt2$. The factor
$2^{-(j-i)/4}$ is summable over the offsets. Hermitian
symmetry handles $i>j$, proving \eqref{eq:shell}.
\end{proof}

\Needspace{10\baselineskip}
\section{A fixed-weight converse}\label{sec:weighttransfer}
The normalization $\mathsf{w}_k^{-1/2}$ of $V_{[k]}$ grows as $n^{1/4}$.
Losing any power of $n$ in \eqref{eq:rank} could therefore change
the coefficient of $\log_2 n$ in \eqref{eq:third}. We show how a
single estimate for the product channel recovers the full cost of
conditioning, with a factor of order $n^{-1/4}$ from each side of
the inner product in \eqref{eq:center}.

Fix $t\in(0,1-d^{-2})$ and $0<\lambda<1$. Equip the matrices on $E$
with the Hilbert--Schmidt inner product $\langle F,G\rangle=\Tr F^\dagger G$.
For $\Omega_t=\sqrt{\Sigma_t}$, define
\begin{align}
 \vacD_t(F)&=\lambda F+(1-\lambda)\langle\Omega_t,F\rangle\Omega_t,\qquad
 \mathcal C_t(F)=V_t\mathcal L_t(\vacD_t^{-1}(F)),
 \label{eq:weighted-map}
\end{align}
where $\mathcal L_t(F)=\cE_t^*(\Sigma_t^{-1/4}F\Sigma_t^{-1/4})$
as in \cref{sec:moment-main}. Since $\|\Omega_t\|_2=1$, the map
$\vacD_t$ fixes $\Omega_t$ and multiplies its orthogonal complement
by $\lambda$. In particular, $\mathcal C_t(\Omega_t)=V_t$.
Write $\mathcal C_t^*$ for the Hilbert--Schmidt adjoint.

\begin{boxlemma}[Conditioning on a fixed weight]\label{le:inner}
Let $t$ range over a closed interval $[t_-,t_+]\subset(0,1-d^{-2})$.
Suppose that for one $0<\lambda<1$, every $t$ in the interval,
every $m\ge1$, every auxiliary space $R$ and all
$G\colon R\to(BE)^m$ and $S\colon R\to A^m$, we have
\begin{align}\label{eq:prod}
 \norm{(\mathcal C_t^*)^{\otimes m}(GS^\dagger)}_2
 &\le d^{m/2}\norm{\Tr_{E^m}GG^\dagger}_\infty^{1/2}\norm{S}_2 .
\end{align}
Then \eqref{eq:rank} holds uniformly for $k/n\in[t_-,t_+]$.
\end{boxlemma}

\begin{proof}
Take $t=k/n$, let $G,H$ be as in \cref{le:rank} and set
$S=V_{[k]}^\dagger G$. We first express the desired norm as an
inner product for the product channel. With $V=V_t^{\otimes n}$,
\begin{align}
 \left\langle\vacD_t^{\otimes n}(H),
       (\mathcal C_t^*)^{\otimes n}(GS^\dagger)\right\rangle
 &=\sqrt{N_k/\mathsf{w}_k}\,
       \Tr S^\dagger V^\dagger H V V^\dagger G \notag\\
 &=\mathsf{w}_k\sqrt{N_k}\,\norm{H\Pi_{[k]}G}_2^2 .
 \label{eq:center}
\end{align}
For the first equality, each label in $T_k$ has probability
$\mathsf{w}_k/N_k$ under $\Sigma_t^{\otimes n}$. Thus $H=PHP$ gives
$\mathcal C_t^{\otimes n}(\vacD_t^{\otimes n}(H))
=\sqrt{N_k/\mathsf{w}_k}\,VV^\dagger HV$.
For the second equality, $PG=G$ and $H=HP$
give $V^\dagger G=\sqrt{\mathsf{w}_k}\,S$ and
$HV=\sqrt{\mathsf{w}_k}\,H V_{[k]}$. We also used $H^2=H$.

Select each site independently with probability $1-\lambda$.
Let $J$ be the selected set, $j=|J|$ and $I=J^c$. Then
$\vacD_t^{\otimes n}$ is the average of the projections onto $\Omega_t$ on
the sites in $J$, tensored with the identity on $I$. Each projection
is orthogonal, so we may apply it to both arguments of the inner product. We show that
each projected norm gains a factor of order $(j+1)^{-1/4}$.

\emph{Environment.}
Contract $H$ with $\bra{\Omega_t}^{\otimes J}$ to obtain $H_I$.
Fix the row and column labels on $I$. The contraction sums entries
that are diagonal on $J$, weighted by the square roots of the
corresponding product probabilities. Since $H=PHP$, a nonzero term
requires both labels on $I$ to have the same weight $s$ and the
common label on $J$ to have weight $k-s$. The sum of the squared
weights in the contraction is therefore $\Pr\{\Bin(j,t)=k-s\}$.
Cauchy--Schwarz and $\|H\|_2^2=e$ give
\begin{align}\label{eq:gain1}
 \norm{H_I}_2^2\le \max_\ell\Pr\{\Bin(j,t)=\ell\}\norm{H}_2^2
     \le C(j+1)^{-1/2}e .
\end{align}

\emph{Receiver.}
By \eqref{eq:weighted-map},
$\langle\Omega_t,\mathcal C_t^*(Z)\rangle=\Tr V_t^\dagger Z$.
Contracting the second argument on $J$ gives
\begin{align}
 (\mathcal C_t^*)^{\otimes I}(G_I S_I^\dagger),\qquad
 G_I S_I^\dagger=\Tr_{A_J}\big[(V_t^{\dagger\otimes J}\otimes I)G S^\dagger\big].
\end{align}
Here the partial trace contracts the common $A_J$ indices.
To obtain $G_I$ and $S_I$, move the $A_J$ output indices of
$(V_t^{\dagger\otimes J}\otimes I)G$ and $S$ into their common
column index. In particular, $\norm{S_I}_2=\norm{S}_2$.

On the subspace where the environment label on $I$ has weight $s$,
the operator $V_t^{\dagger\otimes J}P V_t^{\otimes J}$ equals
$\Pr\{\Bin(j,t)=k-s\}$ times the identity, since every Weyl string
is unitary. Taking the maximum over $s$ bounds
$\norm{P V_t^{\otimes J}}_\infty^2$ and gives
\begin{align}\label{eq:local}
 P\Pi_t^{\otimes J}P\le C(j+1)^{-1/2}P .
\end{align}
Every positive operator $X$ on $B_I$ commutes with $P$ and
$\Pi_t^{\otimes J}$. Multiply \eqref{eq:local} by $X$, take the
trace against $GG^\dagger$ and use $PG=G$. Since $X$ was arbitrary,
we obtain
\begin{align}
 \Tr_{E_I}G_I G_I^\dagger
 \le C(j+1)^{-1/2}\Tr_{B_J}\big[\Tr_{E^n}GG^\dagger\big].
\end{align}
Taking the partial trace over $B_J$ increases the operator norm by
at most a factor $d^j$. After taking square roots, this factor
combines with $d^{(n-j)/2}$ in \eqref{eq:prod} on $I$ to give
$d^{n/2}=\sqrt D$. When $I$ is empty we use scalar Cauchy--Schwarz.

\emph{Cancellation.}
Apply Cauchy--Schwarz to the projected inner product, use
\eqref{eq:gain1} and \eqref{eq:prod}, and average over $J$. This gives
\begin{align}
 \mathsf{w}_k\sqrt{N_k}\,\norm{H\Pi_{[k]}G}_2^2
 &\le C\sqrt{De}\,\norm{\Tr_{E^n}GG^\dagger}_\infty^{1/2}
         \norm{S}_2\,\E[(|J|+1)^{-1/2}] .
 \label{eq:condition}
\end{align}
Since $|J|\sim\Bin(n,1-\lambda)$, the probability that
$|J|<n(1-\lambda)/2$ is exponentially small. The expectation is
therefore $O(n^{-1/2})=O(\mathsf{w}_k)$ uniformly on the interval.
The factor $\mathsf{w}_k$ cancels, and $\norm{S}_2\le\norm{G}_2$
now yields the rank bound \eqref{eq:rank}.
\end{proof}

\Needspace{10\baselineskip}
\section{Haar comparison and the third-order expansion}\label{sec:haar-main}
It remains to verify \eqref{eq:prod}. The inverse of $\vacD_t$ amplifies
the component orthogonal to $\sqrt{\Sigma_t}$ by $1/\lambda$. We
compensate for this amplification by proving a strict bound on the
receiver second moment in precisely those directions. The same Haar
measurement works in every dimension.

\subsection{A strict comparison of second moments}\label{sec:strict-moment}
We first work at a single noise level $p$, which we will later set to
$t=k/n$. Take $(\cB,\cE,\sigma)=(\D_p,\cE_p,\pi)$ with $0<p<1-d^{-2}$. Since
$\Tr\pi\mathcal L(F)=\Tr(\sqrt{\Sigma_p}F)$ and $\eta>0$, we can separate the scalar
and traceless parts of $\mathcal L(F)$ as follows.
\begin{align}
 \mathcal L(F)&=cI+\eta T,\qquad c=\Tr(\sqrt{\Sigma_p}F),\qquad
 \Tr T=0,\qquad s=\Tr T^\dagger T .
 \label{eq:haar-input}
\end{align}
We use $g_P(c,T)$ and $M(c,T)$ from \cref{sec:haar-tools}.

On the input, $g_P(c,\eta T)$ has first moment $\mathcal L(F)$. On the
receiver, we use $g_P(c,T)$ because $\D_p^*(T)=\eta T$ for traceless $T$. To enforce
the operator inequality in \eqref{eq:twoorder}, we add $LsI$ to the receiver moment,
with $L\ge0$. This correction is itself a second moment, with scalar functionals
$\sqrt L\,T_{ij}$ and operator weights $I$. Increasing $L$ relaxes the operator
inequality and raises the reference expectation by $Ls$. To determine a sufficient
correction, set $\gamma=(d+1)/(d+2)$ and define
\begin{align}
 \theta&=\frac{d^2+d+2}{(d+2)^2},\qquad
 r=4(1-\gamma)+\nu\gamma(3-2/d),\notag\\
 L_*&=\frac{\nu r-\gamma+\sqrt{(\gamma+\nu r)^2+16\nu\theta}}2 .
 \label{eq:padding}
\end{align}

Set $\beta=2\sqrt{ab}+(d^2-2)b$ and define
\begin{align}
 \rho_d(p)&=\frac{\beta(d+1+dL_*)}{\eta^2}.
 \label{eq:haar-ratio}
\end{align}

\begin{boxlemma}[Haar comparison]\label{lem:haar-order}
For $d\ge2$ and $0<p<1-d^{-2}$, we have $0\le L_*\le4\nu$.
The moments $A(F)=M(c,\eta T)$ and $U_B(F)=M(c,T)+L_*sI$ satisfy
\begin{align}
 V_p A(F)V_p^\dagger&\le U_B(F)\otimes I,\qquad
 \Tr\pi U_B(F)\le |c|^2+\rho_d(p)\|F-c\sqrt{\Sigma_p}\|_2^2
 \label{eq:order}
\end{align}
for every matrix $F$ on $E$.
\end{boxlemma}

\begin{proof}
\emph{Trace bound.} Write $\Sigma=\Sigma_p$ and $F_\perp=F-c\sqrt\Sigma$.
By \eqref{eq:depol} and \eqref{eq:haar-input},
\begin{align}
 cI+\eta T&=\sum_{i,j}(q_iq_j)^{1/4}F_{ij}W_i^\dagger W_j,\qquad
 \eta^2s\le d\beta\|F_\perp\|_2^2 .
 \label{eq:T}
\end{align}
The diagonal entries contribute $cI$. For a nonzero shift $v$, only pairs with
$j=i+v$ contribute to the coefficient of $W_v$, since $W_i^\dagger W_{i+v}$ is a
phase times $W_v$. Cauchy--Schwarz bounds the squared modulus of this coefficient by
$\beta\sum_i|F_{i,i+v}|^2$, using $\sum_i\sqrt{q_iq_{i+v}}=\beta$. Summing over
disjoint shifts and using $\Tr W_v^\dagger W_{v'}=d\delta_{vv'}$ proves the bound on
$s$.

For any $L\ge0$, \eqref{eq:M} and \eqref{eq:T} give
\begin{align}
 \Tr\pi\big(M(c,T)+LsI\big)
 &=|c|^2+(1+1/d+L)s
 \le |c|^2+\frac{\beta(d+1+dL)}{\eta^2}\|F_\perp\|_2^2 .
 \label{eq:trace}
\end{align}
Taking $L=L_*$ gives the trace bound in \eqref{eq:order}.

\emph{Operator bound.} Write $U=M(c,T)+LsI$ and $A=A(F)$. Multiplying $c$ and $T$
by a common phase makes $c$ real without changing either moment. Write
$T=H_1+\mathrm{i}H_2$ with $H_1,H_2$ Hermitian. Both moments split into the
contributions from $(c,H_1)$ and $(0,H_2)$ because $g_P$ is real on real scalars and
Hermitian matrices. Also $s=\Tr H_1^2+\Tr H_2^2$. For $T=0$ the bound follows from
$V_pV_p^\dagger\le I$. By homogeneity it therefore suffices to treat Hermitian $T$
with $s=1$.

Let $x_i$ be the eigenvalues of $T$. Then $\sum_i x_i=0$ and
$\sum_i x_i^2=1$. By \eqref{eq:M}, the eigenvalues $u_i,\ell_i$
of $U,A$ in this basis satisfy
\begin{align}
 C_i&=\gamma(1+2x_i^2),\qquad
 u_i=c^2+2cx_i+C_i+L,\qquad
 \ell_i=c^2+2\eta cx_i+\eta^2 C_i .
\end{align}
The bound $u_i\ge(c+x_i)^2+\gamma+L>0$ allows us to set $K=(U^{-1/2}\otimes
I)V_pA^{1/2}$. The desired inequality $V_pAV_p^\dagger\le U\otimes I$ is equivalent
to $KK^\dagger\le I$, hence to $K^\dagger K=A^{1/2}\D_p^*(U^{-1})A^{1/2}\le I$. In
the eigenbasis of $T$, both $A$ and $\D_p^*(U^{-1})=\eta U^{-1}+(\nu/d)(\Tr
U^{-1})I$ are diagonal. With $w_{ij}=\eta\delta_{ij}+\nu/d$, the condition for each
$i$ becomes
\begin{align}
 \ell_i&\le\left(\sum_j w_{ij}/u_j\right)^{-1}.
 \label{eq:harmonic}
\end{align}
The weighted arithmetic mean $\sum_jw_{ij}u_j$ exceeds $\ell_i$ by $L+\nu(\eta
C_i+1+1/d)$. To prove \eqref{eq:harmonic}, we bound the difference between the
arithmetic and harmonic means by this amount. First observe that
\begin{align}
 \sum_j w_{ij}u_j-\left(\sum_j w_{ij}/u_j\right)^{-1}
 &=\min_{z\in\mathbb R}\sum_j w_{ij}\frac{(u_j-z)^2}{u_j}
 \le\frac{\nu}{d}\sum_j\frac{(u_i-u_j)^2}{u_j}.
 \label{eq:deficit}
\end{align}
Completing the square gives the equality. Choosing $z=u_i$ eliminates the term
with weight $\eta$ and gives the upper bound.

For $i\ne j$, projecting $\gamma e_i-(1-\gamma)e_j$ onto the
zero-sum subspace gives
$|\gamma x_i-(1-\gamma)x_j|^2\le\gamma^2+(1-\gamma)^2-(2\gamma-1)^2/d
=\theta$. Hence
\begin{align}
 \frac{(u_i-u_j)^2}{u_j}
 &=4(x_i-x_j)^2\frac{(c+x_j+\gamma x_i-(1-\gamma)x_j)^2}{u_j}
 \le 4(x_i-x_j)^2\left(1+\frac{\theta}{\gamma+L}\right).
\end{align}
The inequality follows by Cauchy--Schwarz with $u_j\ge(c+x_j)^2+\gamma+L$. Set
$K_L=4+4\theta/(\gamma+L)$. Since $d^{-1}\sum_j(x_i-x_j)^2=x_i^2+1/d$,
\eqref{eq:deficit} bounds the difference of the means by $\nu K_L(x_i^2+1/d)$. To
compare this with $L+\nu(\eta C_i+1+1/d)$, use
\begin{align}
 K_L(x_i^2+1/d)-\eta C_i-1-1/d
 &\le K_L-\eta\gamma(3-2/d)-1-1/d
 =r+\frac{4\theta}{\gamma+L}.
\end{align}
Indeed, $K_L-2\eta\gamma>0$ and projecting $e_i$ onto the zero-sum
subspace gives $x_i^2\le1-1/d$. The equality uses
$(2\gamma-1)/d=1-\gamma$ and $\eta=1-\nu$. Thus \eqref{eq:harmonic} follows if
\begin{align}
 L&\ge\nu\left(r+\frac{4\theta}{\gamma+L}\right).
 \label{eq:scalar}
\end{align}
The right side decreases in $L$, so \eqref{eq:scalar} holds exactly
when $L\ge L_*$, with $L_*$ as in \eqref{eq:padding}. Since $\theta\le\gamma^2$,
\begin{align}
 r+\frac{4\theta}{\gamma+4\nu}
 &\le4+\nu\gamma\left(3-\frac2d-\frac{16}{\gamma+4\nu}\right)\le4 .
\end{align}
The last inequality uses $\gamma+4\nu\le5$. Hence $L=4\nu$
satisfies \eqref{eq:scalar}, proving $L_*\le4\nu$.
\end{proof}

\subsection{The Haar threshold}\label{sec:haar-threshold}
Define $\pH(d)$ as the unique solution in $(0,1-d^{-2})$ of
\begin{align}
 \beta(d+1+dL_*)&=\eta^2 .
 \label{eq:haarroot}
\end{align}
Indeed, $\beta=1-(\sqrt a-\sqrt b)^2$ increases from zero to one,
$L_*$ increases by \eqref{eq:scalar}, and $\eta^2$ decreases from one
to zero. Thus $\rho_d(p)<1$ precisely when $0<p<\pH(d)$ in this range.

Both \cref{lem:stabilizer} and \cref{lem:inversion} require a positive
hashing rate. For $0<p\le\pH(d)$ the Weyl probabilities satisfy
\begin{align}
 \frac{H(q)}{\ln 2}
 &=2\sum_i q_i\log_2\frac{1}{\sqrt{q_i}}
 \le 2\log_2\sum_i\sqrt{q_i}
 =\log_2\!\big(1+(d^2-1)\beta\big)<\log_2 d .
 \label{eq:haar-positive}
\end{align}
The first inequality is Jensen's inequality. The last follows from
$(d+1)\beta\le\eta^2<1$. Thus $h_d(p)>0$ even at the threshold.

For $p=\kappa/d$ with $\kappa>0$ fixed, we have $d\beta\to\kappa$,
$\eta\to1$ and $0\le L_*\le4\nu\to0$. Thus $\rho_d(\kappa/d)\to\kappa$.
Taking $\kappa$ on either side of $1$ proves $d\,\pH(d)\to1$.

\begin{table}[H]
\centering
\caption{Haar thresholds from \eqref{eq:haarroot}, rounded down to eight
decimal places. Each displayed probability lies in the open interval
of \cref{thm:third}.}\label{tab:qudit}
\small
\setlength{\tabcolsep}{4pt}
\renewcommand{\arraystretch}{1.18}
\begin{tabular*}{\linewidth}{@{\extracolsep{\fill}}lrrrrrrr@{}}
\hline
$d$&2&3&4&5&8&10&100\\ \hline
$\pH(d)$&0.04317166&0.04949935&0.04941848&0.04768132&0.04123829&0.03750534&0.00771899\\ \hline
\end{tabular*}
\end{table}

For each entry $x$ in \cref{tab:qudit}, substitution gives
$\rho_d(x)<1<\rho_d(x+10^{-8})$. To check these inequalities with
rational arithmetic, round each square root $\sqrt y$ in $\beta$ and
$L_*$ up to $10^{-13}(1+\lfloor10^{13}\sqrt y\rfloor)$ at $x$ and
down to $10^{-13}\lfloor10^{13}\sqrt y\rfloor$ at $x+10^{-8}$.

\subsection{From the Haar comparison to the expansion}\label{sec:third-proof}
\begin{proof}[Proof of \cref{thm:third}]
Fix $0<p<\pH(d)$ and choose $0<t_-<p<t_+<\pH(d)$.
By continuity we may take
\begin{align}
 \lambda^2&=\max_{t\in[t_-,t_+]}\rho_d(t)<1 .
 \label{eq:uniform-contraction}
\end{align}
Apply \cref{lem:haar-order} at each $t$ in this interval. In the
functionals that define both moments, replace $F$ by
$\vacD_t^{-1}(F)=c\Omega_t+\lambda^{-1}(F-c\Omega_t)$, where
$c=\langle\Omega_t,F\rangle$. The operator inequality in
\eqref{eq:order} still holds and the trace bound becomes
\begin{align}
 \Tr\pi U_B(\vacD_t^{-1}(F))
 &\le |c|^2+\frac{\rho_d(t)}{\lambda^2}\|F-c\Omega_t\|_2^2
 \le\|F\|_2^2 .
 \label{eq:strict-moment}
\end{align}

For a joint matrix $F$ on $E^m$, put $C_F=\mathcal C_t^{\otimes m}(F)$.
Form the receiver moment $U_m(F)$ using products of the modified
functionals. The moment argument of \cref{lem:measure} up to \eqref{eq:cq-transfer}
uses only linearity and the two moment bounds, so it applies to the
modified first moment even though $\vacD_t^{-1}$ need not preserve
positivity. We obtain
\begin{align}
 C_F C_F^\dagger&\le U_m(F)\otimes I,\qquad
 \Tr U_m(F)\le d^m\|F\|_2^2 .
\end{align}
Indeed, the modified input first moment is $\mathcal L_t\vacD_t^{-1}$
and the receiver reference state is $\pi^{\otimes m}=I/d^m$.
For $G,S$ as in \cref{le:inner}, it follows that
\begin{align}
 \left|\left\langle F,(\mathcal C_t^*)^{\otimes m}(GS^\dagger)
      \right\rangle\right|
 &=|\Tr C_F^\dagger GS^\dagger|
 \le\|S\|_2\sqrt{\Tr[U_m(F)\Tr_{E^m}GG^\dagger]} \notag\\
 &\le d^{m/2}\|F\|_2\|S\|_2\|\Tr_{E^m}GG^\dagger\|_\infty^{1/2}.
\end{align}
The first inequality uses Cauchy--Schwarz and the operator bound on
$C_F C_F^\dagger$. The second uses the trace bound on $U_m(F)$.
Taking the supremum over $\|F\|_2=1$ gives \eqref{eq:prod} with
the same $\lambda$ throughout $[t_-,t_+]$.

By \cref{le:inner}, the rank bound \eqref{eq:rank} holds uniformly
for $k/n\in[t_-,t_+]$. \Cref{le:rank} gives the fidelity estimate
\eqref{eq:shell} with $\alpha=1/4$. Since $h_d(p)>0$, \cref{lem:inversion}
matches this converse with the stabilizer codes of \cref{lem:stabilizer}.
This proves \eqref{eq:third} and the third-order optimality of stabilizer
codes for both tasks.
\end{proof}

\begin{boxremark}[Larger noise intervals]\label{rem:larger-intervals}
The threshold $\pH(d)$ reflects our choice of receiver moment.
For qubits, a comparison in the Pauli basis followed by complex
interpolation at fixed weight extends \eqref{eq:third} to $0<p<0.05468356$.
For $d\ge3$, one can replace the scalar correction $L_*sI$ by a
suitable multiple of $M(0,T)$ and sharpen the harmonic mean bound
in \eqref{eq:harmonic}. This gives, for example, $0<p<0.05270005$
for $d=3$ and $0<p<0.05313127$ for $d=4$. We omit the details
to keep the proof uniform in $d$.
\end{boxremark}
\FloatBarrier

\phantomsection

\section*{Acknowledgment}
\addcontentsline{toc}{section}{Acknowledgment}
This work was supported in part by the National Natural Science Foundation of
China (Grant Nos.~92470113 and 12404569), the Shenzhen Science and Technology
Program (Grant Nos.\ QNXMB20250701091826036 and JCYJ20240813113519025), the
Shenzhen Fundamental Research Program (Grant No.\ JCYJ20241202124023031),
the Guangdong Provincial Quantum Science Strategic Initiative (Grant
Nos.~GDZX2603008 and GDZX2503001), and the General R\&D Projects of 1+1+1
CUHK-CUHK(SZ)-GDST Joint Collaboration Fund (Grant No.~GRDP2025-022).

We used OpenAI's GPT-6.3 Astra to assist in developing the proofs of the main results
and in drafting and revising the manuscript. We take full responsibility for its content.

\Needspace{13\baselineskip}
\phantomsection
\addcontentsline{toc}{section}{References}
\begingroup
\linespread{1.00}
\endgroup

\appendix
\addtocontents{toc}{\protect\setcounter{tocdepth}{1}}
\renewcommand{\thesection}{\Alph{section}}

\section{Improved upper bounds for the qubit depolarizing channel at high noise}\label[appendix]{sec:general}
How much can unrestricted codes improve on hashing beyond $\pH(2)$? For qubits,
write $\D_p=\D_{p,2}$, $h=h_2$ and $h_+(p)=\max\{0,h(p)\}$. We bound the gap
$Q(\D_p)-h_+(p)$. Up to the zero of $h$ at $p=0.1892896\ldots$, the gap equals the
gain $\Gamma(p)=Q(\D_p)-h(p)$. At higher noise levels it equals the capacity itself.
\Cref{fig:bounds} illustrates two ways to bound this gap using estimates at
finitely many noise levels.

Our upper bound $U(p)$ closes at least $61\%$ of the gap between
$h_+(p)$ and the convexified flagged-extension bound $\KFG(p)$ of
\cite{kfg} on $[0,1/4]$ (\cref{thm:bounds,cor:gap}).

To derive $U$, we apply the chain rule to coherent information in
opposite orders. Each channel use then has two reference systems.
Their marginals must come from one joint state. For $0.197\le p\le1/4$,
this constraint gives a strictly smaller upper bound than optimizing
over a single reference (\cref{high:separation}).
\Cref{app:benchmark} proves the uniform comparison, and
\cref{app:num} verifies the numerical inequalities.

\subsection{An explicit upper bound}\label{sec:gain}
Let $Q_{\rm ss}$ denote the quantum capacity with symmetric side channels
\cite{ssw}. We call the noise levels in \cref{tab:nodes}, together with $0$ and
$1/4$, the nodes and denote their set by $\mathcal T$. At each node $t$,
\cref{sec:converse} proves
\begin{align}
 Q(\D_t)&\le Q_{\rm ss}(\D_t)\le u_t,\qquad t\in\mathcal T,\qquad
 u_0=1,\quad u_{1/4}=0.\label{eq:overview-gain}
\end{align}
A single node $t\ge p$ bounds the gain at $p$ because $\Gamma(p)\le\Gamma(t)\le
u_t-h(t)$ by \cref{prop:threshold-interval}. Two nodes $s\le p\le t$ with $s<t$ bound
the capacity directly. Since $Q_{\rm ss}$ is convex in the channel and $\D_p$ is
affine in $p$, the chord through $(s,u_s)$ and $(t,u_t)$ gives an upper bound on
$Q_{\rm ss}(\D_p)$. For $0\le p\le1/4$, let $G(p)$ be the best gain bound and $U_{\rm ch}(p)$
the best chord bound from these nodes,
\begin{align}
 G(p)&:=\min_{\substack{t\in\mathcal T\\t\ge p}}\big[u_t-h(t)\big],
 &
 U_{\rm ch}(p)&:=\min_{\substack{s,t\in\mathcal T,\ s<t\\s\le p\le t}}
 \frac{(t-p)u_s+(p-s)u_t}{t-s}.\label{eq:gain-chord}
\end{align}
Combining these bounds with \cref{cor:depol}, we define
\begin{align}
 U(p)&:=
 \begin{cases}
 h(p), & 0\le p\le\pH(2),\\
 \min\{h(p)+G(p),U_{\rm ch}(p)\}, & \pH(2)<p<1/4,\\
 0, & 1/4\le p\le3/4.
 \end{cases}\label{eq:upper-bound}
\end{align}
The first branch uses the unassisted capacity formula. At positive
noise the assisted bound alone cannot prove this equality, since
$Q_{\rm ss}(\D_p)>h(p)$ for every $0<p\le1/4$ by \cref{high:gap}.

\begin{table}[!htbp]
\centering
\caption{Bounds at the nodes in \eqref{eq:gain-chord}, in qubits per use. The first pair
of columns gives the increment $u_t-h(t)$ to add to the hashing rate. The other two
pairs give $u_t$ directly.}
\label{tab:nodes}
\small
\renewcommand{\arraystretch}{1.12}
\begin{tabular}{@{}rr@{\qquad\qquad}rr@{\qquad\qquad}rr@{}}
\hline
$t$ & $u_t-h(t)$ & $t$ & $u_t$ & $t$ & $u_t$\\
\hline
0.060 & $1.3184\cdot10^{-8}$      & 0.08 & 0.471029390 & 0.189 & 0.067307355623\\
0.072 & $7.72770\cdot10^{-7}$     & 0.10 & 0.372680765 & 0.190 & 0.066169072633\\
0.082 & $8.559862\cdot10^{-6}$    & 0.12 & 0.281945633 & 0.200 & 0.054846546425\\
0.096 & $9.8774936\cdot10^{-5}$   & 0.14 & 0.200442564 & 0.210 & 0.043639925805\\
0.115 & $9.47773200\cdot10^{-4}$  & 0.16 & 0.131684364 & 0.220 & 0.032550498602\\
0.147 & $9.945047569\cdot10^{-3}$ & 0.18 & 0.080915978 & 0.240 & 0.010729081199\\
\hline
\end{tabular}
\end{table}

\begin{boxtheorem}[Upper bound for unrestricted codes]\label{thm:bounds}
For the qubit depolarizing channel, the bound $U$ in \eqref{eq:upper-bound}
satisfies
\begin{align}
 h_+(p)\le Q(\D_p)&\le U(p),\qquad 0\le p\le3/4.\label{eq:qubit-sandwich}
\end{align}
In particular, the following estimates hold in qubits per channel use.
\begin{enumerate}[label=\textup{(\roman*)},leftmargin=2em]
\item For each column of the following array, $U(p)-h(p)<\delta$ throughout $0\le p\le
p_0$.
\begin{align}
 &\begin{array}{c|ccccc}
 p_0 &0.072&0.082&0.096&0.115&0.147\\ \hline
 \delta&10^{-6}&10^{-5}&10^{-4}&10^{-3}&10^{-2}
 \end{array}
\end{align}
\item At each $t$ in \cref{tab:nodes}, $U(t)\le u_t$. In particular,
$U(0.10)\le0.372680765$ and $U(0.20)\le0.054846547$.
\item For $0.189\le p\le1/4$, $U(p)\le1.1034(1/4-p)$.
For $1/4\le p\le3/4$, $Q(\D_p)=0$.
\end{enumerate}
\end{boxtheorem}
\begin{proof}
Fix $s,t\in\mathcal T$ with $s<t$ and $s\le p\le t$. The node estimates
\eqref{eq:overview-gain} imply
\begin{align}
 Q(\D_p)-h(p)&\le Q(\D_t)-h(t)\le u_t-h(t),\label{eq:step-gain}\\
 Q(\D_p)&\le Q_{\rm ss}(\D_p)
 \le\frac{(t-p)u_s+(p-s)u_t}{t-s}.\label{eq:two-references}
\end{align}
Monotonicity of $\Gamma$ gives \eqref{eq:step-gain} by
\cref{prop:threshold-interval}. To obtain \eqref{eq:two-references}, write $\D_p$ as
a mixture of $\D_s$ and $\D_t$ and apply convexity of $Q_{\rm ss}$ from
\cref{high:opposite}. Minimizing the first bound over $t$ and the second over $(s,t)$
gives the middle branch of \eqref{eq:upper-bound}.

For the first branch, \cref{cor:depol} gives $Q(\D_p)=h(p)$ up to and
including $\pH(2)$. For the last branch, $\D_{1/4}$ is antidegradable and
every $\D_p$ with $1/4\le p\le3/4$ is a postprocessing of $\D_{1/4}$.
For the lower bound, a pure input gives coherent information zero and the
maximally mixed input gives $h(p)$ in bits.

For \textup{(i)}, the gap vanishes on $[0,\pH(2)]$. On $(\pH(2),p_0]$,
the node $p_0$ gives $U(p)-h(p)\le u_{p_0}-h(p_0)<\delta$ by
\cref{tab:nodes}. Taking the node $t$ itself in the minimum defining
$G(t)$ proves \textup{(ii)}. For \textup{(iii)}, the
chord through $(0.189,u_{0.189})$ and $(1/4,0)$ has slope
$-0.067307355623/0.061\ge-1.1034$.
\end{proof}

\subsection{Uniform comparison with flagged extensions}\label{sec:comparison}
Kianvash, Fanizza, and Giovannetti \cite[Sec.~5.4]{kfg} minimize the capacity of
a degradable extension over a family of nonorthogonal flag states. Discarding the
flag recovers $\D_p$. Let $\KFG$ be the lower convex envelope of their one-parameter
bound together with $(1/4,0)$. We compare the intervals $[h_+(p),U(p)]$ and
$[h_+(p),\KFG(p)]$. The first has at most $39\%$ of the width of the second
throughout $[0,1/4]$.

\begin{boxcorollary}[Uniform reduction of the gap]\label{cor:gap}
For every $0\le p\le1/4$,
\begin{align}
 0\le Q(\D_p)-h_+(p)&\le U(p)-h_+(p)
 \le0.39\big[\KFG(p)-h_+(p)\big].\label{eq:comparison}
\end{align}
At $p=0.06$, $U(p)-h(p)$ is at most $1.3184\cdot10^{-8}$ qubits per use. The
flagged-extension gap $\KFG(p)-h(p)$ exceeds this upper estimate by a factor of more
than $2\times10^6$.
\end{boxcorollary}
\noindent
\Cref{app:compare} uses the affine lower bounds on $\KFG$ from
\cref{lem:kfg-minorants}. To bound $U(p)-h_+(p)$, we use $G$ through $p=0.12$ and the
chords joining the nodes $0.12$, $0.189$ and $1/4$ thereafter.

\subsection{Numerical comparison with previous bounds}\label{sec:plots}
Zhu, Mao, Fang, and Wang \cite{zmfw} improved the upper bounds at intermediate
noise levels by optimizing extensions of the Choi state. For \cref{tab:rates}, we
extract numerical values from \cite[Fig.~5]{zmfw} as described in \cref{app:sampled}.
At each $p$ with an extracted value, let $B(p)$ be the smaller of that value and
$\KFG(p)$. Elsewhere set $B(p)=\KFG(p)$. The last column estimates the fraction of
the interval $[h_+(p),B(p)]$ that the upper bound $U(p)$ excludes,
\begin{align}
 1-\frac{U(p)-h_+(p)}{B(p)-h_+(p)}
 &=\frac{B(p)-U(p)}{B(p)-h_+(p)}
 \quad\text{when }B(p)>h_+(p).\label{eq:percent}
\end{align}

\begin{figure}[!htbp]
\centering
\hypersetup{citecolor=black}
\begin{tikzpicture}[font=\footnotesize,x=1cm,y=1cm,line join=round,line cap=round]
\tikzset{axis/.style={cmpneutralframe,line width=.48pt},
    grid/.style={cmpneutralframe!22,line width=.32pt},
    comparison/.style={cmppropframe,line width=.95pt,dash pattern=on 4pt off 1.9pt},
    our/.style={cmpthmframe,line width=1.25pt},
    hash/.style={cmpcorframe,line width=1.05pt}}
\draw[our] (.03,5.15)--(.66,5.15) node[right,black]{This work};
\draw[comparison] (3.18,5.15)--(3.81,5.15) node[right,black]{Flagged \cite{kfg}};
\fill[cmpremarkframe] (7.77,5.15) circle[radius=1.45pt] node[right=2pt,black]{Zhu et al.~\cite{zmfw}};
\draw[hash] (12.30,5.15)--(12.93,5.15) node[right,black]{Hashing};
\begin{scope}[shift={(0.85,0)}]
\node[font=\small\bfseries] at (3.13,4.33){(a) Upper bounds on $Q-h$};
\draw[grid] (0,0.0000)--(6.26,0.0000);
\node[left=1pt] at (0,0.0000){$10^{-8}$};
\draw[grid] (0,0.9946)--(6.26,0.9946);
\node[left=1pt] at (0,0.9946){$10^{-6}$};
\draw[grid] (0,1.9892)--(6.26,1.9892);
\node[left=1pt] at (0,1.9892){$10^{-4}$};
\draw[grid] (0,2.9838)--(6.26,2.9838);
\node[left=1pt] at (0,2.9838){$10^{-2}$};
\draw[grid] (0,3.4811)--(6.26,3.4811);
\node[left=1pt] at (0,3.4811){$10^{-1}$};
\draw[axis](0,3.68)--(0,0)--(6.26,0);
\draw[axis](0.0000,0)--(0.0000,-.065) node[below=1pt,black]{$6\%$};
\draw[axis](1.2520,0)--(1.2520,-.065) node[below=1pt,black]{$8\%$};
\draw[axis](2.5040,0)--(2.5040,-.065) node[below=1pt,black]{$10\%$};
\draw[axis](3.7560,0)--(3.7560,-.065) node[below=1pt,black]{$12\%$};
\draw[axis](5.0080,0)--(5.0080,-.065) node[below=1pt,black]{$14\%$};
\draw[axis](6.2600,0)--(6.2600,-.065) node[below=1pt,black]{$16\%$};
\node at (3.13,-.79){Total Pauli error probability $p$};
\draw[comparison] plot coordinates {
  (0.00000,3.20034) (0.09485,3.20976) (0.18970,3.21895) (0.28455,3.22791) (0.37939,3.23665) (0.47424,3.24519)
  (0.56909,3.25354) (0.66394,3.26170) (0.75879,3.26967) (0.85364,3.27748) (0.94848,3.28513) (1.04333,3.29261)
  (1.13818,3.29995) (1.23303,3.30713) (1.32788,3.31418) (1.42273,3.32110) (1.51758,3.32788) (1.61242,3.33454)
  (1.70727,3.34108) (1.80212,3.34750) (1.89697,3.35381) (1.99182,3.36001) (2.08667,3.36610) (2.18152,3.37210)
  (2.27636,3.37799) (2.37121,3.38379) (2.46606,3.38950) (2.56091,3.39512) (2.65576,3.40065) (2.75061,3.40610)
  (2.84545,3.41146) (2.94030,3.41675) (3.03515,3.42196) (3.13000,3.42710) (3.22485,3.43216) (3.31970,3.43715)
  (3.41455,3.44207) (3.50939,3.44693) (3.60424,3.45172) (3.69909,3.45644) (3.79394,3.46111) (3.88879,3.46571)
  (3.98364,3.47026) (4.07848,3.47474) (4.17333,3.47918) (4.26818,3.48355) (4.36303,3.48788) (4.45788,3.49215)
  (4.55273,3.49637) (4.64758,3.50054) (4.74242,3.50466) (4.83727,3.50874) (4.93212,3.51273) (5.02697,3.51659)
  (5.12182,3.52033) (5.21667,3.52397) (5.31152,3.52749) (5.40636,3.53092) (5.50121,3.53424) (5.59606,3.53748)
  (5.69091,3.54062) (5.78576,3.54367) (5.88061,3.54664) (5.97545,3.54953) (6.07030,3.55235) (6.16515,3.55509)
  (6.26000,3.55775)
};
\fill[cmpremarkframe](2.03450,3.34977) circle[radius=1.02pt];
\fill[cmpremarkframe](2.19100,3.36337) circle[radius=1.02pt];
\fill[cmpremarkframe](2.34750,3.37108) circle[radius=1.02pt];
\fill[cmpremarkframe](2.50400,3.39028) circle[radius=1.02pt];
\fill[cmpremarkframe](2.66050,3.38586) circle[radius=1.02pt];
\fill[cmpremarkframe](2.81700,3.38743) circle[radius=1.02pt];
\fill[cmpremarkframe](2.97350,3.39733) circle[radius=1.02pt];
\fill[cmpremarkframe](3.13000,3.40910) circle[radius=1.02pt];
\fill[cmpremarkframe](3.28650,3.41781) circle[radius=1.02pt];
\fill[cmpremarkframe](3.44300,3.42667) circle[radius=1.02pt];
\fill[cmpremarkframe](3.59950,3.42459) circle[radius=1.02pt];
\fill[cmpremarkframe](3.75600,3.44874) circle[radius=1.02pt];
\fill[cmpremarkframe](3.91250,3.44940) circle[radius=1.02pt];
\fill[cmpremarkframe](4.06900,3.45149) circle[radius=1.02pt];
\fill[cmpremarkframe](4.22550,3.46019) circle[radius=1.02pt];
\fill[cmpremarkframe](4.38200,3.45884) circle[radius=1.02pt];
\fill[cmpremarkframe](4.53850,3.46328) circle[radius=1.02pt];
\fill[cmpremarkframe](4.69500,3.47527) circle[radius=1.02pt];
\fill[cmpremarkframe](4.85150,3.47973) circle[radius=1.02pt];
\fill[cmpremarkframe](5.00800,3.47823) circle[radius=1.02pt];
\fill[cmpremarkframe](5.16450,3.49266) circle[radius=1.02pt];
\fill[cmpremarkframe](5.32100,3.49638) circle[radius=1.02pt];
\fill[cmpremarkframe](5.47750,3.50385) circle[radius=1.02pt];
\fill[cmpremarkframe](5.79050,3.51375) circle[radius=1.02pt];
\fill[cmpremarkframe](5.94700,3.51613) circle[radius=1.02pt];
\fill[cmpremarkframe](6.10350,3.52517) circle[radius=1.02pt];
\fill[cmpremarkframe](6.26000,3.52757) circle[radius=1.02pt];
\draw[our] plot coordinates {
  (0.00000,0.05970) (0.00000,0.46948) (0.31300,0.46948) (0.31300,0.81531) (0.62600,0.81531) (0.62600,0.93892)
  (0.75120,0.93892) (0.75120,1.11080) (0.93900,1.11080) (0.93900,1.36587) (1.25200,1.36587) (1.25200,1.45831)
  (1.37720,1.45831) (1.37720,1.58795) (1.56500,1.58795) (1.56500,1.78271) (1.87800,1.78271) (1.87800,1.95458)
  (2.19100,1.95458) (2.19100,1.98653) (2.25360,1.98653) (2.25360,2.10708) (2.50400,2.10708) (2.50400,2.24311)
  (2.81700,2.24311) (2.81700,2.36505) (3.13000,2.36505) (3.13000,2.47490) (3.44300,2.47490) (3.44300,2.57434)
  (3.75600,2.57434) (3.75600,2.66479) (4.06900,2.66479) (4.06900,2.74745) (4.38200,2.74745) (4.38200,2.82332)
  (4.69500,2.82332) (4.69500,2.89326) (5.00800,2.89326) (5.00800,2.95801) (5.32100,2.95801) (5.32100,2.98259)
  (5.44620,2.98259) (5.44620,3.01818) (5.63400,3.01818) (5.63400,3.08195) (5.94700,3.08195) (5.94700,3.12899)
  (6.26000,3.12899)
};
\fill[cmpthmframe] (0.00000,0.05970) circle[radius=1.02pt];
\fill[cmpthmframe] (0.31300,0.46948) circle[radius=1.02pt];
\fill[cmpthmframe] (0.62600,0.81531) circle[radius=1.02pt];
\fill[cmpthmframe] (0.75120,0.93892) circle[radius=1.02pt];
\fill[cmpthmframe] (0.93900,1.11080) circle[radius=1.02pt];
\fill[cmpthmframe] (1.25200,1.36587) circle[radius=1.02pt];
\fill[cmpthmframe] (1.37720,1.45831) circle[radius=1.02pt];
\fill[cmpthmframe] (1.56500,1.58795) circle[radius=1.02pt];
\fill[cmpthmframe] (1.87800,1.78271) circle[radius=1.02pt];
\fill[cmpthmframe] (2.19100,1.95458) circle[radius=1.02pt];
\fill[cmpthmframe] (2.25360,1.98653) circle[radius=1.02pt];
\fill[cmpthmframe] (2.50400,2.10708) circle[radius=1.02pt];
\fill[cmpthmframe] (2.81700,2.24311) circle[radius=1.02pt];
\fill[cmpthmframe] (3.13000,2.36505) circle[radius=1.02pt];
\fill[cmpthmframe] (3.44300,2.47490) circle[radius=1.02pt];
\fill[cmpthmframe] (3.75600,2.57434) circle[radius=1.02pt];
\fill[cmpthmframe] (4.06900,2.66479) circle[radius=1.02pt];
\fill[cmpthmframe] (4.38200,2.74745) circle[radius=1.02pt];
\fill[cmpthmframe] (4.69500,2.82332) circle[radius=1.02pt];
\fill[cmpthmframe] (5.00800,2.89326) circle[radius=1.02pt];
\fill[cmpthmframe] (5.32100,2.95801) circle[radius=1.02pt];
\fill[cmpthmframe] (5.44620,2.98259) circle[radius=1.02pt];
\fill[cmpthmframe] (5.63400,3.01818) circle[radius=1.02pt];
\fill[cmpthmframe] (5.94700,3.08195) circle[radius=1.02pt];
\fill[cmpthmframe] (6.26000,3.12899) circle[radius=1.02pt];
\end{scope}
\begin{scope}[shift={(8.67,0)}]
\node[font=\small\bfseries] at (3.13,4.33){(b) Bounds on $Q$};
\draw[grid] (0,0.0000)--(6.26,0.0000);
\node[left=1pt] at (0,0.0000){$0$};
\draw[grid] (0,1.1152)--(6.26,1.1152);
\node[left=1pt] at (0,1.1152){$0.1$};
\draw[grid] (0,2.2303)--(6.26,2.2303);
\node[left=1pt] at (0,2.2303){$0.2$};
\draw[grid] (0,3.3455)--(6.26,3.3455);
\node[left=1pt] at (0,3.3455){$0.3$};
\draw[axis](0,3.68)--(0,0)--(6.26,0);
\draw[axis](0.0000,0)--(0.0000,-.065) node[below=1pt,black]{$14\%$};
\draw[axis](1.1382,0)--(1.1382,-.065) node[below=1pt,black]{$16\%$};
\draw[axis](2.2764,0)--(2.2764,-.065) node[below=1pt,black]{$18\%$};
\draw[axis](3.4145,0)--(3.4145,-.065) node[below=1pt,black]{$20\%$};
\draw[axis](4.5527,0)--(4.5527,-.065) node[below=1pt,black]{$22\%$};
\draw[axis](6.2600,0)--(6.2600,-.065) node[below=1pt,black]{$25\%$};
\node at (3.13,-.79){Total Pauli error probability $p$};
\draw[comparison] plot coordinates {
  (0.00000,3.47169) (0.09485,3.41909) (0.18970,3.36649) (0.28455,3.31388) (0.37939,3.26128) (0.47424,3.20868)
  (0.56909,3.15608) (0.66394,3.10348) (0.75879,3.05088) (0.85364,2.99828) (0.94848,2.94568) (1.04333,2.89307)
  (1.13818,2.84047) (1.23303,2.78787) (1.32788,2.73527) (1.42273,2.68267) (1.51758,2.63007) (1.61242,2.57747)
  (1.70727,2.52486) (1.80212,2.47226) (1.89697,2.41966) (1.99182,2.36706) (2.08667,2.31446) (2.18152,2.26186)
  (2.27636,2.20926) (2.37121,2.15665) (2.46606,2.10405) (2.56091,2.05145) (2.65576,1.99885) (2.75061,1.94625)
  (2.84545,1.89365) (2.94030,1.84105) (3.03515,1.78845) (3.13000,1.73584) (3.22485,1.68324) (3.31970,1.63064)
  (3.41455,1.57804) (3.50939,1.52544) (3.60424,1.47284) (3.69909,1.42024) (3.79394,1.36763) (3.88879,1.31503)
  (3.98364,1.26243) (4.07848,1.20983) (4.17333,1.15723) (4.26818,1.10463) (4.36303,1.05203) (4.45788,0.99943)
  (4.55273,0.94682) (4.64758,0.89422) (4.74242,0.84162) (4.83727,0.78902) (4.93212,0.73642) (5.02697,0.68382)
  (5.12182,0.63122) (5.21667,0.57861) (5.31152,0.52601) (5.40636,0.47341) (5.50121,0.42081) (5.59606,0.36821)
  (5.69091,0.31561) (5.78576,0.26301) (5.88061,0.21041) (5.97545,0.15780) (6.07030,0.10520) (6.16515,0.05260)
  (6.26000,0.00000)
};
\fill[cmpremarkframe](0.00000,3.26243) circle[radius=1.02pt];
\fill[cmpremarkframe](0.14227,3.22168) circle[radius=1.02pt];
\fill[cmpremarkframe](0.28455,3.12617) circle[radius=1.02pt];
\fill[cmpremarkframe](0.42682,3.05314) circle[radius=1.02pt];
\fill[cmpremarkframe](0.71136,2.88338) circle[radius=1.02pt];
\fill[cmpremarkframe](0.85364,2.78494) circle[radius=1.02pt];
\fill[cmpremarkframe](0.99591,2.72900) circle[radius=1.02pt];
\fill[cmpremarkframe](1.13818,2.63301) circle[radius=1.02pt];
\fill[cmpremarkframe](1.28045,2.57925) circle[radius=1.02pt];
\fill[cmpremarkframe](1.42273,2.43736) circle[radius=1.02pt];
\fill[cmpremarkframe](1.56500,2.38936) circle[radius=1.02pt];
\fill[cmpremarkframe](1.70727,2.29723) circle[radius=1.02pt];
\fill[cmpremarkframe](1.84955,2.24743) circle[radius=1.02pt];
\fill[cmpremarkframe](1.99182,2.24630) circle[radius=1.02pt];
\fill[cmpremarkframe](2.13409,2.07265) circle[radius=1.02pt];
\fill[cmpremarkframe](2.27636,2.09759) circle[radius=1.02pt];
\fill[cmpremarkframe](2.41864,1.94941) circle[radius=1.02pt];
\fill[cmpremarkframe](2.70318,1.89985) circle[radius=1.02pt];
\draw[our] plot coordinates {
  (0.00000,2.23524) (0.28455,2.02813) (0.39836,1.94788) (0.56909,1.83043) (0.85364,1.64900) (1.13818,1.46848)
  (1.42273,1.30012) (1.70727,1.14772) (1.99182,1.01514) (2.27636,0.90234) (2.49499,0.82934) (2.56091,0.80964)
  (2.67473,0.77841) (2.73164,0.76408) (2.78855,0.75058) (2.84545,0.73789) (2.90236,0.72520) (2.95927,0.71253)
  (3.01618,0.69987) (3.07309,0.68723) (3.13000,0.67459) (3.18691,0.66197) (3.24382,0.64937) (3.30073,0.63677)
  (3.35764,0.62419) (3.41455,0.61162) (3.47145,0.59907) (3.52836,0.58652) (3.58527,0.57399) (3.64218,0.56148)
  (3.69909,0.54897) (3.75600,0.53648) (3.81291,0.52401) (3.86982,0.51154) (3.92673,0.49909) (3.98364,0.48665)
  (4.04055,0.47423) (4.09745,0.46181) (4.15436,0.44941) (4.21127,0.43703) (4.26818,0.42466) (4.32509,0.41230)
  (4.38200,0.39995) (4.43891,0.38761) (4.49582,0.37529) (4.55273,0.36299) (4.60964,0.35069) (4.66655,0.33841)
  (4.72345,0.32615) (4.78036,0.31389) (4.83727,0.30165) (4.89418,0.28942) (4.95109,0.27721) (5.00800,0.26501)
  (5.06491,0.25282) (5.12182,0.24065) (5.17873,0.22849) (5.23564,0.21634) (5.29255,0.20420) (5.34945,0.19208)
  (5.40636,0.17998) (5.46327,0.16788) (5.52018,0.15580) (5.57709,0.14374) (5.63400,0.13168) (5.69091,0.11965)
  (5.74782,0.10762) (5.80473,0.09561) (5.86164,0.08361) (5.91855,0.07162) (5.97545,0.05965) (6.03236,0.04770)
  (6.08927,0.03575) (6.14618,0.02382) (6.20309,0.01191) (6.23155,0.00595) (6.24862,0.00238) (6.25431,0.00119)
  (6.26000,0.00000)
};
\draw[hash] plot coordinates {
  (0.00000,2.16190) (0.09485,2.08396) (0.18970,2.00638) (0.28455,1.92916) (0.37939,1.85231) (0.47424,1.77581)
  (0.56909,1.69966) (0.66394,1.62387) (0.75879,1.54842) (0.85364,1.47332) (0.94848,1.39856) (1.04333,1.32413)
  (1.13818,1.25005) (1.23303,1.17629) (1.32788,1.10286) (1.42273,1.02977) (1.51758,0.95699) (1.61242,0.88454)
  (1.70727,0.81241) (1.80212,0.74059) (1.89697,0.66909) (1.99182,0.59790) (2.08667,0.52702) (2.18152,0.45644)
  (2.27636,0.38617) (2.37121,0.31621) (2.46606,0.24654) (2.56091,0.17718) (2.65576,0.10811) (2.75061,0.03933)
  (2.80503,0.00000)
};
\fill[cmpthmframe](3.41455,0.61162) circle[radius=1.7pt];
\draw[cmpthmframe,thin](3.41455,0.61162)--++(.37,1.37)--++(.5,0) node[right,black]{$0.05485$};
\end{scope}
\end{tikzpicture}
\caption{Upper bounds for the qubit depolarizing channel. The purple curves illustrate
\eqref{eq:gain-chord} on the finer grid of \cref{app:sampled}. Only the nodes
in \cref{tab:nodes} and the endpoints of $[0,1/4]$ enter the certified bound
$U$. Panel (a) shows the
bound on $Q(\D_p)-h(p)$ on a logarithmic scale. The right endpoint determines the
height of each step. Panel (b) shows the capacity bound obtained by joining upper
bounds on $Q_{\rm ss}$ with chords. The dashed curve uses the flagged-extension bound
convexified with $(1/4,0)$. The dots are values extracted from \cite[Fig.~5]{zmfw}.}
\label{fig:bounds}
\end{figure}
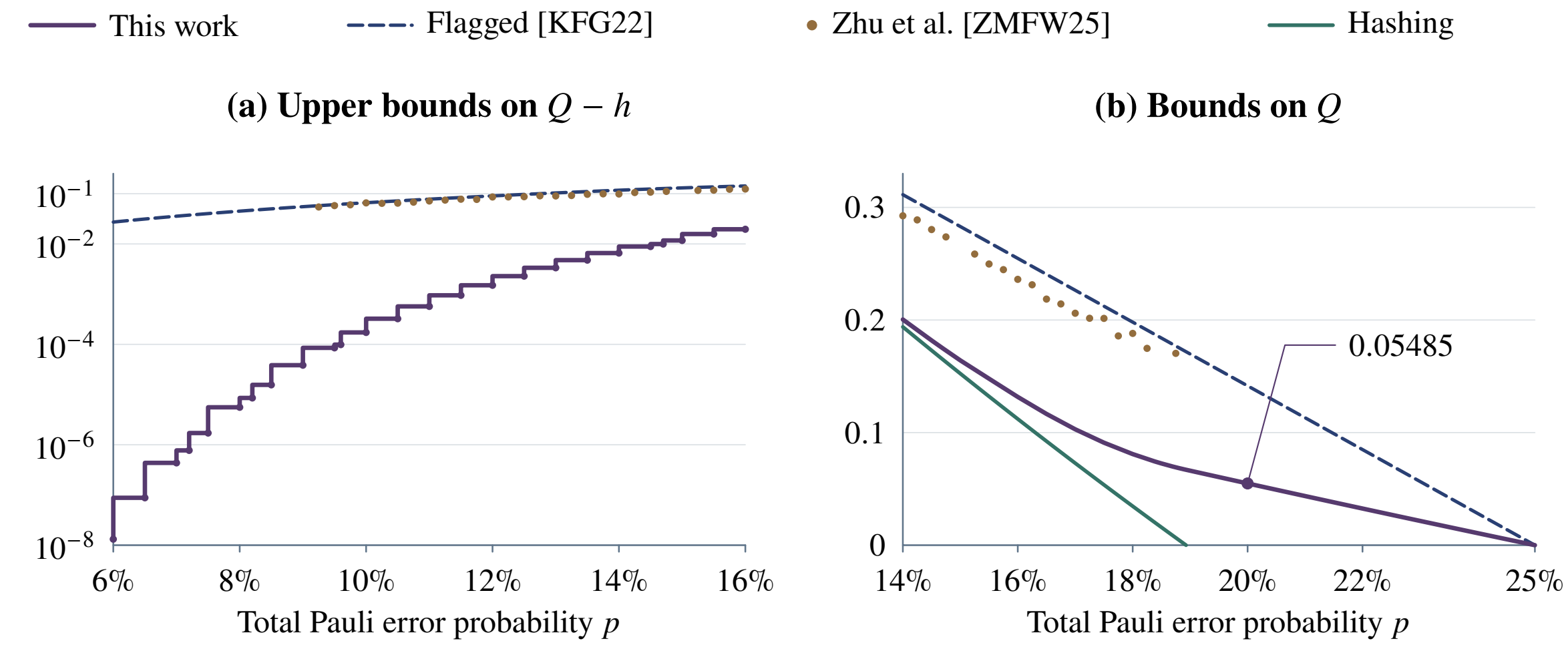

\begin{table}[!htbp]
\centering
\caption{Bounds on the qubit capacity in qubits per use. We round the upper estimates in
the $U(p)$ column upward. The last column estimates the percentage of the gap above
$h_+(p)$ closed relative to the smaller available benchmark, as in
\eqref{eq:percent}. A dash indicates that no optimized-extension value was
available.}
\label{tab:rates}
\small
\setlength{\tabcolsep}{6pt}
\renewcommand{\arraystretch}{1.16}
\begin{tabular}{@{}rrrrrr@{}}
\hline
$p$&$h_+(p)$&Flagged \cite{kfg}&Optimized \cite{zmfw}&$U(p)$&Gap closed\\
\hline
0.06&0.577457331&0.604714&---&0.577457344&$>99.9999\%$\\
0.08&0.471023810&0.516009&---&0.471029390&99.99\%\\
0.10&0.372508156&0.438636&0.4382&0.372680765&99.7\%\\
0.12&0.280443635&0.370829&0.3665&0.281945633&98.3\%\\
0.14&0.193866438&0.311320&0.2926&0.200442564&93.3\%\\
0.16&0.112096445&0.254716&0.2361&0.131684364&84.2\%\\
0.18&0.034629704&0.198113&0.1881&0.080915978&69.8\%\\
0.20&0.000000000&0.141509&---&0.054846547&61.2\%\\
0.22&0.000000000&0.084905&---&0.032550499&61.7\%\\
0.24&0.000000000&0.028302&---&0.010729082&62.1\%\\
\hline
\end{tabular}
\end{table}

\Needspace{9\baselineskip}
\noindent
At $p=0.10$, combining hashing with the optimized-extension estimate from
\cite{zmfw} gives the approximate interval $[0.372508,0.438186]$. Its width is almost
$0.066$ qubits per use. By \eqref{eq:upper-bound},
\begin{align}
 0.372508156\le Q(\D_{0.10})&\le U(0.10)\le0.372680765.\label{eq:tenth}
\end{align}
The width decreases from approximately $0.06568$ to less than $0.000173$ qubits
per use, about $1/380$ of the previous width.

On the finer grid of \cref{app:sampled}, we compare directly with all 37 values
extracted from \cite[Fig.~5]{zmfw}. The smallest observed reduction is about $61.8\%$
at $p=0.1875$. This percentage depends on sampling and rounding. The uniform
reduction of at least $61\%$ in \cref{cor:gap} compares with $\KFG$ alone and uses
only certified bounds.

At $p=0.20$, the baseline $h_+(p)$ is zero, although Ahmed et al.~\cite{ahmed}
report positive rates up to $p=0.2029161$. The estimate $U(0.20)\le0.054847$ excludes
more than $61\%$ of the interval from zero to $\KFG(0.20)\simeq0.141509$.

\section{Proof of the qubit upper bounds}\label[appendix]{sec:converse}
We prove the node estimates \eqref{eq:overview-gain} used in \cref{thm:bounds}.
Expanding coherent information in opposite orders gives two reference systems for
each channel input. Optimizing over each reference separately suffices for the nodes
$t\le0.16$. At $t=0.18$ and $0.189$, we use the fact that the two marginals come from
one joint state. Interpolation then gives the remaining nodes above $0.189$.
\Cref{high:gap} shows that imposing this compatibility condition can strictly improve
even the optimal one-reference bound.

\subsection{Two expansions of coherent information}\label{sec:chain}\label{high:start}
Let $\N$ have input $A$, receiver output $B$ and complementary output $E$. For a
state $\rho_{AF}$, evaluate the conditional entropies on the state of $BEF$ obtained
by applying a Stinespring isometry for $\N$ to $A$. Define the following difference
in bits and its one-reference supremum,
\begin{align}
 q_{\N}(A:F)_\rho&:=S(B|F)-S(E|F),
 & L(\N)&:=\sup_{\rho_{AF}} q_{\N}(A:F)_\rho .
\end{align}
In $L(\N)$ we optimize over all finite-dimensional systems $F$ and all states on
$AF$.

For an input $\rho$ on $A^n$, replace $B_i$ by $E_i$ one site at a time in
$S(B^n)-S(E^n)$. The untouched systems at step $i$ are $E_{<i}B_{>i}$ in increasing
order and $B_{<i}E_{>i}$ in decreasing order. Here the subscripts $<i$ and $>i$
denote all sites before and after $i$, respectively. Telescoping in the two orders
gives
\begin{align}
 I_c(\rho,\N^{\otimes n})
 &=\sum_{i=1}^n q_{\N}(A_i:F_i)
 =\sum_{i=1}^n q_{\N}(A_i:G_i),\qquad
 F_i=E_{<i}B_{>i},\quad G_i=B_{<i}E_{>i}.\label{eq:forward}
\end{align}
Bounding each summand by $L(\N)$ gives $Q(\N)\le L(\N)$. We can retain more
information by averaging the two sums before optimizing. Indeed, dilating every use
except $i$ produces a state on $A_iF_iG_i$. The two terms at site $i$ therefore
depend on the $A_iF_i$ and $A_iG_i$ marginals of the same state.

Optimizing their average subject to this condition gives the capacity assisted
by symmetric side channels \cite{ssw}. Each such channel embeds its input into the
symmetric subspace of two isomorphic outputs, one for the receiver and one for the
environment.

\begin{boxlemma}[Two-reference characterization]\label{high:opposite}
Let $\N$ be a quantum channel. Taking the supremum over all finite-dimensional
$F,G$ and all joint states on $AFG$, we have
\begin{align}
 Q(\N)\le Q_{\rm ss}(\N)
 &=\sup_{\rho_{AFG}}\frac{q_{\N}(A:F)_\rho+q_{\N}(A:G)_\rho}{2}
 \le L(\N).\label{high:orders}
\end{align}
Moreover, $Q_{\rm ss}$ is convex in the channel and nonincreasing
under postprocessing of the receiver output.
\end{boxlemma}
\begin{proof}
By the regularized formula for assisted capacity \cite[Lemma~4]{ssw},
it suffices to bound the coherent information per use of $\N^{\otimes n}$
assisted by a symmetric side channel of arbitrary finite dimension. Denote its
receiver and environment outputs by $R$ and $T$, respectively. Swap symmetry
gives $S(E^nT)=S(E^nR)$ and $S(B^nR)=S(B^nT)$.
Hence we can expand the assisted coherent information $S(B^nR)-S(E^nT)$ with $R$ on
both sides of the difference or with $T$ on both sides. Applying
\eqref{eq:forward} gives the first sum with references $F_iR$ and the second with
references $G_iT$. At each site the two references are disjoint. Their joint state
with $A_i$ is admissible in \eqref{high:orders}, so averaging the sums and dividing
by $n$ bounds $Q_{\rm ss}(\N)$ by the displayed supremum.

Conversely, given $\rho_{AFG}$, embed $F$ and $G$ as orthogonal
summands of $F\oplus G$. The isometry
\begin{align}
 |f\rangle|g\rangle&\longmapsto
 \frac{|f\rangle|g\rangle+|g\rangle|f\rangle}{\sqrt2}
 \quad\text{in }\operatorname{Sym}^2(F\oplus G)
\end{align}
maps $F\otimes G$ into the input space of a symmetric side channel.
Orthogonality removes the cross terms when we trace out either output. The state on
$A$ and the other output is then $(\rho_{AF}\oplus\rho_{AG})/2$. In the coherent
information, the entropy of the direct-sum label cancels. The two branches contribute
$q_{\N}(A:F)$ and $q_{\N}(A:G)$ with equal weights. Applying the coding theorem
to the product of $\N$ and this side channel bounds each average in
\eqref{high:orders} by $Q_{\rm ss}(\N)$. Ignoring the side channel gives
the first inequality, and bounding each term by $L(\N)$ gives the last.

The receiver can implement any postprocessing locally, so postprocessing cannot
increase $Q_{\rm ss}$. For a mixture of channels, copy the branch label to both
outputs in a dilation. For each $\rho_{AFG}$, the objective in \eqref{high:orders}
for this flagged channel is the weighted average of the branch objectives. Its
supremum is at most the weighted average of their suprema. Discarding the receiver
flag recovers the mixture and proves convexity.
\end{proof}

At the first node, $p=0$, the inequality $S(A|F)\le1$ gives $Q_{\rm
ss}(\D_0)\le1$. At the other endpoint, let $\Pi_{\rm sym}$ project onto the symmetric
subspace of two qubits. Both marginals of the channel $\rho\mapsto(2/3)\Pi_{\rm
sym}(\rho\otimes I)\Pi_{\rm sym}$ equal $\D_{1/4}$. Hence $\D_{1/4}$ is
antidegradable, since a dilation of the joint channel includes a second
copy of the receiver marginal in the environment. Tensoring with a symmetric
side channel preserves antidegradability. Data processing gives
$Q_{\rm ss}(\D_{1/4})=0$. Further depolarization gives zero capacity
throughout $1/4\le p\le3/4$.

\subsection{A common spectral measure}\label{low:common}
Fix $0<p\le1/4$ and $\rho=\rho_{AF}$, restricting $F$ to $\supp\rho_F$. We first
bound the term $q_p(F)=q_{\D_p}(A:F)_\rho$ in \eqref{high:orders}. As in
\eqref{eq:two}, we compare the outputs for $\rho$ with those for
$r=\pi\otimes\rho_F$, which retains the same reference marginal. Recall that $b=p/3$,
$\nu=4b$ and $\eta=1-\nu$. We use the Hermitian Pauli matrices
$(\sigma_i)=(I,X,Y,Z)$ in \eqref{eq:depol}. Since $XZ=-\mathrm{i}Y$, this
only permutes and rephases the environment basis. The outputs on $BF$ and $EF$
are $\eta\rho+\nu r$ and
$\omega(\rho)=(\cE_p\otimes\id)(\rho)$, respectively.

Write $d_A=D(\rho\Vert r)$ for the input relative entropy. The corresponding
output relative entropies are $d_B=D(\eta\rho+\nu r\Vert r)$ and
$d_E=D(\omega(\rho)\Vert\Sigma_p\otimes\rho_F)$. Then
\begin{align}
 q_p(F)&=h(p)+\frac{d_E-d_B}{\ln2}.\label{eq:ref-gain}
\end{align}
Indeed, both outputs preserve $\rho_F$, and the diagonal blocks of
$\omega(\rho)$ in the Pauli basis are $q_i\rho_F$.

Let $(x_i,e_i)$ and $(y_j,w_j)$ be eigenpairs of $\rho$ and $r$ in orthonormal
eigenbases. Since $r$ has full rank on the restricted space, $y_j>0$. We use the
probability measure $\mu_F$ on the ratios $z=x_i/y_j$, where $\delta_z$ denotes unit
mass at $z$. Its definition and first two moments are
\begin{align}
 \mu_F&:=\sum_{i,j}y_j|\langle e_i,w_j\rangle|^2\,\delta_{x_i/y_j},
 &\int z\,d\mu_F(z)&=1,
 &\int z^2\,d\mu_F(z)&=\Tr(\rho r^{-1}\rho)\le4.\label{eq:spectral-law}
\end{align}
Summing over $i$ gives total mass $\sum_j y_j=1$, and summing over $j$ in the
first moment gives $\sum_i x_i=1$. Averaging the four Pauli conjugates of $\rho$
gives $r$, so $\rho\le4r$ and $\rho r^{-1}\rho\le4\rho$. This proves the second
moment bound and hence $\int(z-1)^2\,d\mu_F\le3$.

We express an upper bound on $d_E$ and a lower bound on $d_B$ as integrals
against $\mu_F$. This allows us to subtract the bounds before optimizing over
$\rho_{AF}$. A measurable function $\tau\colon[0,1]\to[0,1]$ specifies the tangent
points in both estimates. We choose $\tau$ separately at each noise level in
\cref{app:num}.

For $0\le v,t\le1$, put $w=1-v$ and $c=\eta/b$. The environment estimate uses
the scalar functions $U_t,J_t$, and the receiver estimate uses $A(v),B(v)$. Set
\begin{align}
 U_t(w)&=\int_0^c\frac{du}{(1+uw)(1+uwt)^2},
 &J_t(w)&=t^2\int_0^c\frac{uw\,du}{(1+uw)(1+uwt)^2},\notag\\
 A(v)&=\frac{3\eta v^2\tau(w)}{\nu+\eta v},
 &B(v)&=\ln(1+A(v))-\frac{A(v)}{1+A(v)}.\label{eq:kernel-integrals}
\end{align}
For a fixed noise level and profile $\tau$, combine the two estimates through
the kernel $\widehat F$ defined by
\begin{align}
 \widehat G(v)&=\nu-\eta+bU_{\tau(w)}(w)
                  +\frac{\eta\nu}{\nu+\eta v+3\eta v^2\tau(w)},\notag\\
 C&=\int_0^1\left[bJ_{\tau(w)}(w)+\frac{\nu B(v)}{3v^2}\right]dv,\qquad
 \widehat F(z)=C+\int_0^1\frac{v\widehat G(v)}{z(1-v)+v}\,dv.\label{low:pairF}
\end{align}
Here $B(v)/v^2$ tends to zero as $v\to0^+$, and $\widehat F(\infty)$ denotes the
limit $C$ as $z\to\infty$.

\begin{boxlemma}[Paired determinant estimates]\label{low:pair}
For every $\rho_{AF}$ and every profile $\tau$ as above,
\begin{align}
 d_E-d_B&\le3C+\int f(z)\,d\mu_F(z),
 & f(z)&:=(z-1)^2\big[\widehat F(z)-C\big].\label{eq:paired-gain}
\end{align}
\end{boxlemma}
\begin{proof}
In sums over $i,j$, abbreviate $x=x_i$, $y=y_j$, $m=m_{ij}=|\langle
e_i,w_j\rangle|^2$ and $z=x/y$. We use a determinant formula for the entropy
difference of two positive semidefinite matrices $X,Y$ of the same size and trace,
and a spectral formula for $d_A$,
\begin{align}
 (\ln 2)[S(X)-S(Y)]
 &=\int_0^\infty\ln\frac{\det(X+tI)}{\det(Y+tI)}\,dt,\qquad
 \phi(z):=\int_0^1\frac{v\,dv}{z(1-v)+v},\notag\\
 d_A&=\sum_{ij}m(x\ln(x/y)-x+y)
 =\int(z-1)^2\phi(z)\,d\mu_F(z).\label{low:DA-weight}
\end{align}
Here $S(X)=-\Tr X\log_2 X$ also applies to unnormalized $X$. For the first identity,
integrate the logarithms of the shifted eigenvalues up to a common cutoff. The terms
that diverge cancel by equality of the sizes and traces. The second identity follows
from $(z-1)^2\phi(z)=z\ln z-z+1$.

\emph{Receiver.} In the resolvent integrals, $t>0$ denotes the integration variable. Set
$P=\sqrt\rho(r+tI)^{-1}\sqrt\rho$, $P_\rho=\rho(\rho+tI)^{-1}$ and $k=\eta/\nu$. We
use the tangent at $I+kP_*$, where $P_*=P_\rho+3P_\rho^2\tau(I-P_\rho)$. This gives
\begin{align}
 -d_B+\eta d_A
 &=\nu\int_0^\infty\Tr[\ln(I+kP)-\ln(I+kP_\rho)]\,dt\notag\\
 &\le\nu\int_0^\infty
 \Tr[\eta(\nu I+\eta P_*)^{-1}(P-P_\rho)+B(P_\rho)]\,dt\notag\\
 &=\nu\int_0^1\frac{B(v)}{v^2}\,dv+
 \int(z-1)^2\int_0^1
 \frac{\eta\nu}{\nu+\eta v+3\eta v^2\tau(w)}
 \frac{v\,dv}{z(1-v)+v}\,d\mu_F(z).
\end{align}
For the first equality, $\det(I+XY)=\det(I+YX)$ gives the determinant ratio
$\det(\eta\rho+\nu r+\nu tI)\det(\rho+tI)/[\det(\rho+\nu tI)\det(r+tI)]$. Apply
the entropy identity with shifts $\nu t$ and $t$. Concavity of $\Tr\ln$ gives the
inequality. Evaluating the tangent at $I+kP_\rho$ in the common eigenbasis of
$P_\rho$ and $P_*$ gives the correction $B(P_\rho)$. For the last equality,
substitute $v=x/(x+t)$ for $x>0$ and use
\begin{align}
 \frac{x(x-y)}{(x+t)(y+t)}|dt|
 &=\left[x-y+\frac{(x-y)^2}{y}\frac{v}{z(1-v)+v}\right]dv .
\end{align}
For $x=0$ the resolvent term vanishes. The bracket on the right also vanishes
for $v>0$, so we may include these eigenvalues after the substitution.
The linear terms cancel because
$\sum_{ij}m(x-y)=0$. The contribution from $B$ reduces to the stated integral because
$\sum_i x_i=1$.

\emph{Environment.} Set $s=\rho_F/2$ and let $M(X)=\Tr_A(X)/2$ be the normalized partial trace.
Identify the four environment labels with the Bell basis
$(\sigma_i\otimes I)|\Phi\rangle$, where $|\Phi\rangle$ is the normalized
maximally entangled vector. Then $\Sigma_p=bI+\eta|\Phi\rangle\langle\Phi|$.
For each $t>0$, use the matrix notation
$S=s(s+tI)^{-1}$, $W=M(P_\rho)$, $T=I-S^{-1/2}WS^{-1/2}$ and $\kappa=cS(I+cS)^{-1}$.
The output, its shifted determinant and the resulting relative entropy satisfy
\begin{align}
 \omega(\rho)&=2\sqrt{\Sigma_p}\,(\rho\otimes I_2)\sqrt{\Sigma_p},\notag\\
 \det(\omega(\rho)+2btI)&=(2b)^{4\dim F}\det(\rho+tI)^2\det(I_F+cW),\notag\\
 d_E&=\nu d_A+2b\int_0^\infty
     \Tr[-\ln(I-\sqrt\kappa T\sqrt\kappa)]\,dt .
\end{align}
We suppress the identity on $F$ in $\Sigma_p$ and permute tensor factors
to place the two Bell qubits together. The $(i,j)$ block of
$2(\rho\otimes I_2)$ in the Bell basis is
$\Tr_A(\sigma_i\rho\sigma_j)$. For the determinant, interchange factors to place
$\Sigma_p$ between two copies of $\sqrt\rho\otimes I_2$. Factor out the contribution
of $bI$. Compressing the remaining factor to $|\Phi\rangle$ implements $M$ and
produces $W$. For the comparison output $\omega(r)=\Sigma_p\otimes\rho_F$, the same
calculation replaces $W$ by $S$. Conjugating $I+cW$ by $(I+cS)^{-1/2}$
gives $I-\sqrt\kappa T\sqrt\kappa$. The entropy identity with shift $2bt$
then gives the last line, since the squared determinant contributes
$4b\,d_A=\nu d_A$.

Operator concavity of $x\mapsto x/(x+t)$ gives $W\le S$ by Jensen's inequality.
For the reverse estimate, we use
\begin{align}
 W&\ge s(M(\rho^2)+ts)^{-1}s
 =(S^{-1}+s^{-1}M((\rho-r)^2)s^{-1})^{-1},\notag\\
 0&\le T(I-T)^{-1}\le X:=S^{1/2}s^{-1}M((\rho-r)^2)s^{-1}S^{1/2}.
\end{align}
Apply $M$ entrywise to the Gram matrix of $\sqrt{P_\rho}$ and
$\sqrt{\rho(\rho+tI)}$. Taking the Schur complement gives the lower bound on $W$.
Expanding $M((\rho-r)^2)$ and using $M(\rho)=s$ gives the equality. Conjugating the
bounds on $W$ by $S^{-1/2}$ gives $0\le T<I$, and inversion gives the bound on
$T(I-T)^{-1}$.

To use this bound, we majorize the logarithm by a linear combination of $u$ and
$u/(1-u)$ for each eigenvalue $u$ of $T$. In the scalar calculation that follows, $t$
denotes the tangent parameter of \eqref{eq:kernel-integrals}. For $0<t,w<1$, define
$P_t(w)$ and $L_t(w)$ by the first line. Then the kernels satisfy the second line,
\begin{align}
 P_{t}(w)&=\frac{\ln(1+cw)-\ln(1+ct w)}{(1-t)w},&
 L_{t}(w)&=\frac{c}{1+ct w},\notag\\
 U_{t}(w)&=\frac{P_{t}(w)-t L_{t}(w)}{1-t},&
 J_{t}(w)&=\frac{t^2(L_{t}(w)-P_{t}(w))}{1-t}.\label{low:UJ}
\end{align}
To verify \eqref{low:UJ}, differentiate both expressions in the second line with
respect to $c$ and match the values at $c=0$. The integral formulas in
\eqref{eq:kernel-integrals} extend the kernels to the closed square and give $0\le
U_t\le c$, $J_t\ge0$ and $\partial_t J_t=-t\,\partial_t U_t\ge0$. For an eigenvalue
$w$ of $S$ and $0\le u<1$, set $\alpha=1-u$. Then
\begin{align}
 -\ln\left(1-\frac{cw}{1+cw}u\right)
 &=wuP_\alpha(w)
 \le w\left[uU_{\tau(w)}(w)+\frac{u}{1-u}J_{\tau(w)}(w)\right].
\end{align}
Indeed, the derivative of $\alpha U_t+J_t$ is $(\alpha-t)\partial_t U_t$. Thus
the minimum occurs at $t=\alpha$ and equals $\alpha P_\alpha$, with endpoint values
understood by continuity. Expanding the logarithm in powers now gives
\begin{align}
 \Tr[-\ln(I-\sqrt\kappa T\sqrt\kappa)]
 &\le\sum_{m\ge1}\frac{\Tr(\kappa^mT^m)}m
 \le\Tr[(S-W)U_{\tau(S)}(S)+XSJ_{\tau(S)}(S)] .
\end{align}
The first inequality follows from Araki--Lieb--Thirring for each power $m$. To
see this, put $C_m=\|\kappa^{m/2}T^m\kappa^{m/2}\|_\infty$. Applying the operator monotone
$m$th root to $T^m\le C_m\kappa^{-m}$ gives $\sqrt\kappa T\sqrt\kappa\le C_m^{1/m}I$.
Applying this eigenvalue bound to exterior powers yields log-majorization and hence
the trace inequality. Singular cases follow by continuity.

For the second inequality, sum the scalar estimate over eigenvalues of $S$ and
$T$, weighting each pair by the squared overlap of the corresponding eigenvectors.
Use $S^{1/2}TS^{1/2}=S-W$ for the term linear in $T$ and $T(I-T)^{-1}\le X$ for the
other term.

Returning to the integration variable $t$ in the resolvents, write
\begin{align}
 \frac y{y+t}-\frac x{x+t}
 &=\frac{(y-x)t}{(y+t)^2}+\frac{(x-y)^2t}{(x+t)(y+t)^2}.
\end{align}
In the term containing $S-W$, the linear contribution cancels on each eigenspace
of $r$ because $M(\rho)=s$. For the term containing $X$, cyclicity of the trace gives
$\Tr[XSJ_{\tau(S)}(S)]=\Tr[M((\rho-r)^2)(s+tI)^{-2}J_{\tau(S)}(S)]$. The normalized
partial trace contributes a factor $1/2$. Substituting $v=t/(y+t)$ and $w=1-v$ in
both terms gives
\begin{align}
 d_E&\le \nu d_A+b\int(z-1)^2
 \int_0^1\left[\frac{vU_{\tau(w)}(w)}{v+z(1-v)}+J_{\tau(w)}(w)\right]dv\,d\mu_F(z).
\end{align}
The $J$ term is independent of $z$ inside the inner integral, so its weight is
at most $\int(z-1)^2\,d\mu_F\le3$. Add the receiver estimate and use
\eqref{low:DA-weight} for the remaining multiple of $d_A$. The result is
\eqref{eq:paired-gain}.
\end{proof}

\subsection{Scalar bounds with one and two references}\label{sec:scalar-bounds}
\paragraph{One reference.}\label{low:scalar}
The moment bound $\int(z-1)^2\,d\mu_F\le3$ already gives
$d_E-d_B\le3\sup_{z\ge0}\widehat F(z)$ by \cref{low:pair}, since this supremum is at
least $\widehat F(\infty)=C$. To sharpen the estimate, we use the order relation
$\rho\le4r$ a second time.

For noncommuting $\rho$ and $r$, a ratio $x_i/y_j$ with positive weight may
exceed $4$ even when $\rho\le4r$. We therefore use the order relation to derive an
integral inequality for $\mu_F$. This inequality lets us modify the kernel before
taking its supremum. For $0<\alpha<1$ and $k\ge0$, recall that $w=1-v$ and set
\begin{align}
 R_\alpha(v)&=
 2w\left(\frac{1}{1-\alpha}-\frac{4w}{4w+\alpha v}\right)
 +\frac{4\alpha vw}{(4w+\alpha v)^2}
 +\frac{\alpha}{(1-\alpha)^2}\left(1-\frac{1}{(\alpha w+v)^2}\right),\notag\\
 G_{\alpha,k}(v)&=\widehat G(v)-kR_\alpha(v),\qquad
 \widehat F_{\alpha,k}(z)=C+\int_0^1\frac{vG_{\alpha,k}(v)}{z(1-v)+v}\,dv.
 \label{low:kernel}
\end{align}

\begin{boxproposition}[Resolvent bound]\label{low:bound}
Fix $0<p\le1/4$ and a measurable profile $\tau\colon[0,1]\to[0,1]$. For every
$0<\alpha<1$ and $k\ge0$,
\begin{align}
 Q(\D_p)\le Q_{\rm ss}(\D_p)\le L(\D_p)
 &\le h(p)+\frac{3}{\ln2}\sup_{z\ge0}\widehat F_{\alpha,k}(z).
 \label{low:est}
\end{align}
\end{boxproposition}
\begin{proof}
For $t>0$, let $D_t=t[(r+tI)^{-1}-(\rho+tI)^{-1}]$ and $f_t(x)=x/(x+\alpha t)$.
We claim that the following correction has nonpositive integral,
\begin{align}
 0&\ge\int_0^\infty\Tr[(f_t(\rho)-f_t(4r))D_t^2]\,dt
 =\int(z-1)^2 L_\alpha(z)\,d\mu_F(z),\notag\\
 L_\alpha(z)&=\int_0^\infty\frac{t^2}{(z+t)^2(1+t)^2}
 \left(\frac{z}{z+\alpha t}-\frac4{4+\alpha t}\right)dt
 =\int_0^1\frac{vR_\alpha(v)}{z(1-v)+v}\,dv .
\end{align}
Since $f_t$ is operator monotone, $\rho\le4r$ implies $f_t(\rho)\le f_t(4r)$,
proving the inequality. For the first equality, evaluate the two traces in the respective
eigenbases of $\rho$ and $r$. With the notation of \cref{low:pair},
$|\langle e_i,D_t w_j\rangle|^2=m_{ij}t^2(x-y)^2/[(x+t)^2(y+t)^2]$.
Rescale $t\mapsto yt$ in each summand. For the last equality, decompose the integrand using
\begin{align}
 \frac{z}{(z+t)^2(z+\alpha t)}
 &=\frac{1}{(1-\alpha)(z+t)^2}+\frac{\alpha}{(1-\alpha)^2t}
 \left(\frac1{z+t}-\frac1{z+\alpha t}\right).
\end{align}
Integrate the double pole by parts with coefficient
$t^2((1-\alpha)^{-1}-4/(4+\alpha t))/(1+t)^2$. In the last simple pole, rescale the
variable by $t'=\alpha t$. Then use $v=t/(1+t)$ in each resulting integral. Dominated
convergence extends the identity to $z=0$.

Because $k\ge0$, replacing $\widehat F$ by $\widehat F_{\alpha,k}=\widehat
F-kL_\alpha$ in \cref{low:pair} can only increase the integrated upper bound. The
limit $\widehat F_{\alpha,k}(\infty)=C$ is unchanged, so the moment estimate again
gives $d_E-d_B\le3\sup_{z\ge0}\widehat F_{\alpha,k}(z)$. Apply \eqref{eq:ref-gain}
and optimize over $\rho_{AF}$ in \eqref{high:orders}.
\end{proof}

\paragraph{Two references.}\label{high:mono}
Fix a joint state $\rho_{AFG}$. Apply \eqref{eq:spectral-law} to the pairs
$(\rho_{AF},\pi\otimes\rho_F)$ and $(\rho_{AG},\pi\otimes\rho_G)$ to obtain the
probability measures $\mu_F$ and $\mu_G$, respectively. Let $\bar\mu=(\mu_F+\mu_G)/2$ be
their average. We now bound the average of $q_p(F)$ and $q_p(G)$ directly.

For pure $\rho_{AFG}$, the Schmidt decomposition pairs each positive ratio $z$
for $F$ with $4/z$ for $G$ under the weighted measures $z\,d\mu_F(z)$ and
$z\,d\mu_G(z)$. For mixed states, this identity leads to the following constraint on
$\bar\mu$.

\begin{boxlemma}[Compatibility of the spectral measures]\label{high:monolaw}
For every state $\rho_{AFG}$ with $A$ a qubit and every $s>0$, the average
measure $\bar\mu$ satisfies
\begin{align}
 \int k_s(z)\,d\bar\mu(z)&\le0,
 &k_s(z)&=z\left(\frac{z}{z+s}-\frac4{4+sz}\right).
\end{align}
\end{boxlemma}
\begin{proof}
First suppose $\rho_{AFG}$ is pure. Choose any orthonormal basis of $A$ and
eigenbases of $\rho_F$ and $\rho_G$ on their supports. Let $f_j$ and $g_i$ denote the
corresponding eigenvalues and $c_{aji}$ the amplitudes of the pure state in this
product basis. For each pair $(j,i)$, the Schmidt decomposition gives weight
$\sum_a|c_{aji}|^2$ at $2g_i/f_j$ in $z\,d\mu_F$ and at $2f_j/g_i$ in $z\,d\mu_G$.
Since the two ratios have product $4$,
\begin{align}
 \int\frac{z^2}{z+s}\,d\mu_F
 &=\int\frac{4z}{4+sz}\,d\mu_G .
\end{align}
For a mixed state, choose a purifying system $R$ and apply this identity to the
references $FR$ and $G$. Tracing out $R$ can only decrease the left side. To see
this, write $\rho=\rho_{AF}$ and $r=\pi\otimes\rho_F$. The variational formula over
all operators $H$ on $AF$ is
\begin{align}
 \int\frac{z^2}{z+s}\,d\mu_F
 &=\sup_H\{2\operatorname{Re}\Tr(\rho H)
       -\Tr(H^\dagger\rho H)-s\Tr(H^\dagger H r)\}.
\end{align}
In the eigenbases of $\rho$ and $r$, optimizing $\langle e_i,H w_j\rangle$
gives $m_{ij}x_i^2/(x_i+sy_j)$ for each pair with $y_j>0$ in the notation of
\cref{low:pair}. We may optimize on the full ambient space even for singular $r$.
Indeed, terms with $y_j=0$ have zero optimum since $\supp\rho\subseteq\supp r$,
and terms with $x_i=y_j=0$ vanish identically. In the supremum for $FR$ we
can therefore test $H\otimes I_R$ without assuming that it preserves
$\supp(\pi\otimes\rho_{FR})$. All three traces then reduce to those for $F$.
Thus the integral for $F$ on the left is at most the integral for $G$ on
the right. Interchanging $F$ and $G$ and averaging proves the claim.
\end{proof}

\Needspace{11\baselineskip}
\begin{boxproposition}[Scalar majorant]\label{high:monocert}
Fix $0<p\le1/4$ and a common profile $\tau$ for both references. Let $f$ and $C$
be as in \eqref{eq:paired-gain} and \eqref{low:pairF}. Suppose $c_0,c_1\in\mathbb R$,
$c_2\ge0$ and finitely many pairs $(\lambda_j,s_j)$ with $\lambda_j\ge0$ and $s_j>0$
satisfy
\begin{align}
 f(z)&\le c_0+c_1z+c_2z^2+\sum_j\lambda_j k_{s_j}(z)
 \qquad(z\ge0).\label{eq:majorant}
\end{align}
Then $Q(\D_p)\le Q_{\rm ss}(\D_p)\le h(p)+(3C+c_0+c_1+4c_2)/\ln2$.
\end{boxproposition}
\begin{proof}
For every joint state $\rho_{AFG}$, applying \eqref{eq:ref-gain} and
\eqref{eq:paired-gain} to each marginal and averaging gives the first inequality
below,
\begin{align}
 \frac{q_p(F)+q_p(G)}2
 &\le h(p)+\frac{3C+\int f\,d\bar\mu}{\ln2}
 \le h(p)+\frac{3C+c_0+c_1+4c_2}{\ln2}.
\end{align}
For the second inequality, integrate \eqref{eq:majorant} against $\bar\mu$. Its
first moment is one and its second moment is at most four by \eqref{eq:spectral-law}.
Each term $\lambda_j k_{s_j}$ has nonpositive integral by \cref{high:monolaw}. Taking
the supremum over $\rho_{AFG}$ in \eqref{high:orders} finishes the proof.
\end{proof}

For the nodes $t\le0.16$ in \cref{tab:nodes}, \cref{app:lcert} verifies the
one-reference estimate of \cref{low:bound}. For $t=0.18$ and $0.189$,
\cref{app:hcert} verifies the two-reference majorant in \cref{high:monocert}. In
particular, $Q_{\rm ss}(\D_{0.189})\le0.067234083$. The interpolation below uses the
slightly larger value $u_{0.189}=0.067307355623$ from \cref{tab:nodes}.

\Needspace{16\baselineskip}
\subsection{Interpolation across noise levels}\label{high:envelope}
The chord joining $p_0=0.189$ to $1/4$ uses bounds obtained by optimizing
separately at the two endpoints. A sharper estimate is possible if we first compare
$q_p(F)$ at $p_0$, $p$ and $1/4$ for the same state $\rho_{AF}$. This comparison
requires probability laws supported on $[0,4]$. Since the spectral measure in
\eqref{eq:spectral-law} may assign mass outside this interval, we construct new laws
from the positive part of a matrix difference.

\begin{boxlemma}[Scalar representation]\label{high:classical-law}
For every state $\rho_{AF}$ there exist random variables $X,Y$ taking values in
$[0,4]$, each of mean one, whose laws are independent of $p$. For the same $X,Y$ and
every $0\le p\le1/4$,
\begin{align}
 q_p(F)&=\mathbb E f_x(X)-\mathbb E f_x(Y),\qquad x=1-4p/3,\notag\\
 f_x(z)&=(1-x+xz)\log_2(1-x+xz)-\tfrac12 z\log_2 z.\label{high:lawq}
\end{align}
\end{boxlemma}
\begin{proof}
Let $\omega=\omega_{AK}$ be a state with $A$ a qubit and set
$r=(I_A/2)\otimes\omega_K$. Write $(\cdot)_+$ for the positive part. Since
$\omega\le4r$, the convex function $s\mapsto\Tr(\omega-sr)_+$ equals $1-s$ for
$s\le0$ and vanishes for $s\ge4$. Its slope increases from $-1$ to $0$, so its
distributional second derivative is a probability measure on $[0,4]$.

Let $Z$ have this law. Integrating twice from the right gives $\mathbb
E(Z-s)_+=\Tr(\omega-sr)_+$, and setting $s=0$ gives $\mathbb E Z=1$. For
$\omega_x=x\omega+(1-x)r$ with $0\le x\le1$, the same construction gives the law of
$1-x+xZ$. Consequently,
\begin{align}
 \frac{D(\omega_x\Vert r)}{\ln 2}
 &=\frac{1}{\ln 2}\int_0^\infty
 \frac{\Tr(\omega_x-sr)_+-(1-s)_+}{s}\,ds
 =\mathbb E\big[(1-x+xZ)\log_2(1-x+xZ)\big].
\end{align}
The first equality uses Frenkel's integral formula \cite{frenkel} in the form of
\cite[Eq.~(1.6)]{ht}. On $0<s<1$ the numerator equals $s\Tr(r-\omega_x/s)_+$, which
gives the second term in that formula after the substitution $s\mapsto1/s$.
For the second equality, put $v=1-x+xZ$ and express the numerator as the
expectation of $(v-s)_+-(1-s)_+$. Adding $(1-v)\mathbf 1_{s<1}$ leaves the
expectation unchanged and gives $(s-v)_+$ for $s<1$ and $(v-s)_+$ for $s\ge1$.
Tonelli's theorem now applies. Integrating in $s$ first gives $v\ln v-v+1$,
with $0\ln0=0$, before division by $\ln2$.

For this proof only, let $G$ purify $AF$. It may differ from the second
reference in \eqref{high:orders}. Apply the construction with $\omega=\rho_{AG}$ to
obtain $X$ and with $\omega=\rho_{AF}$ to obtain $Y$. For each $K\in\{F,G\}$, take
$\omega=\rho_{AK}$ and write $D_{BK}(x)=D(\omega_x\Vert r)=(\ln 2)[1-S(B|K)]$. Then
\begin{align}
 (\ln2)q_p(F)
 &=D_{BG}(x)-D_{BF}(x)+(\ln 2)[S(F)-S(G)]\notag\\
 &=D_{BG}(x)-D_{BF}(x)-\tfrac12[D_{BG}(1)-D_{BF}(1)] .
\end{align}
The first equality follows from $S(EF)=S(BG)$ after dilation. At $x=1$, purity
gives $S(BG)=S(F)$ and $S(BF)=S(G)$, yielding the second equality. Substituting the
expectation formulas for the two relative entropies gives \eqref{high:lawq}.
\end{proof}

\begin{boxproposition}[Interpolation]\label{high:scalar-envelope}
Fix $p,p_0\in[0,1/4]$ and an upper bound $Q_{\rm ss}(\D_{p_0})\le u_{p_0}$. Put
$a=1-4p_0/3$ and $x=1-4p/3$. Suppose there are $\lambda,\theta\ge0$ and
$m,n,b_+,b_-\in\mathbb R$ such that, for every $z\in[0,4]$,
\begin{align}
 -b_- - n(z-1)&\le f_x(z)-\lambda f_a(z)-\theta f_{2/3}(z)
 \le b_+ + m(z-1).\label{high:affine-envelope}
\end{align}
Then $Q(\D_p)\le Q_{\rm ss}(\D_p)\le\lambda u_{p_0}+b_++b_-$.
\end{boxproposition}
\begin{proof}
First fix $\rho_{AF}$. For the variables in \cref{high:classical-law}, take
expectations of the upper bound in \eqref{high:affine-envelope} at $X$ and the lower
bound at $Y$. Subtract the latter from the former. Both slope terms vanish because
$\mathbb E X=\mathbb E Y=1$, so \eqref{high:lawq} gives
\begin{align}
 q_p(F)&\le\lambda q_{p_0}(F)+\theta q_{1/4}(F)+b_++b_- .
\end{align}
Now fix $\rho_{AFG}$ in \eqref{high:orders}. Apply this inequality to
$\rho_{AF}$ and $\rho_{AG}$ separately and average. At $p_0$ the average of the two
reference terms is at most $u_{p_0}$, and at $1/4$ it is at most $Q_{\rm
ss}(\D_{1/4})=0$. Since $\lambda,\theta\ge0$, these bounds remain valid after
multiplication by their respective coefficients. Taking the supremum over
$\rho_{AFG}$ proves the claim.
\end{proof}

Take $p_0=0.189$ and $u_{p_0}=0.067307355623$. We verify
\eqref{high:affine-envelope} by bisection on $[0,4]$, using rational coefficients and
the logarithm bounds in \cref{app:quad}. For $z>0$, the second derivative of
$f_x(z)-\lambda f_a(z)-\theta f_{2/3}(z)$ is
\begin{align}
 \frac1{\ln2}\left[
 \frac{x^2}{1-x+xz}-\frac{\lambda a^2}{1-a+az}
 -\frac{\theta (2/3)^2}{1/3+2z/3}
 +\frac{\lambda+\theta-1}{2z}\right].
\end{align}
On an interval $[\ell,r]$ with $\ell>0$, each term is monotone. Its endpoint values
therefore bound its range. Combining these ranges gives a bound on the absolute
second derivative, which we multiply by $(r-\ell)^2/8$ to bound the error of linear
interpolation. When $\ell=0$, treat the last term separately. The interpolation error
for $z\ln z$ is bounded by $0\le z\ln(r/z)\le r$, with the value at zero defined by
continuity. We therefore add $|\lambda+\theta-1|r/(2\ln2)$ to the error
bound for the smooth part on $[0,r]$.

The array gives the six coefficients of \eqref{high:affine-envelope} in units of
$10^{-8}$. Starting with $[0,4]$, compare the slack in each inequality at both
endpoints with the interpolation error bound. Bisect if any of the four slacks is
smaller than the bound. Otherwise accept the interval. The last column $N$ counts the
accepted intervals.
\begin{align}
 &\begin{array}{c|rrrrrr|r}
 p & 10^8\lambda & 10^8\theta & 10^8 b_+ & 10^8 b_- & 10^8m & 10^8n & N\\ \hline
 0.19&98284164& 1770543& 1106& 548& -2243& 2712&186\\
 0.20&81259919&19222510&10262&5001&-14586&19465&115\\
 0.21&64484832&36224467&15960&7723&-13705&21989&109\\
 0.22&47965725&52790739&17964&8634& -6248&16282&104\\
 0.24&15718853&84666972&10092&4815&  5388&  930&109
 \end{array}
\end{align}
On every accepted interval, all four endpoint slacks exceed the error bound by
more than $2\cdot10^{-9}$. In each row, $\lambda u_{p_0}+b_++b_-\le u_p$ for the
value $u_p$ in \cref{tab:nodes}. This completes the proof of
\eqref{eq:overview-gain}.

\subsection{Separation and limitations of the two-reference bound}\label{high:gap}
How much can the compatibility constraint improve the bound? For any state
$\rho_{AF}$, the value $q_p(F)$ is a lower bound on the one-reference supremum
$L(\D_p)$. If this value exceeds our upper bound on $Q_{\rm ss}(\D_p)$, the two
suprema in \eqref{high:orders} are strictly separated. This comparison is independent
of how tightly we can estimate $L$ from above.

\begin{boxproposition}[Separation from the single-reference bound]\label{high:separation}
For every $0.197\le p\le 1/4$ we have
\begin{align}
 Q(\D_p)\le Q_{\rm ss}(\D_p)&<L(\D_p)-0.0005.
\end{align}
In particular, $L(\D_{0.20})>0.06034317733$ whereas
$Q_{\rm ss}(\D_{0.20})\le0.054846546425$.
\end{boxproposition}
\begin{proof}
Apply a dilation of $\D_s$ to half of a maximally entangled qubit pair. Denote
the receiver by $A$, the environment by $F$ and the untouched half by $R$. This
prepares the state on $AF$ used to lower bound $L(\D_p)$. Send $A$ through $\D_p$,
with outputs $B$ and $E$. Put $k=1-4s/3$, $g=(1-k)/3$, $\mu_s=gp$ and $u=s+kp$. The
resulting value, with $H$ in nats, is
\begin{align}
 v_s(p):=q_p(F)&=h(u)+H(\mu_s,\mu_s,\lambda_-,\lambda_+)/\ln2,\notag\\
 \lambda_-+\lambda_+&=1-2\mu_s,\qquad
 \lambda_-\lambda_+=g(1+3k)p(1-p),\qquad \lambda_-\le\lambda_+.
 \label{high:witness}
\end{align}
By purity, $S(EF)=S(BR)$ and $S(BF)=S(ER)$. Composing the two depolarizing
channels gives a Bell-diagonal state on $BR$ with total error probability $u$. To
compute $S(ER)$, apply $\sigma_i^{\mathsf T}$ to $R$ conditional on label $i$ in $E$.
This transforms the state on $ER$ into
\begin{align}
 &\big(k|\sqrt q\rangle\langle\sqrt q|+(1-k)\diag(q)\big)\otimes I_R/2,
 \qquad q=(1-p,p/3,p/3,p/3).
\end{align}
Here $|\sqrt q\rangle$ has components $\sqrt{q_i}$. Indeed,
$\rho_{AR}=k|\Phi\rangle\langle\Phi|+(1-k)I/4$, and each Pauli acting on the first
half of $|\Phi\rangle$ acts equivalently by transposition on $R$. Among vectors
supported on the last three labels, those orthogonal to their uniform superposition
form a two-dimensional eigenspace of the first factor with eigenvalue $\mu_s$. The
remaining two-dimensional block has eigenvalues $\lambda_\pm$ as in
\eqref{high:witness}.

One choice of $s$ suffices throughout the interval. Fix $s=27/127$ and
$p_0=0.197$. Let $E(p)$ denote the entropy in bits of the first factor above. To
prove its concavity, set $M=(1-k)I+k\mathbf{1}\mathbf{1}^{\mathsf T}$, where
$\mathbf1$ is the all-ones vector. The first factor $\sqrt{\diag(q)}M\sqrt{\diag(q)}$
has the same eigenvalues as $M^{1/2}\diag(q)M^{1/2}$. The latter is affine in $p$, so
concavity of entropy implies concavity of $E(p)$. With $u_0=s+kp_0$, we obtain
\begin{align}
 L(\D_p)&\ge v_s(p)\ge
 E(p)+h(u_0)+k(p-p_0)\log_2\frac{u_0}{3(1-u_0)}>0.05914 .
\end{align}
The second inequality replaces the convex function $h$ by its tangent at $u_0$.
The resulting lower bound is concave in $p$, so its minimum occurs at an endpoint. It
exceeds $0.05914653$ at $p_0$ and $0.06406084$ at $1/4$. For the assisted upper
bound, use postprocessing from $p_0$ to $p$ and interpolate at $p_0$ between the
nodes $0.19$ and $0.20$ in \cref{tab:nodes}. Convexity gives
\begin{align}
 Q_{\rm ss}(\D_p)&\le Q_{\rm ss}(\D_{p_0})
 \le0.3u_{0.19}+0.7u_{0.20}=0.0582433042874 ,
\end{align}
which places the assisted upper bound more than $0.0005$ below the one-reference
lower bound.

At $p=0.20$, choosing $s=3t^2/(1+3t^2)$ with $t=0.330608386$ gives
$v_s(p)>0.06034317733$. To verify this estimate and the two endpoint estimates from
\eqref{high:witness}, enclose each square root between consecutive multiples
of $10^{-22}$. Evaluate the logarithms at the interval endpoints using
\cref{app:quad} and round the resulting bounds outward.
\end{proof}

\paragraph{Grouping channel uses.}
Grouping $k$ channel uses into a single block leaves the two-reference bound per
use unchanged \cite{ssw}. For every integer $k\ge1$,
\begin{align}
 \frac{1}{2k}\sup_{\rho_{A^kFG}}
 \big[q_{\N^{\otimes k}}(A^k:F)+q_{\N^{\otimes k}}(A^k:G)\big]
 &=Q_{\rm ss}(\N).
\end{align}
Telescope the two entropy differences in opposite orders as in
\eqref{eq:forward}, keeping $F$ in the first sum and $G$ in the second. At each site
the enlarged references are disjoint, so \cref{high:opposite} bounds the average of
the two terms by $Q_{\rm ss}(\N)$. Products of one-use states approaching the
supremum in \eqref{high:orders} give the reverse inequality.

\paragraph{Strict gap above hashing.}
For every $0<p\le1/4$, the assisted capacity satisfies $Q_{\rm ss}(\D_p)>h(p)$.
Thus the assisted bound alone cannot prove the equality in \cref{cor:depol} at
positive noise.

Fix $p$ in this range. Take $A$ to be a uniform classical bit in the
computational basis. For $0<u<1/2$, prepare $R$ in $\sqrt{1-u}|0\rangle+(-1)^j\sqrt
u|1\rangle$ conditional on $A=j$. Recall that $a=1-p$ and $b=p/3$. Set $c=a+b$ and
$w=(1-\sqrt{1-4(1-\eta^2)u(1-u)})/2$. With $R$ as the reference in
\eqref{eq:ref-gain} and $H_{\rm bin}$ the binary entropy in nats, we obtain
\begin{align}
 d_E-d_B
 &=H_{\rm bin}(w)-c\left[H_{\rm bin}((b+\eta u)/c)-H_{\rm bin}(b/c)\right]\notag\\
 &=(1-\eta^2)u\ln(1/u)+O_p(u)>0
 \qquad\text{for sufficiently small }u>0 .
\end{align}
Conditioned on the receiver bit, $R$ has eigenvalues $w,1-w$. The environment
splits into the Pauli sectors $\{I,Z\}$ and $\{X,Y\}$ with probabilities $c$ and
$2b$, respectively. Within each sector, the two input bits give pure states whose
absolute overlap is $\eta/c$ in the first sector and zero in the second. Adjoining
$R$ multiplies each overlap by $1-2u$. Evaluating the two sector entropies gives the
first line. The second follows from $w=(1-\eta^2)u+O(u^2)$ and $b>0$, with $p$ held
fixed.

Because the input bit is classical, we can prepare the corresponding conditional
state independently on $F$ and $G$. Each marginal then gives the same strictly
positive gain in \eqref{eq:ref-gain}. Their average in \eqref{high:orders} proves
$Q_{\rm ss}(\D_p)>h(p)$.

\Needspace{12\baselineskip}

\section{Proof of the uniform comparison}\label[appendix]{app:benchmark}
To prove the last inequality in \eqref{eq:comparison}, we replace
$\KFG(p)$ on the right by a lower bound built from two affine
functions. We use the flagged-extension formula of
\cite[Eq.~(39) and Sec.~5.4]{kfg}. In our convention the replacement
probability is $4p/3$, so the Pauli probabilities are $1-p,p/3,p/3,p/3$.
For $0\le p\le1/4$ and $0\le g\le\sqrt{p/3}$, define
\begin{align}
 A&=\sqrt{1-2p+3g^2},\qquad
 x_\pm=\tfrac14\big(A+g\pm\sqrt{(A-g)^2+4(p-3g^2)}\big)^2,\notag\\
 K(p,g)&=h(p)+H(x_+,x_-,g^2,g^2)/\ln2 ,
 \label{eq:kfg}
\end{align}
where $H$ is the Shannon entropy in nats. In the notation of
\cite[Sec.~5.4]{kfg}, take $\gamma=g$, $\beta=\sqrt{p/3-g^2}$ and
$\alpha=A$. The flag amplitude matrix acts as $gI$ on the two
directions orthogonal to the uniform vector among the three nonidentity
labels. Its remaining block has diagonal entries $A,g$ and off-diagonal
entries $\sqrt3\beta$. Squaring the two eigenvalues gives $x_\pm$,
so the entropy contribution in \eqref{eq:kfg} is in bits.

The function $\KFG$ is the greatest convex function
on $[0,1/4]$ that lies below $K(p,g)$ for every admissible $g$
and is nonpositive at $1/4$. The assisted capacity $Q_{\rm ss}$
satisfies these constraints. It is convex, vanishes at $1/4$ and
cannot exceed the capacity of any degradable extension \cite{ssw}.
Hence $h_+\le Q\le Q_{\rm ss}\le\KFG$.

\Needspace{7\baselineskip}
\subsection{Affine lower bounds for the flagged extensions}\label{app:lines}
\begin{boxlemma}[Lower bounds on the convex envelope]\label{lem:kfg-minorants}
For every $0\le p\le1/4$,
\begin{align}\label{eq:kg-lines}
 \KFG(p)&\ge M(p):=\max\{0.892-4.8p,\ 2.83(1/4-p)\}.
\end{align}
\end{boxlemma}
\begin{proof}
The maximum $M$ is convex and $M(1/4)=0$. We therefore need only
prove $K(p,g)\ge M(p)$ for each admissible pair. On a rectangle
in the $(p,g)$ plane we bound $h-M$ and the entropy in \eqref{eq:kfg}
separately.

The function $h-M$ decreases on both affine pieces of $M$.
Indeed, $h'(p)=-\log_2(3(1-p)/p)$ is increasing. At the intersection
$s=(0.892-2.83/4)/(4.8-2.83)$ we have $(3(1-s)/s)^5>2^{24}$,
so $h'(p)\le h'(s)<-4.8$ for $0<p\le s$.
For $s\le p\le1/4$, $h'(p)\le h'(1/4)=-\log_2 9<-2.83$.

A rectangle $[u,v]\times[c,e]$ contains no admissible point if
$3c^2>v$. Otherwise choose $0\le w\le c^2$ and
$A_0\ge\sqrt{1-2u+3e^2}$. Set $t=1-2w$ and choose
\begin{align}
 0&\le\delta\le (u-3e^2-eA_0)_+,\qquad
 0\le m\le\frac{t-\sqrt{t^2-4\delta^2}}{2}.
\end{align}
For every admissible point of the rectangle,
\begin{align}
 x_++x_-&=1-2g^2\le t,\qquad
 x_+x_-=(p-3g^2-gA)^2\ge\delta^2 .
\end{align}
It follows that $x_-(t-x_-)\ge\delta^2$, hence $x_-\ge m$.
Transfer $x_--m$ and two copies of $g^2-w$ to the largest entry,
$x_+\ge A^2\ge1/2$. The resulting vector $(t-m,m,w,w)$ majorizes
the original vector, so its entropy is no larger. Since
$h(p)-M(p)\ge h(v)-M(v)$, the desired bound holds throughout
the admissible part of the rectangle whenever
\begin{align}\label{eq:flag-box}
 \big(h(v)-M(v)\big)\ln2+H(t-m,m,w,w)&\ge0 .
\end{align}

Starting from $[0,1/4]\times[0,1/2]$, we bisect each undecided
rectangle along its longer side, splitting the $p$ interval in a tie.
On the grid of mesh $2^{-44}$, we round $c^2$ down to obtain $w$
and round $\sqrt{1-2u+3e^2}$ up to obtain $A_0$. We then round
the upper limits for $\delta$ and $m$ down in that order, taking
$m=0$ when $\delta=0$. For both square roots we add one grid
step to the scaled integer square root to obtain an upper bound,
clipping the resulting lower bound for $m$ at zero. For
$(h(v)-M(v))\ln2$ and $\ln2$ we use the logarithm bounds of degree 107
in \cref{app:quad}. For each positive entropy argument $x$ choose
$k\ge0$ so that $y=2^k x\in(1/2,1]$. Then
\begin{align}
 -\ln x&\ge k\ln2+2\sum_{j=0}^{11}
 \frac{1}{2j+1}\left(\frac{1-y}{1+y}\right)^{2j+1}.
\end{align}
We round the nonnegative terms down on the $2^{-180}$ grid and assign
zero contribution to $x=0$. Excluding empty rectangles, the computation
accepts $174\,743$ rectangles at depth at most $32$. The smallest
certified lower bound in \eqref{eq:flag-box} exceeds $7\cdot10^{-11}$,
proving \eqref{eq:kg-lines}.
\end{proof}

\Needspace{7\baselineskip}
\subsection{Comparison over the full noise interval}\label{app:compare}
\begin{proof}[Proof of \cref{cor:gap}]
For $0\le p\le\pH(2)$ the gap $U(p)-h_+(p)$ vanishes.
For $\pH(2)<p\le1/4$, \cref{lem:kfg-minorants} reduces the claim to
$U(p)\le0.39M(p)+0.61h_+(p)$.

For $\pH(2)<p\le0.12$, we have $h_+(p)=h(p)$. Taking $t=0.12$
in \eqref{eq:gain-chord} and using \cref{tab:nodes} gives
$U(p)-h(p)\le u_{0.12}-h(0.12)<0.001502$.
By \cref{tab:qudit}, $\pH(2)>0.043$. The concave function
$0.892-4.8p-h(p)$ exceeds $0.009$ at both endpoints of
$[0.043,0.12]$. Thus $0.39(M(p)-h(p))\ge0.39\cdot0.009>0.001502$
throughout the interval.

At $p=0.06$ we have $\KFG(p)\ge0.604$ and $h(p)<0.577458$.
The gain bound $1.3184\cdot10^{-8}$ in \cref{tab:nodes} is smaller
than $(0.604-0.577458)/(2\cdot10^6)$, proving the stated factor.

On $[0.12,0.189]$, $U(p)$ is at most the chord between
$u_{0.12}\le0.281946$ and $u_{0.189}=0.067307355623$.
Since $h(0.189)>0$ and $h'(0.189)<-3.5$, convexity gives
$h_+(p)\ge3.5(0.189-p)$ throughout this interval. The affine function
\begin{align}
 p&\longmapsto 0.39\cdot2.83(1/4-p)+0.61\cdot3.5(0.189-p)
\end{align}
exceeds $u_{0.12}$ and $u_{0.189}$ at the respective endpoints.
It therefore dominates their chord and is at most
$0.39M(p)+0.61h_+(p)$. Finally, for $0.189\le p\le1/4$ the chord
joining $(0.189,u_{0.189})$ to $(1/4,0)$ gives
\begin{align}
 U(p)&\le\frac{0.067307355623}{0.061}(1/4-p)
 \le1.1034(1/4-p)\le0.39M(p).
\end{align}
This completes the proof.
\end{proof}

\Needspace{7\baselineskip}
\subsection{Numerical comparisons with published curves}\label{app:sampled}
The uniform comparison \eqref{eq:comparison} uses the certified
bounds in \cref{tab:nodes,lem:kfg-minorants}. For
\cref{fig:bounds,tab:rates} we also approximate $\KFG$ by minimizing
\eqref{eq:kfg} numerically over $g$. At $p\simeq0.13722839$ we
join the resulting curve to $(1/4,0)$ by a line of slope
approximately $-2.83018082$.

For the comparison with \cite[Fig.~5]{zmfw}, we extract 37 values
$Z_i$ from the vector path for their Corollary~3. The horizontal axis
already gives our $p_i=1-f_i$, where $f_i$ is the overlap of the Choi
state with the maximally entangled state. The grid runs from $0.0925$
to $0.1875$ in steps of $0.0025$, omitting $0.15$ and $0.185$.
Using only the nodes in \eqref{eq:gain-chord}, the largest sampled
ratio $(U(p_i)-h_+(p_i))/(Z_i-h_+(p_i))$ is approximately $0.3845$
at $p_i=0.1875$, where $U(p_i)\simeq0.0695755$ and $Z_i\simeq0.170367$.

For the finer grid in \cref{fig:bounds}, we also evaluate
the bounds in \cref{low:bound,high:monocert,high:scalar-envelope}
at additional noise levels. When $p_i$ is a node of this grid, $U_i$ is the bound at that node. Otherwise, as in
\eqref{eq:gain-chord}, we take the smaller of two values at $p_i$.
One adds the gain estimate at the next node to $h(p_i)$.
The other interpolates linearly between the adjacent assisted bounds.
The largest sampled ratio $(U_i-h_+(p_i))/(Z_i-h_+(p_i))$ is
approximately $0.3820$ at $p_i=0.1875$. Thus the smallest observed
gap reduction on the finer grid is about $61.8\%$. Both sampled comparisons
are subject to extraction and rounding errors and play no role in the
proof of \cref{cor:gap}.

\Needspace{12\baselineskip}
\section{Verification of the scalar upper bounds}\label[appendix]{app:num}
We verify the entries of \cref{tab:nodes} through $p=0.189$.
At the eleven nodes with $p\le0.16$ we enclose the supremum in
\eqref{low:est}. At $p=0.18$ and $0.189$ we verify
\eqref{eq:majorant} for every $z\ge0$. The bound at $0.189$ also
starts the interpolation in \cref{high:envelope}. Both calculations
use the error estimates in \cref{app:quad}. The accompanying script
\texttt{verify\_quantum\_capacity.py} reads the parameters from the
source tables and reproduces the finite checks in this appendix.

\subsection{Locating the resolvent maximum}\label{app:lcert}
For each of the first eleven nodes we apply \cref{low:bound}
with the rational parameters in \cref{tab:resolvent} and the profile
\begin{align}
 \tau(w)&=\lambda+(1-\lambda)\frac{1-w}{1-w+Zw},\qquad
 0\le\lambda<1,\quad Z\ge 2(1+c).
\end{align}
With $v=1-w$, this is a mixture of the kernels $v/(v+zw)$ at
$z=0$ and $z=Z$, with weights $\lambda$ and $1-\lambda$.
The last column gives the center $x$ of a search interval
in $z$ containing the only interior local maximum of
$\widehat F_{\alpha,k}$. We compare that maximum with
$\widehat F_{\alpha,k}(0)$ and the limit $C$ at infinity.

\begin{table}[H]
\centering\small
\caption{Parameters for the resolvent bound in \cref{low:bound}.
All decimal entries are exact.}\label{tab:resolvent}
\setlength{\tabcolsep}{4pt}
\begin{tabular*}{\linewidth}{@{\extracolsep{\fill}}rrrrrr@{}}
\hline
$p$ & $\lambda$ & $Z$ & $\alpha$ & $k$ & $x$\\
\hline
$0.06$ & $0.00000001982$ & $50283500$ & $0.000350837$ & $0.45922673856752$ & $50283440$\\
$0.072$ & $0.00000097425$ & $1008670$ & $0.00257566$ & $0.38776642282593$ & $1008673$\\
$0.08$ & $0.0000063026$ & $152877$ & $0.00683517$ & $0.34366934432862$ & $152877.1$\\
$0.082$ & $0.0000094097$ & $101739$ & $0.00845378$ & $0.33305471303058$ & $101738.8$\\
$0.096$ & $0.000089507$ & $10051.5$ & $0.0288257$ & $0.26283301746417$ & $10051.49$\\
$0.1$ & $0.00014786$ & $5946.8$ & $0.0382835$ & $0.24395393600835$ & $5946.807$\\
$0.115$ & $0.00065711$ & $1206.14$ & $0.0920974$ & $0.17727763225003$ & $1206.133$\\
$0.12$ & $0.00097149$ & $783.407$ & $0.117177$ & $0.15643256177368$ & $783.407$\\
$0.14$ & $0.0032542$ & $192.543$ & $0.255459$ & $0.07983039260979$ & $192.5434$\\
$0.147$ & $0.0044935$ & $128.331$ & $0.317484$ & $0.05558581945903$ & $128.3319$\\
$0.16$ & $0.0073791$ & $65.0201$ & $0.4$ & $0.01388073708225$ & $64.97841$\\
\hline
\end{tabular*}
\end{table}

\emph{Sign changes of the kernel.} Fix a row and abbreviate
$G=G_{\alpha,k}$ and $F_*=\widehat F_{\alpha,k}$ in \eqref{low:kernel}.
We first show that $G$ changes sign exactly twice on $[0,1]$.
As functions of $v$, with $w=1-v$, write $G=N+\eta\nu/H-kR_\alpha$,
where $N=\nu-\eta+bU_{\tau(w)}(w)$ and
$H=\nu+\eta v+3\eta v^2\tau(w)$.

Both $N$ and $H$ are increasing and convex in $v$.
For $H$ this follows from the same properties of $\tau(1-v)$.
For $N$ observe that $w\tau(w)$ is concave in $w$ with derivative
at least $-1/Z$. Thus the integrand of $U_{\tau(w)}(w)$ in
\eqref{eq:kernel-integrals} is log-convex in $w$. Its logarithmic
derivative is at most $-u/(1+c)+2u/Z\le0$ for $0\le u\le c$.
Monotonicity in $v$ gives the following bounds for $\ell\le v\le r$
in either half of $[0,1]$.
\begin{align}
 N(\ell)+\eta\nu/H(r)&\le N+\eta\nu/H\le N(r)+\eta\nu/H(\ell).
\end{align}
We enclose $kR_\alpha$ and its derivative by interval arithmetic.
If the bounds leave the sign of $G$ undecided, we test
$G'=N'-\eta\nu H'/H^2-kR_\alpha'$, with derivatives taken in $v$.
By convexity, the slope of $N$ from $r$ to $2r-\ell$ bounds $N'$
from above on a left-half interval. On a right-half interval the
slope from $2\ell-r$ to $\ell$ bounds $N'$ from below.
For the rational terms we use endpoint bounds for the monotone factors
$H,H',v,1-v,4w+\alpha v,\alpha w+v$ and
$(1-\alpha)^{-1}-4w/(4w+\alpha v)$. We allow an error of $10^{-27}$
in each evaluation of $N$ before taking differences, as justified
in \cref{app:quad}.

Bisecting the undecided intervals shows that $G'<0$ at every zero
in the left half and $G'>0$ at every zero in the right half.
Since $G$ has signs $+,-,+$ at $0,1/2,1$, respectively, each
half contains exactly one zero. For all eleven rows the bisection
reaches depth at most 16, counting $[0,1]$ as depth zero.

\emph{Stationary points.} We now use the two sign changes in $v$
to bound the number of stationary points in $z$. Differentiating
\eqref{low:kernel} for $z>0$ and substituting $u=v/(1-v)$ gives
\begin{align}
 -F_*'(z)&=\int_0^\infty \frac{uG(u/(1+u))}{(1+u)^2(z+u)^2}\,du.
\end{align}
Suppose $F_*'$ vanishes at three distinct positive points
$z_1,z_2,z_3$. Choose coefficients $a_i$, not all zero, so that
$L(u)=\sum_{i=1}^3 a_i(z_i+u)^{-2}$ vanishes at both sign changes
of $G(u/(1+u))$. These are two homogeneous linear constraints
on three coefficients.

The derivative of $(z_1+u)^2L(u)$ divided by $2(z_1+u)$ is a
nontrivial linear combination of $(z_2+u)^{-3}$ and $(z_3+u)^{-3}$.
Their ratio is strictly monotone, so the derivative has at most
one positive zero. By Rolle's theorem the prescribed zeros of $L$
are simple and are its only positive zeros. We may therefore choose
the overall sign so that $L(u)G(u/(1+u))$ is positive away from
those zeros. The integral representation above now gives
$-\sum_i a_iF_*'(z_i)>0$, a contradiction. Thus $F_*'$ has at
most two positive zeros. Two interior local maxima would require
a third stationary point between them.

\emph{Enclosing the maximum.} For each $x$ in \cref{tab:resolvent}
set $s=x/10^5$, $\ell=x-2s$ and $r=x+2s$. The quadrature in
\cref{app:quad} gives
$F_*(x-s)-F_*(\ell)>3\cdot10^{-19}$ and
$F_*(x+s)-F_*(r)>3\cdot10^{-19}$.
Thus $F_*$ attains its maximum on $[\ell,r]$ in the interior.
By the stationary point count, this is the only interior local
maximum on the positive half-line.

On $[0,1]$ we have $|\widehat G|\le1$ since $0\le bU_{\tau(w)}(w)\le\eta$.
The three terms of $R_\alpha$ in \eqref{low:kernel} have absolute
values at most $2/(1-\alpha)$, $1/4$ and $1/[\alpha(1-\alpha)^2]$.
Thus $|G|\le12/\alpha$ for these parameters. Differentiating twice yields
$|F_*''|\le24\phi(\ell)/(\alpha \ell^2)$ on $[\ell,r]$, with $\phi$ as in
\eqref{low:DA-weight}. Bounding the linear interpolation error by
$(r-\ell)^2\sup_{[\ell,r]}|F_*''|/8$ and including the two endpoint
candidates gives
\begin{align}
 \sup_{z\ge0} F_*(z)&\le\max\left\{C,F_*(0),
 \max\{F_*(\ell),F_*(r)\}+\frac{3(r-\ell)^2\phi(\ell)}{\alpha \ell^2}\right\}.
\end{align}

To evaluate the integrals, partition $0\le w\le1/2$ at $2^{-j}$
for $1\le j\le28$ and divide each interval into four equal cells.
On the other half partition $0\le v\le1/2$ at $2^{-j}$ for
$1\le j\le16$ and divide each interval into eight equal cells.
The resulting rule has 240 cells and 7921 distinct nodes.
Substitution into \eqref{low:est} gives a bound more than
$7\cdot10^{-13}$ below the corresponding $u_p$ in
\cref{tab:nodes} for each of the eleven rows.

\emph{Analytic continuation.} We verify the hypotheses of the
quadrature estimate in \cref{app:quad}. The parameters satisfy
$7\le c\le47$, $\nu\ge0.08$, $0.0003\le\alpha\le0.4$,
$0\le k<1$ and $32\le Z,\ell,r\le2^{26}$.
For each $t\in[0,1]$, consider the disk in the complex $w$ plane
with center $t$ and radius
\begin{align}
 R(t)&=\min\{t+2^{-28},(1-t+2^{-16})/2\}.
\end{align}
For each trial value $z\in\{0,\ell,x-s,x+s,r,\infty\}$, the
integrand for $F_*(z)$ in \eqref{low:kernel}, including both terms
of the integrand for $C$ in \eqref{low:pairF}, is analytic on this
disk and bounded in modulus by $10^{11}$. At $z=0,\infty$ we
interpret $v/(v+zw)$ as $1,0$, respectively.

Indeed, set $\delta=2^{-16}$ and $v=1-w$. Throughout the disk
$-2^{-28}\le\operatorname{Re}w\le1+\delta/2$ and
$|w|,|v|\le1+\delta$. For each positive finite trial value of $z$,
both $v+Zw$ and $v+zw$ have real part at least $3/4$.
In particular $|\tau(w)|\le2$.

To see that $\operatorname{Re}(w\tau(w))\ge-2\delta$, divide
$w(1-w)$ by $1+(Z-1)w$ and use
$\operatorname{Re}(1/y)\le1/\operatorname{Re}y$ for
$\operatorname{Re}y>0$. The real part of the quotient is at least
its value at $\operatorname{Re}w$. By concavity the minimum on the
real segment occurs at an endpoint. Consequently $1+uw$ and
$1+uw\tau(w)$ in \eqref{eq:kernel-integrals} have real part at
least $1/2$. The denominators $4w+\alpha v$ and $\alpha w+v$ in
$R_\alpha$ have real part at least $\alpha/2$.

For the receiver term write $v=\sigma+\mathrm{i}y$ with real $\sigma,y$.
The radius is at most $(1-t+\delta)/2$, so $|y|\le\sigma+\delta$ and
$\operatorname{Re}(v^2)\ge-3\delta$.
The identity $v/(v+Zw)=(Z/(1+(Z-1)w)-1)/(Z-1)$ implies
$\operatorname{Re}\tau(w)\ge-1/(Z-1)$ and
$|y\operatorname{Im}\tau(w)|\le Z/(Z-1)^2$.
Since $Z\ge32$ and $|\sigma|\le1+\delta$, we obtain
\begin{align}
 \operatorname{Re}(v^2\tau(w))
 &\ge-6\delta-\frac{\sigma^2}{Z-1}
      -\frac{2Z|\sigma|}{(Z-1)^2}\ge-6\delta-0.101|\sigma|.
\end{align}
Thus $\nu+\eta v+3q\eta v^2\tau(w)$ has real part at least
$\nu/2$ for every $q\in[0,1]$. Substituting these bounds into
\eqref{eq:quadrature-B} and \eqref{low:kernel} gives the claimed
modulus bound.

\Needspace{9\baselineskip}
\subsection{Verifying the two-reference majorant}\label{app:hcert}
We now apply \cref{high:monocert}. In this calculation $\alpha$
and $\beta$ are mixture weights. Each row of \cref{tab:majorant}
specifies the profile
\begin{align}
 \tau(w)&=\frac{\alpha v}{v+0.01w}+\frac{\beta v}{v+Tw}
          +\frac{(1-\alpha-\beta)v}{v+100w},\qquad v=1-w .
\end{align}
Each denominator has the form $v+Zw$ with $0.01\le Z\le100$.
We take a single term $\lambda k_s$ in \eqref{eq:majorant}.
The table scales $s,c_0,c_1,c_2$ by $10^6$ and gives $\lambda$
directly. The middle row provides an additional bound at
$p=0.183841750$.

\begin{table}[H]
\centering\small
\caption{Parameters for \cref{high:monocert}. The last column gives
the number of accepted subintervals.}\label{tab:majorant}
\setlength{\tabcolsep}{2pt}
\begin{tabular*}{\linewidth}{@{\extracolsep{\fill}}rrrrrrrrrr@{}}
\hline
$p$ & $\alpha$ & $\beta$ & $T$ & $10^6s$ & $\lambda$ & $10^6c_0$ & $10^6c_1$ & $10^6c_2$ & Count \\
\hline
$0.18$        & $0.0512$ & $0.7235$ & $28.41$ & $8657$ & $1.838269$ & $21333$ & $-9453$  & $4$ & $154$\\
$0.183841750$ & $0.0645$ & $0.6146$ & $22.51$ & $12778$ & $1.454783$ & $25175$ & $-11315$ & $15$ & $172$\\
$0.189$       & $0.0850$ & $0.4466$ & $14.44$ & $16832$ & $1.353331$ & $30887$ & $-13888$ & $28$ & $190$\\
\hline
\end{tabular*}
\end{table}

For $f$ in \eqref{eq:paired-gain}, set
$g(z)=f(z)-c_0-c_1z-c_2z^2-\lambda k_s(z)$.
To prove $g\le0$ we bound its excess over each chord by controlling
$-g''$. For $0<\ell\le z\le r$ we claim
\begin{align}
 -g''(z)&\le M_\ell=\frac1\ell+2c_2+
 2\lambda\left(\frac{s^2}{(\ell+s)^3}
       +\frac{(4/s)^2}{(\ell+4/s)^3}\right).
\end{align}
Indeed, $0\le bU_{\tau(w)}(w)\le\eta$ with $b=p/3$ gives
$|\widehat G|\le1$. The second derivative in $z$ of
$(z-1)^2v/(v+z(1-v))$ is $2v/(v+z(1-v))^3$, whose integral
over $0\le v\le1$ equals $1/z$. Differentiating the polynomial
and $\lambda k_s$ gives the other terms in $M_\ell$.

On $[\ell,r]$ the function $g(z)+M_\ell z^2/2$ is convex.
Starting with the intervals $[2^j,2^{j+1}]$ for $-25\le j<25$,
we bisect until the upper bounds for the endpoint values certify
$\max\{g(\ell),g(r)\}+M_\ell(r-\ell)^2/8\le0$.

It remains to check the two tails. For $0<z\le2^{-25}$ the kernel
$(z-1)^2v/(v+z(1-v))$ lies between zero and its value $1$ at
$z=0$ for $v>0$. Hence
\begin{align}
 g(z)-g(0)&\le z(1-\ln z)+(|c_1|+\lambda)z\le32\cdot2^{-25}.
\end{align}
Here we integrated the kernel difference using \eqref{low:DA-weight}
and used $|k_s(z)|\le z$. All three values of $g(0)$ are below
$-5\cdot10^{-6}$, proving the claim near zero.
For $z\ge2^{25}$, $k_s(z)\ge0$ and $f(z)\le z\ln z$.
Since $c_0\ge0$, $|c_1|\le1$ and $c_2\ge3\cdot10^{-6}$, we have
$g(z)/z\le\ln z+1-3\cdot10^{-6}z<0$ throughout this range.

For the integrals $C$ and $\widehat F(z)-C$ in \eqref{low:pairF},
we use \cref{app:quad} with $\delta=2^{-27}$. Divide $[0,\delta]$
and each $[2^j,2^{j+1}]$, $-27\le j<-1$, into 14 equal cells.
Reflecting this partition about $1/2$ gives 756 cells and
12853 distinct nodes.

At each node we combine the quadrature weights. We multiply the
combined weight separately by the integrand of $C$ and by
$\widehat G$, rounding each product down to the $10^{-24}$ grid.
For $\widehat F(z)-C$ we multiply the second product by $v/(v+zw)$
and round down again, taking the factor to be one at $z=0$.
We add $10^{-11}$ to each sum before multiplying the sum for $C$
by $3$ and the sum for $\widehat F(z)-C$ by $(z-1)^2$.
This gives the interval counts in \cref{tab:majorant}.

In table order, the resulting upper bounds on $Q_{\rm ss}$,
rounded up, are $0.080887191$, $0.074326747$ and $0.067234083$.
The first and last imply the entries for $0.18$ and $0.189$
in \cref{tab:nodes}.

\emph{Analytic continuation.} For both integrals we take disks in
the complex $w$ plane centered at $t\in[0,1]$ with radius
$R(t)=(2/7)\min(t+\delta,1-t+\delta)$, where $\delta=2^{-27}$.
When $t,1-t\ge10\delta$, the arguments of $w$ and $v=1-w$
have magnitude below $0.33$. Thus $v/(v+Zw)$
has modulus at most two and argument of magnitude below $0.66$,
and $wv/(v+Zw)$ has argument between those of $w,v$. Consequently
$\operatorname{Re}(w\tau(w))\ge0$ and
$\operatorname{Re}(v^2\tau(w))\ge0$.
For $t<10\delta$ we have $|w|\le14\delta$, so $|\tau(w)-1|<10^{-4}$.
For $1-t<10\delta$ we have $|v|\le14\delta$, so $|\tau(w)|<10^{-4}$.
In these endpoint disks the additional factor $v/(v+zw)$ has modulus
below 20 for $2^{-25}\le z\le2^{25}$, using
$\operatorname{Re}v,\operatorname{Re}w\ge-2\delta/7$ in its denominator.
At $z=0$ the factor is one. On all the disks we therefore have
$|\tau|\le2$, $\operatorname{Re}(w\tau)\ge-10^{-3}$ and
$\operatorname{Re}(v^2\tau)\ge-10^{-3}$. Since $c\le15$ and
$\nu\ge0.21$, the integral representations in
\eqref{eq:kernel-integrals} and \eqref{eq:quadrature-B} bound
each integrand in modulus by $10^4$.

\Needspace{9\baselineskip}
\subsection{Quadrature and rounding errors}\label{app:quad}
Both computations remove the apparent singularity at $v=0$ by writing
\begin{align}
 \frac{\nu B(v)}{3v^2}&=3\nu\eta^2v^2\tau(w)^2
 \int_0^1\frac{q\,dq}{(\nu+\eta v+3q\eta v^2\tau(w))^2}.
 \label{eq:quadrature-B}
\end{align}
In each calculation the cell width $a$ satisfies $4a\le R(t)$
at every point $t$ of the cell. We integrate the degree-$(n-1)$
interpolant on $n$ equally spaced nodes including the endpoints.
At any point in the cell the product of the distances to these
nodes is at most $n!(a/(n-1))^n$. If the integrand has modulus
at most $M$ on the corresponding disks, Cauchy's estimate bounds
the interpolation error by $M n!/[4(n-1)]^n$. The cell lengths
sum to one, so the same bound holds for the total quadrature error.
The two rules give
\begin{align}
 &\begin{array}{lrrrr}
 & n & M & \text{Quadrature error} & \text{Sum of absolute weights}\\ \hline
 \text{Resolvent} &34 &10^{11}& <10^{-22}&<10^7\\
 \text{Two references} &18 &10^4& <10^{-12}&<10^5
 \end{array}
\end{align}
To compute $\ln x$, write $x=2^k y$ with $1\le y\le2$ and
$|k|<2000$. We evaluate $\ln y$ by expanding
$2\operatorname{arctanh}((y-1)/(y+1))$ through degree 165 on a
grid of mesh at most $10^{-75}$. The tail is below $10^{-79}$.
The squared argument is at most $1/9$, so successive multiplications
contract earlier errors. Downward rounding costs at most two grid
units in the squared argument and three in each odd power, with a
total below $10^3$ units. Adding $k\ln2$ and rounding to the
$10^{-65}$ grid gives error below $3\cdot10^{-65}$ per logarithm.

For $w>0$, both quadrature rules evaluate the kernels in
\eqref{eq:kernel-integrals} by \eqref{low:UJ} with $t=\tau(w)<1$.
The difference of logarithms in $P_t(w)$ can also be evaluated as
$\ln((1+cw)/(1+cwt))$. At $w=0$ we use $U_t(0)=c$ and $J_t(0)=0$.
At $v=0$ we use the limit
zero in \eqref{eq:quadrature-B}. For all positive $w$ in the two
rules and the sign tests, direct rational comparison gives
$w(1-\tau(w))^2\ge10^{-35}$. Every positive $v$ in the resolvent
rule is at least $10^{-10}$ and in the two-reference rule at least
$10^{-12}$. Hence the logarithm errors in $U,J$ are at most
$6\cdot10^{-30}$ each. In $\nu B/(3v^2)$ the error is below
$10^{-40}$. In particular the tolerance $10^{-27}$ for $N$ in
\cref{app:lcert} suffices.

For the resolvent rule we retain 90 decimal places in the series
and round each weighted summand toward zero to a multiple of $10^{-48}$.
Multiplying the pointwise error by the sum of absolute weights,
then adding the quadrature error and all rounding errors, gives
less than $10^{-21}$ per integral. For the two-reference rule the
two roundings on the $10^{-24}$ grid cost at most $2\cdot10^{-24}$
per node, since $0\le v/(v+zw)\le1$ on the integration interval.
Including the quadrature and logarithm errors gives less than
$10^{-11}$ per integral before the factors $3$ and $(z-1)^2$.

For the interpolation and separation estimates and the linear
comparison in \cref{app:lines}, we enclose the reduced logarithms
through degree 107 on the $2^{-180}$ grid. The series tail is bounded
by $2\cdot3^{-109}/[109(1-1/9)]$. Even including $10^3$ grid units
for downward rounding, the error is less than $2^{-164}$ before
adding $k\ln2$. All remaining arithmetic is rational, and we round
upper bounds up.

\end{document}